\documentclass[a4paper,11pt]{article}
\usepackage[T1]{fontenc}
\usepackage{amsmath,amsthm}
\usepackage{microtype}

\usepackage{stix2}
\usepackage{graphicx}
\usepackage{epsfig}
\usepackage[matrix,arrow,curve]{xy}
\usepackage{color}
\usepackage{mathrsfs}

\usepackage{bbm}
\usepackage{stmaryrd}
\usepackage{hyperref}
\usepackage{multirow}

\usepackage{accents}
\input xy
\usepackage{tikz}
\usetikzlibrary{matrix}
\usetikzlibrary{decorations.pathreplacing,angles,quotes}

\newtheorem{theorem}{Theorem}[section]
\newtheorem{proposition}[theorem]{Proposition}

\newtheorem{problem}[theorem]{Problem}

\theoremstyle{definition}
\newtheorem{example}[theorem]{Example}
\newtheorem{remark}[theorem]{Remark}
\newtheorem{definition}[theorem]{Definition}

\mathchardef\za="710B  
\mathchardef\zb="710C  
\mathchardef\zg="710D  
\mathchardef\zd="710E  
\mathchardef\zve="710F 
\mathchardef\zz="7110  
\mathchardef\zh="7111  
\mathchardef\zvy="7112 
\mathchardef\zi="7113  
\mathchardef\zk="7114  
\mathchardef\zl="7115  
\mathchardef\zm="7116  
\mathchardef\zn="7117  
\mathchardef\zx="7118  
\mathchardef\zp="7119  
\mathchardef\zr="711A  
\mathchardef\zs="711B  
\mathchardef\zt="711C  
\mathchardef\zu="711D  
\mathchardef\zvf="711E 
\mathchardef\zq="711F  
\mathchardef\zc="7120  
\mathchardef\zw="7121  
\mathchardef\ze="7122  
\mathchardef\zy="7123  
\mathchardef\zf="7124  
\mathchardef\zvr="7125 
\mathchardef\zvs="7126 
\mathchardef\zf="7127  
\mathchardef\zG="7000  
\mathchardef\zD="7001  
\mathchardef\zY="7002  
\mathchardef\zL="7003  
\mathchardef\zX="7004  
\mathchardef\zP="7005  
\mathchardef\zS="7006  
\mathchardef\zU="7007  
\mathchardef\zF="7008  
\mathchardef\zW="700A  

\newcommand{\be}{\begin{equation}}
\newcommand{\ee}{\end{equation}}

\newcommand{\lra}{\longrightarrow}
\newcommand{\bea}{\begin{eqnarray}}
\newcommand{\eea}{\end{eqnarray}}
\newcommand{\beas}{\begin{eqnarray*}}
\newcommand{\eeas}{\end{eqnarray*}}
\def\*{{\textstyle *}}

\newcommand{\we}{\wedge}
\newcommand{\nn}{\nonumber}
\newcommand{\ot}{\otimes}

\newcommand{\bl}{\textcolor[rgb]{0.00,0.00,1.00}}

\newcommand{\La}{\big\langle}
\newcommand{\Ra}{\big\rangle}

\newcommand{\Ci}{C^{\infty}}

\newcommand{\Z}{\mathbb{Z}}
\newcommand{\R}{\mathbb{R}}

\newcommand{\C}{\mathbb{C}}

\newcommand{\D}{\mathbb{D}}
\newcommand{\T}{\mathbb{T}}
\newcommand{\Pe}{\mathbb{P}}
\newcommand{\pa}{\partial}
\newcommand{\ti}{\times}

\newcommand{\ad}{{\mathrm{ad}}}

\newcommand{\p}{{\mathsf P}}

\newcommand{\Ll}{{\pounds}}
\def\lna{\lbrack\! \lbrack}
\def\rna{\rbrack\! \rbrack}

\def\ran{\rangle}

\def\tU{{\widetilde{U}}}
\def\tM{{\tilde M}}

\def\Hom{\mathsf{Hom}}

\def\op{\oplus}

\def\cD{{\mathcal D}}
\def\cC{{\mathcal C}}
\def\cE{{\mathcal E}}
\def\cL{{\mathcal L}}

\def\cR{{\mathcal R}}
\def\cJ{{\mathcal J}}

\def\cH{{\mathcal H}}
\def\cO{{\mathcal O}}

\def\cU{{\mathcal U}}

\def\wt{\widetilde}

\def\ul{\underline}
\def\Sec{\operatorname{Sec}}

\def\la{\langle}
\def\ran{\rangle}

\def\bs{{\mathbf s}}

\def\bh{{\mathbf h}}
\def\br{{\mathbf r}}

\def\sA{{\mathsf{A}}}

\def\sD{{\mathsf D}}

\def\sH{{\mathsf H}}

\def\sJ{{\mathsf J}}

\def\sT{{\mathsf T}}
\def\sV{{\mathsf V}}

\def\sv{{\mathsf v}}

\def\sj{{\mathsf j}}

\def\xd{\mathrm{d}}
\def\xi{\mathrm{i}}

\def\dt{\xd_{\sT}}

\def\cD{{\mathcal D}}
\def\cF{{\mathcal F}}

\newdir{|>}{%
!/4.5pt/@{|}*:(1,-.2)@^{>}*:(1,+.2)@_{>}}

\def\dim{\operatorname{dim}}
\def\Graph{\operatorname{graph}}

\def\pr{\operatorname{pr}}

\def\GL{\operatorname{GL}}

\newdir{ (}{{}*!/-5pt/@^{(}}

\newcommand{\tr}{\mbox{$\mathrm{tr}$}}

\newcommand{\bk}[2]{\ensuremath{\langle #1 , #2\rangle}}

\newcommand{\im}{{\mathsf{Im}}}

\newcommand{\id}{\mathrm{id}}

\newcommand{\nm}[1]{\ensuremath{\Vert #1 \Vert}}

\def\n{\nabla}

\newcommand{\mn}{{\medskip\noindent}}

\newcommand{\no}{{\noindent}}
\def\Rt{{\R^\ti}}
\def\Lt{{L^\ti}}
\newcommand{\wn}{{\widetilde{N}}}

\newcommand{\half}{{\frac{1}{2}}}

\newcommand{\ubar}[1]{\underaccent{\bar}{\smash{#1}\vphantom{x}}\vphantom{#1}}

\newcommand{\ut}{\,\ubar{\!\times}}

\def\lna{\lbrack\! \lbrack}
\def\rna{\rbrack\! \rbrack}

\def\Bo{\lna\cdot,\cdot\rna}

\def\bl{\big( }
\def\br{\big) }
\def\Bl{\Big( }
\def\Br{\Big) }

\def\sv{\mathsf{v}}

\def\Lst{{L^\boxtimes}}
\def\tL{{\tilde L}}
\def\tzs{{\tilde \zs}}
\def\Ltst{{\tilde L^\boxtimes}}
\def\on{\operatorname}
\def\dv{\on{div}}
\newcommand{\lb}{[\cdot,\cdot]}
\newcommand{\pb}{\{\cdot,\cdot\}}
\def\sp{{\mathsf p}}

\def\dts{\xd_{\sT^*}}

\def\sb{\mathsf{sb}}

\newcommand{\Diff}{\mathrm{Diff}}

\newcommand{\hP}{{\hat P}}
\newcommand{\Fr}{\on{Fr}}

\def\blt{{\boldsymbol \tau}}

\def\hH{{\hat H}}

\begin{document}
\title{Geometry of Contact and Jacobi Mechanics: \\ The Hamiltonian Picture\footnote{This research was partially funded by the National Science Centre (Poland) within the project OPUS30, No. 2025/59/B/ST1/01251.}}

\author{Katarzyna Grabowska\footnote{email:konieczn@fuw.edu.pl }\\
\textit{Faculty of Physics,
                University of Warsaw}
\\ \\
Janusz Grabowski\footnote{email: jagrab@impan.pl} \\
\textit{Institute of Mathematics, Polish Academy of Sciences}}
\date{}
\maketitle
\begin{abstract}
We present a unified geometric approach to contact and Jacobi Hamiltonian mechanics, without assuming that the underlying contact structures are coorientable or that the corresponding line bundles are trivial. Our approach is based on the description of contact and Jacobi structures in terms of homogeneous symplectic and Poisson structures on principal $\Rt$-bundles, with Hamiltonians represented by homogeneous functions of degree one. Within this framework, we discuss the geometric foundations of contact Hamiltonian dynamics, its relation to dissipation and forced Hamiltonian systems, and the extension of Hamilton–Jacobi theory to the contact setting. Particular attention is devoted to interactions between mechanical systems, based on the constructions of contact and Jacobi products. We distinguish the geometric composition of systems from their dynamical coupling and illustrate the general theory with examples. The homogeneous approach provides a common geometric framework for conservative, dissipative, and interacting Hamiltonian systems, demonstrating that the role of contact and Jacobi geometry in mechanics extends substantially beyond the description of dissipation.

\bigskip\noindent

\par

\end{abstract}

\newpage
\tableofcontents

\section{Introduction}
The origins of contact geometry can be traced back to 1872, when Sophus Lie introduced contact transformations in his study of systems of differential equations. Contact geometry subsequently found applications in many areas of mathematics and physics, including thermodynamics, geometric optics, Hamiltonian dynamics, and fluid mechanics. For a historical account of contact geometry and topology, together with an extensive bibliography, we refer to \cite{Geiges:2001}. Comprehensive treatments of contact geometry can be found in the monographs \cite{Arnold:1989,Geiges:2008,Libermann:1987}.

In recent years, there has been renewed interest in contact dynamics, motivated in particular by applications to equilibrium and non-equilibrium thermodynamics, statistical mechanics, and dissipative systems. In the geometric approach to thermodynamics, the thermodynamic phase space is equipped with a contact structure, Legendrian submanifolds represent equilibrium states, and suitably chosen contact Hamiltonian vector fields describe thermodynamic processes. The origins of this geometric picture can be traced back to the work of Gibbs \cite{Gibbs:1948}; subsequent developments include the contributions of Mruga{\l}a and collaborators \cite{Mrugala:1993,Mrugala:2000,Mrugala:1991} and numerous more recent studies, e.g., \cite{Simoes:2020,Simoes:2021,Baldiotti:2016,Bravetti:2019, Goto:2015,Grmela:2014,Rajeev:2008,Shaft:2018}.

Contact geometry provides a framework for organizing thermodynamic variables and potentials, while the choice of a particular dynamical model specifies the evolution \cite{Bravetti:2019,Bravetti:2015a}. For systems with friction, the interplay between energy balance, entropy production, and contact dynamics is of particular significance \cite{Simoes:2020}. These applications also illustrate the need to specify the physical meaning of the additional variable and of the Hamiltonian in each model. The role of contact geometry in statistical mechanics and thermodynamics, including its relation to the General Equation for Non-Equilibrium Reversible-Irreversible Coupling (GENERIC), is investigated in depth in \cite{Esen:2022,Esen:2022a}.

\mn The growing interest in contact mechanics, in which the traditional symplectic setting of Hamiltonian mechanics is replaced by a contact one, is largely due to its ability to accommodate certain dissipative systems and action-dependent variational problems; see, e.g., \cite{Bravetti:2017a,Bravetti:2017,Ciaglia:2018,Cruz:2018,deLeon:2020a, deLeon:2020,Esen:2021,Esen:2023,Gaset:2020,Liu:2018,Lopez:2024}. This development raises familiar questions in a new geometric setting: how symmetries determine distinguished observables, how constraints modify the dynamics, and how solutions can be constructed by means of Hamilton--Jacobi theory. In dissipative systems, quantities associated with symmetries may satisfy prescribed evolution laws rather than remain constant \cite{deLeon:2020b}. Singular systems and nonholonomic constraints require appropriate adaptations of constraint algorithms and brackets \cite{deLeon:2021,deLeon:2019a}. Hamilton--Jacobi theory provides another link with classical mechanics, with formulations for both autonomous and time-dependent contact systems \cite{deLeon:2023,deLeon:2017,Grabowska:2022}. Questions concerning invariant measures also require particular care, since contact flows need not preserve the volume form determined by a chosen contact form \cite{Bravetti:2020,Bravetti:2015}.

Most explicit models of contact mechanics are formulated in terms of a globally defined contact form. Once such a form is chosen, contact Hamiltonian vector fields can be parametrized by smooth functions on the phase space. In Darboux coordinates, with $\eta=\xd z-p_i\,\xd q^i$ and the convention $\eta(X_H)=-H$, their integral curves satisfy
\[ \dot q^i=\frac{\partial H}{\partial p_i},\qquad \dot p_i=-\frac{\partial H}{\partial q^i} -p_i\frac{\partial H}{\partial z},\qquad \dot z=p_i\frac{\partial H}{\partial p_i}-H.
\]
These equations show how dependence on the additional variable modifies the usual Hamiltonian dynamics \cite{Bravetti:2017,deLeon:2019}. For instance, on $\sT^*Q\times\R$, the Hamiltonian
\[ H(q,p,z)=H_0(q,p)+\gamma z,
\]
with $\gamma$ constant, produces a term $-\gamma p_i$ in the momentum equation. For a standard kinetic-plus-potential Hamiltonian $H_0$ and $\gamma>0$, this yields the familiar model of linear damping. The projected equations are those of a forced Hamiltonian system on $\sT^*Q$. More generally, contact dynamics can describe damping, amplification, or conservative motion, depending on the Hamiltonian and its physical interpretation.

The variational counterpart of these equations is provided, in the regular Lagrangian setting, by the Herglotz principle. Instead of defining the action solely by an integral along a trajectory, one introduces an action variable satisfying $\dot z=L(q,\dot q,z)$ and seeks stationarity of its terminal value under suitable endpoint conditions. The resulting generalized Euler--Lagrange equations describe systems whose dynamics depend on the action itself. Their relation to contact Hamiltonian equations via the Legendre transformation connects the variational and Hamiltonian approaches. Noether-type results for this principle were developed in \cite{Georgieva:2002,Georgieva:2003}; subsequent geometric formulations address singular Lagrangians, unified Lagrangian--Hamiltonian descriptions, and higher-order mechanics \cite{deLeon:2021a,deLeon:2020a,deLeon:2019a}.

These ideas also have consequences for numerical approximation. Discretizations of the Herglotz principle yield variational integrators whose discrete evolution preserves the contact structure \cite{Simoes:2021a,Vermeeren:2019}. Contact integrators have been studied in celestial-mechanical models with damping \cite{Bravetti:2020a}. Beyond finite-dimensional mechanics, multicontact and $k$-contact constructions extend aspects of the Hamiltonian and Lagrangian formalisms to field theories with dissipation \cite{deLeon:2023a,deLucas:2026a,deLucas:2026,Gaset:2020a,Gaset:2021}.

\mn From the geometric point of view, however, a contact structure is not a contact form but a maximally nonintegrable corank-one distribution $C\subset \sT M$. More precisely, the line-bundle-valued skew form
\[ C\times_M C\longrightarrow \sT M/C,\qquad (X,Y)\longmapsto [X,Y]\bmod C,
\]
defined using local sections of $C$, is fiberwise nondegenerate. A global contact form defining $C$ exists if and only if $C$ is coorientable, or, equivalently, if the line bundle $L=\sT M/C$ is trivial. On an arbitrary contact manifold the role of a contact form is played by the canonical $L$-valued one-form, i.e., the quotient map $\sT M\to L$. A contact vector field is a vector field whose local flow preserves $C$. The quotient map induces a one-to-one correspondence between contact vector fields and sections of $L$, and the Lie bracket of contact vector fields induces a Lie bracket on these sections. Thus it is sections of a line bundle, rather than real-valued functions, that are the natural Hamiltonians of contact mechanics. A choice of contact form gives a scalar representation of these sections (with a minus sign if one uses the convention $\eta(X_H)=-H$ above). This intrinsic viewpoint, developed in \cite{Bruce:2017,Grabowska:2022,Grabowska:2024}, applies equally well to coorientable and non-coorientable contact structures.

\mn Jacobi geometry extends contact geometry in much the same way as Poisson geometry extends symplectic geometry. Its origins lie in the work of Kirillov on local Lie algebras \cite{Kirillov:1976} and, independently, in that of Lichnerowicz on Jacobi manifolds \cite{Lichnerowicz:1978}; see also \cite{Grabowski:2001,Guedira:1984}. A \emph{Jacobi bundle} is a real line bundle $\zp:L\to M$ equipped with a local Lie bracket $\pb$ on its space of smooth sections $\Sec(L)$. By Kirillov's theorem, such a bracket is a bi-differential operator of at most first order in each argument. In particular, the adjoint maps
\[ D_\zs:\Sec(L)\to\Sec(L),\qquad D_\zs(\zs')=\{\zs,\zs'\},
\]
are first-order differential operators on $L$, with symbols given by vector fields $X_\zs$ on $M$. Equivalently, for $f\in\Ci(M)$,
\[ \{\zs,f\zs'\}=f\{\zs,\zs'\}+X_\zs(f)\zs'.
\]
The vector field $X_\zs$ is called the \emph{Hamiltonian vector field} of the section $\zs$. The Jacobi identity implies
\[ [X_\zs,X_{\zs'}]=X_{\{\zs,\zs'\}}.
\]
The Hamiltonian vector fields span an integrable generalized distribution on $M$, called the \emph{characteristic distribution}, whose leaves are understood in the sense of Stefan--Sussmann \cite{Stefan:1974,Sussmann:1973,Stefan:1980,Sussmann:1973a}. The restriction of the Jacobi structure to a characteristic leaf is transitive, i.e., its characteristic distribution is the whole tangent bundle of the leaf. The odd-dimensional leaves carry contact structures, while the even-dimensional leaves carry locally conformally symplectic structures \cite{Dazord:1991,Kirillov:1976}. In the general line-bundle setting, the latter are described by a nondegenerate line-bundle-valued two-form closed with respect to the covariant exterior derivative of a flat connection. Thus contact and locally conformally symplectic mechanics are the two transitive cases of Jacobi Hamiltonian mechanics, which also accommodates degenerate structures and leaves of varying dimensions. Problems of integrability of Jacobi structures have been studied in \cite{Crainic:2007,Dazord:1995,Dazord:1997,Kerbrat:1993}.

In a trivialization of $L$, the Jacobi bracket is represented by a bivector field $\Lambda$ and a vector field $E$ on $M$:
\[ \{f,g\}=\Lambda(\xd f,\xd g)+fE(g)-gE(f).
\]
The corresponding first-order operators and Hamiltonian vector fields are given by
\[ D_H=X_H-E(H),\qquad X_H=\Lambda(\xd H,\cdot)+HE, \qquad X_H(f)=\{H,f\}+fE(H),
\]
where $-E(H)$ in the first formula denotes multiplication by this function. In particular, $X_H(H)=HE(H)$, so the scalar representative of the Hamiltonian need not be conserved along its own flow. The case $E=0$ recovers ordinary Poisson mechanics.

\mn A particularly useful description of Jacobi bundles is provided by homogeneous Poisson geometry \cite{Bruce:2017,Grabowski:2001}. To a line bundle $L\to M$ we associate the principal $\R^{\times}$-bundle $P=L^*\setminus 0\to M$ with the natural action $h$ of $\R^{\times}=\GL(1;\R)$. Every section $\zs$ of $L$ determines a homogeneous function of degree one on $P$ by evaluation,
\[ \widetilde\zs(u)=\La u,\zs\bl\zp_P(u)\br\Ra, \qquad h_\zn^*(\widetilde\zs)=\zn\widetilde\zs,
\]
where $\zp_P:P\to M$ is the bundle projection. This gives a one-to-one correspondence between sections of $L$ and such homogeneous functions. A Jacobi bracket on $L$ is equivalent to a Poisson bivector $\Pi$ on $P$ which is homogeneous of degree $-1$ with respect to the full $\R^{\times}$-action, so that
\[ h_\zn^*(\Pi)=\zn^{-1}\Pi, \qquad \{\widetilde\zs,\widetilde{\zs'}\}_\Pi =\widetilde{\{\zs,\zs'\}}.
\]
The Hamiltonian vector fields of degree-one homogeneous functions are invariant under the principal action and project to the corresponding Hamiltonian vector fields on $M$. In the contact case, $\Pi$ is nondegenerate and its associated symplectic form $\omega$ is homogeneous of degree one. The resulting homogeneous symplectic principal bundle is the canonical symplectization of the contact manifold; for $L=\sT M/C$, it can be identified with the complement of the zero-section in the annihilator $C^o\subset \sT^*M$. The use of the full multiplicative group $\R^{\times}$, rather than just its positive component, is essential for this correspondence to cover non-coorientable contact structures.

The homogeneous description allows us to employ symplectic and Poisson methods in contact and Jacobi mechanics without choosing a global contact form or a trivialization of the Hamiltonian line bundle. It also makes transparent the relation to the reduction of symplectic Hamiltonian systems by scaling symmetries. Such reductions, discussed in \cite{Bravetti:2024,Bravetti:2023}, are instances of the more general relation between homogeneous Poisson structures and Jacobi bundles; see also \cite{Arnold:1989,Marle:1991,Cosmo:2025,Zapata:2020}.

The importance of Jacobi geometry in mechanics is particularly apparent in reduction theory. Just as the reduction of symplectic systems by symmetries can lead to Poisson structures, the reduction of contact Hamiltonian systems can lead to genuinely degenerate Jacobi structures. A representative example is the reduction of an invariant contact Hamiltonian system on $\sT^*G\times\R$ to a Jacobi Hamiltonian system on $\mathfrak{g}^*\times\R$, where $G$ is a Lie group and $\mathfrak{g}$ its Lie algebra \cite{Anahory:2024}. Another important class of examples is provided by locally conformally symplectic mechanics, where locally defined symplectic Hamiltonian descriptions give rise to a global Jacobi description \cite{Esen:2021b,Vaisman:1985}.

\mn Another advantage of the homogeneous approach, particularly relevant to the description of interactions between mechanical systems, is that it provides a natural notion of products of contact and Jacobi structures. Unlike the Cartesian product of symplectic manifolds or Poisson manifolds, the Cartesian product of two contact manifolds does not carry a natural contact structure of the same kind; indeed, its dimension is even. Similarly, the external tensor product of the Hamiltonian line bundles over the Cartesian product of the bases is not the appropriate product for combining Jacobi Hamiltonians. The natural construction takes place at the level of the associated principal bundles \cite{Zapata:2020,Grabowska:2026}.

Let $P_i\to M_i$ be the principal $\R^{\times}$-bundles associated with two Jacobi bundles, and let $\Pi_i$ be the corresponding homogeneous Poisson bivectors, $i=1,2$. On the Cartesian product $P_1\times P_2$ consider the diagonal action
\[ h_\zn(u_1,u_2)=\bigl(h^1_\zn(u_1),h^2_\zn(u_2)\bigr).
\]
This makes $P_1\times P_2$ into a principal $\R^{\times}$-bundle over
\[ P_1\ut P_2=(P_1\times P_2)/\R^{\times},
\]
where the quotient is taken with respect to the diagonal action. The product Poisson bivector $\Pi_1\oplus\Pi_2$ is homogeneous of degree $-1$ for this action and hence defines a Jacobi structure on the associated line bundle over $P_1\ut P_2$. If both factors are contact manifolds, the product symplectic form $\omega_1\oplus\omega_2$ is homogeneous of degree one and determines a contact structure on $P_1\ut P_2$.

The new base is itself a principal $(\R^{\times}\times\R^{\times})/\R^{\times}$-bundle over $M_1\times M_2$ and has dimension $\dim M_1+\dim M_2+1$.
The additional variable encodes a relative scale between the two factors. In terms of the original line bundles $L_i\to M_i$, a point of the new base over $(x_1,x_2)$ can be identified with a linear isomorphism $A:(L_1)_{x_1}\to (L_2)_{x_2}$: the class of $(u_1,u_2)$ corresponds to the unique $A$ satisfying $u_2\circ A=u_1$.

Writing $\rho_i$ for the canonical projections $P_1\ut P_2\to M_i$, the product line bundle can be identified with either of the line bundles $(P_1\ut P_2)\times_{M_i} L_i$ defined using $\rho_i$. They are canonically isomorphic by means of $A$. For instance, in local trivializations with contact forms $\eta_i$ and homogeneous coordinates $r_i\in\R^{\times}$, the product contact structure is represented by $t\eta_1+\eta_2$, where $t=r_1/r_2$. No choice of such trivializations is involved in the global construction.

\mn This construction also clarifies the distinction between the geometric composition of mechanical systems and their dynamical coupling. If $F_i$ are degree-one homogeneous Hamiltonians on $P_i$, their sum $F_0=F_1+F_2$ (with the projections onto the factors understood) is again homogeneous of degree one on the product principal bundle. Its Hamiltonian vector field is the product vector field $(X_{F_1},X_{F_2})$, and the projected evolution of each subsystem is independent of the other. The product construction itself thus introduces no interaction between the subsystems. A Hamiltonian coupling can be introduced by adding a degree-one homogeneous function $V$ on $P_1\times P_2$ whose Hamiltonian vector field couples the two factors,
\[ F=F_1+F_2+V.
\]
The resulting homogeneous Hamiltonian defines a Jacobi (in particular, contact) Hamiltonian on the product, while retaining the geometric structure of the composed system. The homogeneous formulation therefore provides a direct counterpart of the usual construction of Hamiltonian couplings in symplectic and Poisson mechanics.

\mn The interpretation of contact Hamiltonian dynamics in terms of dissipation requires some care, especially for general contact structures \cite{Grabowska:2022,Grabowska:2024}. An intrinsic contact or Jacobi Hamiltonian is a section of a line bundle, so its identification with physical energy is not immediate. Moreover, the possibility of representing dissipative dynamics as the projection of a Hamiltonian flow does not, by itself, distinguish the contact approach: every vector field admits such a realization through its cotangent lift. The specific contribution of contact mechanics must therefore be sought in the additional geometric structure, its variational interpretation, and the class of mechanical models it accommodates. In particular, one should identify explicitly the forces and dissipative mechanisms represented by contact Hamiltonians.

The purpose of this paper is to develop a unified Hamiltonian picture of contact and Jacobi mechanics, with particular emphasis on the homogeneous formulation and without any assumption of coorientability. We examine the relation between contact dynamics, dissipation, and forced Hamiltonian systems, and discuss geometric Hamilton--Jacobi theory in this framework. We also study interactions between mechanical systems using products of contact and Jacobi structures, distinguishing the geometric composition of systems from their dynamical coupling. Our intention is to clarify the relation of these constructions to classical Hamiltonian mechanics and to show that the mechanical significance of contact and Jacobi geometry extends well beyond the description of dissipative phenomena.

\section{Line and $\R^\ti$-principal bundles}
\emph{Jacobi brackets} are Lie brackets on sections of line bundles, i.e., vector bundles of rank 1, which directly links them to the differential geometry of line bundles. In principle, there are two natural ways of developing a line bundle approach.

First, one can consider `line bundle valued' geometric objects and Lie brackets on modules, in the purely algebraic setting (cf. \cite{Schnitzer:2023,Schnitzer:2023a,Vitagliano:2018,Zapata:2019,Zapata:2020}). For instance, the canonical projection $\boldsymbol\zh:\sT M\to L=\sT M/C$ associated with a contact distribution $C$ on $M$ is regarded as an $L$-valued 1-form, $\boldsymbol\zh\in\zW^1(M;L)$.

The other is the `homogeneous approach', in which one considers homogeneous geometric structures on $\Rt$-principal bundles $\Lt$, where $\Rt$ is the multiplicative group of non-zero reals, and $\Lt$ is obtained from the line bundle $L$ by removing the zero-section. The two frameworks are equivalent; we will use the second one.

\mn Let us start with some basic concepts and observations. If $\zt: L\rightarrow M$ is a line bundle over a manifold $M$, then the submanifold $P=L^\times\subset L$ of non-zero vectors is canonically an $\Rt$-principal bundle over $M$. The $\R^\times$-action,
\[h:\R^\times\times P\ni(\zn,y)\mapsto h_\zn(y)\in P,
\]
on $P=L^\times$ is the restriction of the multiplication by reals in $L$, and the restriction $\n_P$ of the Euler vector field $\n_L$ on $L$ is a generator of the corresponding action of the multiplicative group of positive reals $\R_+\subset\Rt$, the connected component of the group $\Rt$. If $P$ (or $L$) is fixed, we will write simply $\n$ for $\n_P$ (or $\n_L$). If $P\,\big|_{U_\za}\simeq U_\za\ti\R^\ti$ is a local trivialization of $P$, then
\[h_{\zn}(x,s)=(x,\zn\,s),\quad \text{and}\quad \n_P=s\pa_s.
\]
Conversely, $L$ is completely determined by the principal bundle $P=\Lt$ as the vector bundle $\hP$ associated with the standard $\Rt$-action on $\R$,
\[\zn.u=\zn^{-1}\cdot u.\]
Note that the dual line bundle $L^*$ is obtained as the bundle associated with the `dual' action, $\zn.u=\zn\cdot u.$
This means that we obtain both $\hP$ and $P$ by gluing trivial bundles over open sets with the same transition functions taking values in $\Rt$. To simplify notation, we will denote the $\Rt$-bundle $\bl L^*\br^\ti$ by $\Lst$.

\medskip If $f:P\to\R$ is a function on an $\Rt$-principal bundle $\zt:P\to M$ and $k\in\Z$, then we say that $f$ is \emph{$k$-homogeneous} (or \emph{homogeneous of degree (weight) $k$}) if
\[f\circ h_\zn=\zn^k\cdot f.\]
We can extend this definition to all tensor fields on $P$: A tensor field $K$ on $P$ is \emph{$k$-homogeneous} if \[(h_\zn)^*K=\zn^k\,K,\]
where $(h_\zn)^*K$ is the pullback of $K$ by the diffeomorphism $h_\zn$. In particular, \[\Ll_{\n}K=k\cdot K.\]
It is easy to see that sections $\zs$ of the line bundle $L$ can be identified with 1-homogeneous functions $\zi_\zs$ on $\Lst$. In bundle coordinates $(x,u)$ on $L$ and $(x,s)$ on $\Lst$, the section $u=\zs(x)$ corresponds to the 1-homogeneous function $\zi_\zs(x,s)=\zs(x)s$.

\mn Recall that, for any vector bundle $\zp:E\to M$, its first jet bundle $\sj^1\zp:\sJ^1E\to M$ fits into the
standard short exact \emph{Spencer/Atiyah sequence},
\be\label{jet-seq-general}
0 \longrightarrow \sT^*M\otimes_M E\stackrel{\iota}{\longrightarrow} \sJ^1E\stackrel{p}{\longrightarrow}
E\longrightarrow 0,
\ee
of vector bundles. Dualizing (\ref{jet-seq-general}), we get
\be\label{jet-cseq-general}
0\longrightarrow E^*\stackrel{p^*}{\longrightarrow}\bl\sJ^1E\br^*\stackrel{\iota^*}{\longrightarrow} \sT M\otimes_M E^*
\longrightarrow 0.
\ee
After tensoring (\ref{jet-cseq-general}) with another vector bundle $E'$ over $M$, we obtain
\be\label{jet-cseq-vd}
0\longrightarrow E^*\ot_ME'\stackrel{j}{\longrightarrow}\bl\sJ^1E\br^*\ot_ME' \stackrel{\sb}{\longrightarrow} \sT M\otimes_M E^*\ot_ME'\longrightarrow 0.
\ee
Linear first-order differential operators $D:\Sec(E)\to\Sec(E')$ are conveniently described as sections of the vector bundle
\[\Diff^1(E;E'):=\Hom(\sJ^1E,E')=\bl\sJ^1E\br^*\ot_ME',
\]
and the map $\sb$ is called the \emph{(principal) symbol map}. We can now rewrite (\ref{jet-cseq-vd}) as
\be\label{jet-cseq-vd1}
0\longrightarrow \Hom(E,E')\stackrel{j}{\longrightarrow}\Diff^1(E;E')\stackrel{\sb}{\longrightarrow}
\sT M\otimes_M \Hom(E,E')\longrightarrow 0.
\ee
In the case $E=E'$, sections of the vector subbundle
\[\sD E=\bl\sb\br^{-1}\bl\sT M\ot\{\id_E\}\br\]
of $\Diff^1(E;E)$ are first-order linear differential operators $D:\Sec(E)\to\Sec(E)$ satisfying
\[D(f\zs)=fD(\zs)+\sb(D)(f)\zs,\]
for any function $f\in\Ci(M)$ and any $\zs\in\Sec(E)$. They are called \emph{derivations} of $E$ (\emph{VB-derivations}). It is easy to see that commutators of VB-derivations are VB-derivations again, so $\sD E$ is canonically a Lie algebroid with the anchor map $\sb:\sD E\to\sT M$. This Lie algebroid is transitive and is called the \emph{gauge algebroid of $E$}. It is canonically associated with the vector bundle $E$, and coincides with the Atiyah algebroid $\sA\Fr(E)$ of the frame bundle $\Fr(E)$ of $E$ (cf. \cite[Theorem 3.6.6]{Mackenzie:2005}). The exact sequence (\ref{jet-cseq-vd1}) reduces to a sequence of Lie algebroid morphisms,
\be\label{sDs}
0\longrightarrow \Hom(E,E)\stackrel{j}{\longrightarrow}\sD E\stackrel{\sb}{\longrightarrow}\sT M\longrightarrow 0.
\ee
\begin{remark}
Note that the adjoint maps $\ad_X=[X,\cdot]$ are VB-derivations for any Lie algebroid bracket $\lb$ by definition.
The purely algebraic version of VB-derivations can be traced back to Jacobson \cite{Jacobson:1935,Jacobson:1937} as a special case of his \emph{pseudo-linear endomorphism}. It also appeared in \cite{Nelson:1967} under the name of \emph{module derivations} and was used to define linear connections in the algebraic setting. For some interesting observations related to the appearance of module derivations (called there \emph{quasi-derivations}) in Lie algebra brackets, we refer to \cite{Grabowski:2003b}.

\mn In the geometric setting for Lie algebroids, VB-derivations have been studied in \cite[Chapter III, \S 2]{Mackenzie:1987} under the name \emph{covariant differential operators}, and in \cite[Section 3.4]{Mackenzie:2005} they are called  \emph{derivations in a vector bundle} or \emph{derivative endomorphisms}. For a history of this notion, we refer to \cite{Kosmann:2002}.

\end{remark}

\mn An important observation is that, in the case of a line bundle $L\to M$, every linear first-order differential operator $D:\Sec(L)\to\Sec(L)$ is automatically a \emph{VB-derivation}, so
\be\label{sDL}\Diff^1(L;L)=\bl\sJ^1L\br^*\ot_ML=\sD L,\ee
and we have a canonical nondegenerate $L$-valued pairing
\be\label{Lpair}\bk{\cdot}{\cdot}_L:\sJ^1L\ti_M\sD L\to L.\ee
Note that $\sD L$ is nothing but the \emph{Atiyah algebroid} $\sA\Lst$ of the principal bundle $\Lst$, and the exact sequence (\ref{sDs}), taking the form
\be\label{sDsL}
0\longrightarrow \R_M\stackrel{j}{\longrightarrow}\sD L=\sA\Lst\stackrel{\sb}{\longrightarrow}\sT M\longrightarrow 0,
\ee
is called the \emph{Atiyah sequence}. Here, $\R_M=M\ti\R$ denotes the trivial line bundle over $M$.

\mn Indeed, recall that sections of the Atiyah algebroid $\sA \Lst\rightarrow M$ can be interpreted as $\R^\times$-invariant vector fields on $\Lst$. Let now $\sigma$ be a section of $L$ and $\zi_\sigma$ be the corresponding 1-homogeneous function on $\Lst$. If $X$ is an invariant vector field on $\Lst$, then $X(\zi_\sigma)$ is again a 1-homogeneous function; therefore it corresponds to a section of $L$ again. The vector field $X$ can then be understood as an operator acting on sections of $L$. It is easy to see that this is, in fact, a first-order linear differential operator $D_X:\Sec(L)\to\Sec(L)$, which is a VB-derivation. This differential operator can also be viewed as a morphism of vector bundles $D_X:\sJ^1L\to L$ covering the identity on $M$, i.e., a section of $(\sJ^1L)^*\ot L$.

\mn For trivial line bundles, $L=M\ti\R$, we have a canonical identification
\be\label{DLident} \sD L=\sT M\ti\R,\ee
and the  corresponding Lie algebroid structure is given by the commutator of first-order linear differential operators $D(f)=X(f)+gf$ on $M$. In this case, $\sJ^1L=\sT^*M\ti\R$.

\mn The correspondence between line bundles and $\Rt$-bundles leads to the concept of the \emph{category of line bundles}. The assignment $P\mapsto \hat P$ is an equivalence of categories by definition. We just interpret morphisms of line bundles \emph{via} this correspondence. Since morphisms of $\Rt$-bundles are diffeomorphisms on fibers, morphisms in the category of line bundles are those VB-morphisms which are linear isomorphisms on fibers. Therefore, not every VB-morphism of line bundles is a morphism in the category of line bundles, so the latter is not a full subcategory of the category of vector bundles. A formal definition is the following.

\begin{definition}\label{mlb} A VB-morphism $\zf:L^1\to L^2$ covering $\zf_0:M^1\to M^2$ is a \emph{morphism in the category of line bundles} if
\[\zf_{x_0}:L^1_{x_0}\to L^2_{\zf_0(x_0)}\]
is a linear isomorphism for all $x_0\in M^1$.
\end{definition}
\no In particular, any section $\zs$ of $L^2$ can be pulled back to a section $\zf^{-1}(\zs)$ of $L^1$,
\be\label{mlb1}\zf^{-1}(\zs)(x_0)=\zf_{x_0}^{-1}\Big(\zs\big(\zf_0(x_0)\big)\Big).\ee
This immediately implies the following (see \cite{Le:2018}).
\begin{proposition}\label{pp1} Any morphism $\zf:L^1\to L^2$ in the category of line bundles induces a morphism of the gauge algebroids, $\sD\zf:\sD L^1\to\sD L^2$, defined by
\[ (\sD\zf)(D)(\zs)=\zf\Big(D\big(\zf^{-1}(\zs)\big)\Big).
\]
\end{proposition}
\begin{remark}\label{rcvb}
As for line bundles, we can define the \emph{category of rank-$k$ vector bundles}, where morphisms are VB-morphisms that are isomorphisms on fibers. For such VB-morphisms, we have an analogous inverse image of sections, which induces a morphism of the gauge algebroids exactly like for line bundles (Proposition \ref{pp1}).
\end{remark}
\no A useful observation is that, for any $\Rt$-principal bundle $P$ (or a line bundle), we can always find an atlas of local trivializations with the transition functions taking values $\pm 1$ only. Indeed, a part of the $\Rt$-action on $P$ is a $\Z_2$-action of multiplication by $\pm 1$. The quotient $P'=P/\Z_2$ is a principal bundle over $M$ with the principal action of the multiplicative group $\R_+=\Rt/\Z_2$ of positive reals whose fibers are diffeomorphic to $\R$, thus contractible, and the well-known topological result states that, in such a case, the bundle admits a global section $\zs:M\to P/\Z_2$. Locally,  $\zs\,\big|_{U_\za}$ can be identified with an unordered pair of local sections $\zs_\za,\zs'_\za$ of $P$ that differ by a sign. This family of local sections defines a family of local trivializations of $P$ such that the transition functions take the values $\pm 1$, so we get the following.
\begin{proposition}
For any line bundle $\zt_0:L\to M$ we can find an atlas of local trivializations
$U_\za\ti\R$ with the transition functions
\[\zf_{\za\zb}:(U_\za\cap U_\zb)\ti\R\to (U_\za\cap U_\zb)\ti\R\,,\quad
\zf_{\za\zb}(x,a)=(x,\pm a)\,.\]
This defines a two-sheeted cover $p:\tM\to M$, covered by a line bundle morphism $\zf:(\tM\ti\R)\to L$.
\end{proposition}
\no The above observation has immediate applications. For instance, it follows that real line bundles over $M$ are classified by the cohomology group $\sH^1(M;\Z_2)$. Second, it can be used to construct nowhere-vanishing 1-densities on manifolds, thus divergences of vector fields on non-orientable manifolds, homologies and modular classes of Lie algebroids (cf. \cite{Grabowski:2012a,Grabowski:2006a}), etc. Let us stress, however, that the covering $\zf$ of $L$ by the trivial line bundle is by no means canonical. The isomorphism class of $\tM\ti\R$ is determined, but the trivialization depends on the choice of the atlas.
\begin{remark}\label{cover}
A convenient way to construct $\tM$ is by choosing a VB-Riemannian structure on $L$. It defines a norm $\nm{\cdot}$ on fibers, and the submanifold
\[\tM=\{y\in L\,|\, \nm{y}=1\}\]
is the required double cover of $M$ with respect to the projection $\pi:L\to M$ restricted to $\tM$. The trivial line bundle structure on the pullback bundle $(\pi\,|_\tM)^*L$ is given by the `tautological' section
\[\zs(m)=m\in L_{\pi(m)},\quad m\in\tM.\]
Of course, the trivialization depends on the chosen metric.
\end{remark}

\subsection{Lifting $\Rt$-actions}
The $\Rt$-action $h:\Rt\ti P\to P$ on an $\Rt$-principal bundle $\zt:P\to M$ can be lifted to $\sT P$ and $\sT^\ast P$ (cf. \cite{Bruce:2017,Grabowski:2013}). The first lift is standard: we apply the tangent functor to $h_\zn$, and obtain $\dt h$ defined by
\be\label{tl}({\dt}h)_\zn=\sT h_\zn:\sT P\rightarrow \sT P,\ee
which is again a principal $\Rt$-action. It is easy to see that the base of the new principal bundle is $\sT P\slash \R^\times\simeq \sA P$, the \emph{Atiyah algebroid} of the principal bundle $P$. It coincides with the gauge algebroid $\sD L$, in the case $P=\Lst$. Sections of this Lie algebroid are naturally identified with $\Rt$-invariant vector fields on $P$. Such vector fields on $P$ are projectable on $M$, and $X\mapsto\zt_*(X)$ represents the anchor of the Atiyah algebroid.

Starting from local bundle coordinates $(x^i,s)$ in $P$ associated with a local trivialization $\zt^{-1}(U)=U\ti\Rt$, we consider the induced local coordinates $(x^i,s,\dot x^j,\dot s)$ in $\sT P$. In these coordinates, the lifted action reads
\be\label{la}
({\dt}h)_\zn(x^i,s,\dot x^j,\dot s)=(x^i,\zn s,\dot x^j,\zn\dot s).
\ee
Natural coordinates in $\sA P$ are then $(x^i, \dot x^j, t={\dot s}/{s})$, and the corresponding projection reads
\be\label{TP}\blt:\sT P\to\sA P,\qquad \bl x^i,s,\dot x^j,\dot s\br\longmapsto\bl x^i, \dot x^j, t={\dot s}/{s}\br.
\ee
On the other hand, the lift of the $\Rt$-action to $\sT^*P$ we will use is not the standard cotangent lift
\[\zn\mapsto \bl\sT h_{\zn^{-1}}\br^*,\]
but the \emph{phase lift} $\dts h$, given by its modification:
\be\label{pldf}({\dts}h)_\zn=\zn\cdot(\sT h_{\zn^{-1}})^\ast.\ee
In the induced local coordinates $(x^i,s,\sp_j,z)$ on $\sT^\ast P$, this action reads
\begin{equation}\label{e:17}
({\dts}h)_\zn(x^i,s,\sp_j,z)=(x^i,\zn s,\zn\sp_j,z).
\end{equation}
Again, the lifted action provides $\sT^\ast P$ with the structure of a principal bundle. For $P=\Lst$, the base of this bundle can be identified with the first jet bundle $\sJ^1L$  (cf. \cite{Bruce:2017,Cosmo:2025,Grabowski:2013}) with local coordinates $(x^i,p_j=\sp_j/s,z)$, and the corresponding projection reads
\be\label{TsP}
\blt^*:\sT^\ast\Lst\lra\sJ^1L,\qquad\bl x^i,s,\sp_j,z\br\longmapsto\bl x^i, p_j={\sp_j}/{s},z\br.
\ee
We have the following (cf. \cite{Grabowska:2022}).
\begin{proposition}\label{prop:4} Let $L\to M$ be a line bundle. Then, the tangent and the cotangent bundles  $\sT\Lst$ and $\sT^\ast \Lst$, equipped with the lifted $\Rt$-actions $\dt h$ and  ${\dts}h$, respectively, are simultaneously: vector bundles over $\Lst$, and $\R^\times$-principal bundles over the manifolds $\sD L$ and $\sJ^1L$, respectively. The Cartesian products of the corresponding projections yield
\be\label{chen}
\sT \Lst\simeq\sD L\times_M \Lst \quad\text{and}\quad \sT^\ast \Lst\simeq \sJ^1L\times_M \Lst,
\ee
which are isomorphisms of the principal as well as vector bundle structures.
\end{proposition}
\no The above vector-principal bundles $\sT\Lst$ and $\sT^\ast \Lst$ are examples of $\Rt$-vector bundles in the terminology of \cite[Definition 3.1]{Grabowski:2013} (see also \cite{Bruce:2017,Cosmo:2025,Grabowska:2022a}).
\begin{remark} The line bundle geometry led to natural generalizations of \emph{Pontryagin bundles} $\T M=\sT M\op_M\sT^*M$, the corresponding Courant brackets, and the concept of a Dirac structure. The Pontryagin bundle is replaced by the Whitney sum $\D L=\sD L\op_M\sJ^1 L$ equipped with the canonical $L$-valued pairing, and an analog of the Courant/Dorfman bracket \cite{Chen:2010}. An analog of a Dirac structure is then a maximal isotropic subbundle of $\D L$ whose sections are closed with respect to the bracket. This concept was introduced by Wade \cite{Wade:2000} for trivial line bundles, where
\[\mathcal{E}^1(M)=\D(\R_M)=\bl\sT M\op\R_M\br\op\bl\sT^*M\op\R_M\br.\]
She called them \emph{$\cE^1(M)$-Dirac structures}. The full line bundle version was introduced by Vitagliano \cite{Vitagliano:2018} under the name \emph{Dirac--Jacobi bundles}.
Chen and Liu, in turn, defined a bracket on the bundle $\sD E\op_M\sJ^1E$ for a vector bundle $E$ of arbitrary rank, and called the structure an \emph{omni-Lie algebroid}, since it is an `algebroid version' of Weinstein's \emph{omni-Lie algebras} \cite{Weinstein:2000}. The omni-Lie algebroid $\D L$ is an instance of an \emph{E-Courant algebroid} \cite{Chen:2010a} and of an \emph{AV-Courant algebroid} \cite{Li-Bland:2011}. Additionally, it is a \emph{contact Courant algebroid} in the sense of \cite{Grabowski:2013}, which, in fact, is a line bundle theoretic version of Courant--Jacobi algebroids \cite{Grabowski:2003}, called \emph{generalized Courant algebroids} in \cite{Nunes:2004}.
\end{remark}


\section{Jacobi bundles and Jacobi Hamiltonians}
A \emph{local (support preserving) Lie bracket} $J=\pb$ on sections of a line bundle $\zp:L\to M$ was studied by Kirillov \cite{Kirillov:1976} under the name \emph{local Lie algebra}. He proved that it is, in fact, given by a first-order bi-differential operator; for a purely algebraic generalization of this fact, see \cite{Grabowski:1992}. For this reason, such brackets have been called \emph{Kirillov brackets} in \cite{Bruce:2017,Grabowski:2013}. They were then studied by many authors (cf. \cite{Bruce:2017,Crainic:2015,Dazord:1997,Dazord:1991,Guedira:1984,Lichnerowicz:1983}) and called \emph{Jacobi bundles} by Marle \cite{Marle:1991}. We will use his terminology. More precisely, a \emph{Jacobi bundle} is a line bundle with a Lie bracket $\pb$ on its sections, represented by a bi-differential operator of first order.

Let us finally remark that the assumption of skew-symmetry of these (and also Lie algebroid) brackets is superfluous, as shown in \cite{Grabowski:2001a}.

\begin{example} In the case of the trivial line bundle $L=M\ti\R$, the Kirillov bracket is defined on the space $\Ci(M)$ of functions on the manifold $M$ and commonly called a \index{Jacobi bracket}\emph{Jacobi bracket}. It is represented by a pair of tensor fields $J\simeq(\zL,E)$ on $M$, where $\zL$ is a bi-vector field and $E$ is a vector field. The Jacobi bracket is then defined by
\be\label{jbr1} \{f,g\}=\{f,g\}_J=\bk{\zL}{\xd f\we\xd g}+fE(g)-gE(f).
\ee
In local coordinates,
\be\label{Jbloc}\{f,g\}(x)=\zL^{ij}(x)\frac{\pa f}{\pa x^i}(x)\frac{\pa g}{\pa x^j}(x)+
{E^i}(x)\left(f(x)\frac{\pa g}{\pa x^i}(x)-\frac{\pa f}{\pa x^i}(x)g(x)\right),
\ee
where $\zL^{ij}=-\zL^{ji}$. The Jacobi identity for the bracket forces the identities (cf. \cite{Lichnerowicz:1978})
\be\label{JS} \lna E,{\zL}\rna_{SN}=0\,,\quad \lna{\zL},{\zL}\rna_{SN}=-2E\we{\zL}\,,
\ee
where $\lna \cdot,\cdot \rna_{SN}$ is the Schouten--Nijenhuis  bracket. Jacobi structures of this type were introduced by Lichnerowicz \cite{Lichnerowicz:1978} (see also \cite{Dazord:1991}).
\end{example}
\begin{remark}
Jacobi brackets on trivial line bundles are often viewed as brackets on the algebra of smooth functions, generalizing Poisson brackets. In our opinion, this viewpoint is not quite correct because, in the purely algebraic picture, they are genuinely module-theoretic. The misunderstanding is provoked by the fact that the regular $C^\infty(M)$-module structure on $C^\infty(M)$ looks exactly like the multiplication in the algebra $C^\infty(M)$; however, we work in different categories. Morphisms in the category of modules are different from those in the category of rings. For instance, using the module-theoretic picture, we can take a nonvanishing function $a$ on $M$ as a basic section alternative to the constant 1. In this new trivialization, the Jacobi bracket (\ref{jbr1}) on $\Ci(M)$ reads
\[\{f,g\}'=a^{-1}\{af,ag\}=a\bk{\zL}{\xd f\we\xd g}+f\bl aE+i_{\xd a}\zL\br(g)-g\bl aE+i_{\xd a}\zL\br(f).\]
Of course, this is the same bracket on the $C^\infty(M)$-module $C^\infty(M)$ under the module automorphism $f\mapsto af$, but it is a different bracket on the algebra $C^\infty(M)$, as this module automorphism is not an algebra automorphism, if $a\ne 1$. The new bracket has different representatives $(\zL',E')$ in the new trivialization,
\be\label{ntens} \zL'=a\zL,\quad E'=aE+\zL^\#(\xd a).\ee
\end{remark}
\begin{example}\label{css}
A \emph{locally conformally symplectic structure} on an even-dimensional manifold $M$ is defined by a pair $(\zw,\za)$, where $\zw$ is a 2-form and $\za$ a 1-form, such that $\zw$ is everywhere of rank $2n=\dim(M)$, and
\be\label{cs} \xd\za =0, \quad \xd\zw=\za\we\zw.
\ee
The closed 1-form $\za$ is called the \emph{Lee form}. It defines the \emph{Lichnerowicz–de Rham differential} (also called the \emph{Morse–Novikov differential}),
\[\xd_\za(\zb)=\xd \zb-\za\we\zb,\]
satisfying $\xd_\za^2=0$. The condition for $\zw$ is now  $\xd_\za\zw=0$.
This construction can be extended to the case of an arbitrary Lie algebroid, and was used to define \emph{Jacobi algebroids} in \cite{Grabowski:2001,Iglesias:2001}. Roughly speaking, the Jacobi algebroids are linear Jacobi structures on vector bundles (see \cite{Iglesias:2000}). Jacobi structures on affine bundles have been studied in \cite{Grabowski:2007}.

\mn Let $E$ be the unique vector field and $\zL$ be the unique bivector field such that
\[i_E\,\zw = \za,\quad \zL=\zw^{-1}.\]
The latter means that
\[\zL^\#=\bl\zw^\flat\br^{-1},\quad\text{where}\quad\zw^\flat(X)=-i_X\zw=\zw(\cdot,X).\]
Then $(M, \zL, E)$ is a Jacobi manifold.
\end{example}
\begin{remark}\label{rSJ}
There is a Jacobi analog of the Schouten--Nijenhuis bracket called the \emph{Schouten--Jacobi bracket} $\Bo_{SJ}$  \cite{Grabowski:2003}, defined on first-order  multi-differential operators instead of multivector fields.
The Jacobi structure  $J\simeq(\zL,E)$ is represented by the bi-differential operator $J=\zL+I\we E$, and conditions (\ref{JS}) take the compact form,
\[\lna J,J\rna_{SJ}=0.\]
Here, $I$ is the identity understood as the 0-order differential operator on $\Ci(M)$ represented by multiplication by 1. For a survey of various brackets appearing in differential geometry, we refer to \cite{Grabowski:2013a}.
\end{remark}

\mn For any Jacobi bundle, the Lie bracket $\pb$ is represented by an anti-symmetric  bi-differential operator of first order,
\[J\in\Sec\bl\we^2(\sJ^1L)^*\ot_M L\br.\]
As $(\sJ^1L)^*\ot L=\sD L$, we can identify the Jacobi structure with a vector bundle morphism
\[
\xymatrix@C+40pt@R+15pt{
\sJ^1L \ar[d]^{\sj^1\zp}\ar[r]^{J^\#} & \sD L\ar[d]^{\zr}\\
M \ar@{.}[r] & M\,.}
\]
This is analogous to the case of Poisson structures, since, in the line bundle geometry, $\sJ^1L$ plays the role of the cotangent bundle, and $\sD L$ plays the role of the canonical Lie algebroid $\sT M$. For the trivial line bundle $L=M\ti\R$, we have canonical identifications, $\sD L=\sT M\ti\R$ and $\sJ^1L=\sT^*M\ti\R$.

By straightforward calculations, we get the following.
\begin{proposition} If in a chosen local trivialization of $L$ the Jacobi structure $J$ is represented by tensors $(\zL,E)$, then $J^\#:\sJ^1L\to\sD L=\sA\Lst $ takes the form
\be\label{redmap}J^\#(x^i,p_j,z)=\big(x^i,\zL^{kj}p_k+E^jz,-E^kp_k\big)\ee
in the adapted local coordinates $(x^i,p_j,z)$ in $\sJ^1L$ and $(x^i,\dot x^j,t)$ in $\sD L$.
\end{proposition}
\no Defining, as in Remark \ref{cover}, a two-sheeted cover $\tM\subset L$ of $M$ by means of a VB-metric on $L$, we obtain a two-sheeted cover of the Jacobi bundle $\pi:L\to M$ by the trivial Jacobi bundle $\tM\ti\R$. Indeed, for any $m\in\tM$, there exists a neighbourhood of $\pi(m)\in M$ and a unique local section $\zs_m$ of $L$ taking values in $\tM$. The Jacobi bracket $\pb_{\tM}$ of functions on $\tM$ is defined by
\[\{f,g\}_{\tM}\cdot\zs_m=\{f\,\zs_m,g\,\zs_m\},\]
in a neighbourhood of $m$. It is easy to see that the brackets $\{f,g\}_{\tM}$ agree on the intersection of such local neighbourhoods, so define a global Jacobi bracket of functions on $\tM$. It is represented by a pair of tensor fields $\bl\tilde\zL,\tilde E\br$ on $\tM$. In this way, we obtain the following.
\begin{proposition}\label{coverJ}
On every Jacobi bundle $(L,J)$, there exists an atlas $\{U_\za\ti\R\}$ of local trivializations of the line bundle $L$ such that the corresponding local Jacobi structures $(\zL_\za,E_\za)$ differ at most by sign on intersections.
\end{proposition}
\no Given a Jacobi bracket $\pb$ on sections of a line bundle $\zp:L\to M$, we view any section $\zs\in\Sec(L)$ as a Jacobi Hamiltonian. The corresponding \emph{Jacobi Hamiltonian vector field} $X^J_\zs$ on $M$ is, by definition, the symbol of the corresponding first-order linear differential operator,
\[D_\zs=\{\zs,\cdot\}:\Sec(L)\to\Sec(L).\]
In other words,
\be\label{JHvf} X^J_\zs=\sb\circ J^\#\bl\sj^1(\zs)\br,
\ee
where the symbol map $\sb:\sD L\to\sT M$ is the anchor of the gauge Lie algebroid $\sD L$ (see (\ref{sDsL})).

\mn In local coordinates, where the bracket reads as in (\ref{Jbloc}) and $\zs$ is represented by a function $H$ on $M$, we get
\[D_H=\left(\zL^{ij}(x)\frac{\pa H}{\pa x^i}(x)+H(x)E^j(x)\right)\pa_{x^j}-{E^i}(x)\frac{\pa H}{\pa x^i}(x)I,
\]
so
\be\label{JHvfloc}
X^J_H=\left(\zL^{ij}(x)\frac{\pa H}{\pa x^i}(x)+H(x)E^j(x)\right)\pa_{x^j}.
\ee
Since one can identify smooth sections $\zs$ of a line bundle $\zp:L\to M$ with smooth homogeneous functions $\zi_\zs$ of degree one on the dual bundle $\zt:L^*\to M$, and further also with 1-homogeneous functions on the principal $\R^\ti$-bundle $\zt:\Lst\to M$, given a Jacobi bracket $\pb$ on sections of $L$, we can try to define a Poisson bracket $\{\cdot,\cdot\}_\zP$ on $L^*$ by using the expression
\begin{equation}\label{e1}
\iota_{\{\zs,\zs'\}} = \{\iota_{\zs}, \iota_{\zs'}\}_{\zP}.
\end{equation}
However, unlike the case of a Lie algebroid, the corresponding Poisson tensor $\zP$ is generally singular at points of the zero-section. Therefore, one has to define a Poisson tensor on the $\Rt$-principal bundle $P=\Lst=L^*\setminus 0_M$ instead. Indeed, in coordinates $(x^i,s)$ on $L^*$, dual to $(x^i,z)$ on $L$, we get
\begin{equation}\label{homP}
\zP(x,s)=\frac{1}{2s}\zL^{ij}(x)\pa_{x^i}\we\pa_{x^j}+{E^i}(x)\pa_s\we\pa_{x^i}\,.
\end{equation}
This identification allows for a very useful characterization of Jacobi brackets in terms of Poisson brackets (cf. \cite{Grabowski:2013, Marle:1991}).
\begin{definition}[\cite{Grabowski:2013}]
A \emph{Poisson $\R^\ti$-bundle} is a principal $\R^\ti$-bundle $(P,h)$ equipped with a Poisson  structure $\zP$ which is homogeneous of degree $-1$, i.e.,
\[(h_s)^*(\zP)=(h_s)_*^{-1}(\zP)=s^{-1}\cdot\zP.\]
A \emph{morphism of Poisson $\Rt$-bundles} $\phi: P\rightarrow P'$ is a morphism of principal $\Rt$-bundles which is simultaneously a Poisson morphism.
\end{definition}

\no In what follows, Poisson tensors which are homogeneous of degree $-1$ we will often call just \emph{homogeneous}. The corresponding Poisson bracket is closed on 1-homogeneous functions. In particular, $\R^n\ti\R^\ti$ with coordinates $(x^i,s)$ and the trivial $\Rt$-principal bundle structure, equipped with a Poisson tensor of the form (\ref{homP}), is a basic example of a Poisson $ \R^\ti$-bundle. Summarizing our observations, we get the following.
\begin{proposition}
There is a one-to-one correspondence between Jacobi brackets $\pb$ on a line bundle $L\rightarrow M$ and homogeneous Poisson tensors $\zP$ on the principal bundle $P=\Lst$, given by (\ref{e1}).
\end{proposition}
\no For an NQ-version of the above proposition, we refer to \cite{Mehta:2013}. Note that Jacobi structures, exactly as Poisson structures \cite{Grabowski:1997,Grabowski:1995}, can be lifted to tangent bundles \cite{Cosmo:2025,Grabowski:2001}. For a characterization of Poisson and Jacobi brackets in terms of maps $\zP^\#$ and $J^\#$, we refer to \cite{Grabowski:2003a}.

\mn \emph{Jacobi Hamiltonian mechanics} on a Jacobi bundle $(L,\pb)$ can therefore be viewed as the homogeneous Poisson--Hamiltonian mechanics on $(\Lst,\zP)$: Hamiltonians are 1-homogeneous functions $\hH$ on $\Lst$. Since the Poisson tensor $\zP$ is homogeneous of degree $(-1)$, the classical Poisson--Hamiltonian vector field $X_\hH=i_{\xd\hH}\zP$ is homogeneous of degree $0$, so $\Rt$-invariant, thus projectable. Its projection, $\sT\zt(X_\hH)$, is exactly the Jacobi Hamiltonian vector field (\ref{JHvf}), where $\zi_\zs=\hH$.

\mn In coordinates $(x^i,s)$, associated with a local trivialization of $\Lst$,
the 1-homogeneous Hamiltonian $\hH$ takes the form $\hH(x,s)=sH(x)$, for some `Hamiltonian' $H:M\to\R$. The Poisson Hamiltonian vector field reads
\[X_\hH=\left(\zL^{ij}(x)\frac{\pa H}{\pa x^i}(x)+E^j(x)H(x)\right)\pa_{x^j}-{E^i}(x)\frac{\pa H}{\pa x^i}(x)s\pa_s,\]
and projects onto the vector field (\ref{JHvfloc}) on $M$. Note that $H$ is not a constant of motion,
$X^J_H(H)=HE(H)$, and depends on the trivialization.

\mn However, for $0$ being a regular value of $H$, the dynamics is tangent to the submanifold $M_0=H^{-1}(\{0\})$. In fact, it is the restriction to $M_0$ of the \emph{evolution vector field},
\be\label{ev0} \cE_H=X^J_H-HE=i_{\xd H}\zL.\ee
In coordinates,
\be\label{evvf}
\cE_H=\zL^{ij}(x)\frac{\pa H}{\pa x^i}(x)\pa_{x^j}.
\ee
This vector field preserves the `Hamiltonian' $H$; however, it is inextricably linked to the trivialization.

\mn Since in Poisson Hamiltonian mechanics we have
\[[X_\hH,X_{\hat F}]=X_{\{\hH,\hat F\}_\zP},\]
and the Lie bracket of projectable vector fields projects onto the Lie bracket of their projections, we get
\be\label{invol}
[X^J_\zs,X^J_{\zs'}]=X^J_{\{\zs,\zs'\}}.
\ee
Hence the distribution $\zq_J$ spanned by the Jacobi Hamiltonian vector fields is involutive. As it is locally finitely generated (by a local basis of sections of $\sJ^1L$), it is integrable (see \cite{Stefan:1974,Sussmann:1973}), and its leaves (maximal integral submanifolds of $\zq_J$) form a \emph{generalized foliation} $\cF_J$ in the sense of Stefan--Sussmann.

\mn Note that the described correspondence between homogeneous Poisson structures on $\Rt$-bundles and Jacobi bundles has its local counterpart (cf. \cite{Dazord:1991}).
\begin{proposition}\label{hPj} Let $M\subset N$ be a codimension-1 submanifold in a Poisson manifold $(N,\zP)$, and $\n$ be a vector field on $N$ such that $\n$ is transversal to $M$. If $\zP$ is $\n$-homogeneous, $\Ll_\n\zP=-\zP$, in a neighbourhood of $M$, then there is a tubular neighbourhood $U$ of $M$ in $N$ such that any function $f$ on $M$ has a unique homogeneous extension $\tilde f$ to $U$, $\n(\tilde f)=\tilde f$,  and the bracket on $\Ci(M)$ defined by
\be\label{hex}\{f,g\}=\{\tilde f,\tilde g\}_\zP\,\big|_M\ee
is a Jacobi bracket.
\end{proposition}
\no In geometric terms, the Jacobi structure on $M$ is given by the bi-differential operator $J(\zP)=\zP^0+I\we\zP^1$, where
$\zP=\zP^0+\n\we\zP^1$ is the canonical decomposition of the bivector $\zP$ at points of $M$, relative to the decomposition
\[\sT N\,\big|_M=\sT M\op_M\la\n\ran.\]
In \cite{Grabowski:2004a}, the correspondence $\zP\mapsto J(\zP)$ was generalized to all multivector fields and shown to be a homomorphism from the Schouten to the Schouten--Jacobi bracket (cf. Remark \ref{rSJ}),
\[\lna J(\zP),J(\zP')\rna_{SJ}=J\bl\lna \zP,\zP'\rna_{SN}\br.\]

\subsection{Locally conformally symplectic mechanics}
Locally conformally symplectic (LCS) Hamiltonian mechanics is the even-dimensional counterpart of contact Hamiltonian mechanics: both are the transitive cases of Jacobi mechanics. A \emph{transitive Jacobi bundle} is a Jacobi bundle  $(L,J)$ for which Jacobi Hamiltonian vector fields span the whole tangent bundle $\sT M$, $\zq_J=\sT M$. This family splits into two separate and qualitatively different classes: $\dim(M)=2k$ and $\dim(M)=2k+1$. The second one is related to the contact geometry and will be studied in more depth in the next section. Here, we will be interested in the first case, related to the locally conformally symplectic geometry.

\mn The corresponding homogeneous Poisson tensor $\zP$ on $P=\Lst$ has rank at least $2k$, so exactly $2k$, as the rank must be even and $\Lst$ has dimension $2k+1$. Its characteristic distribution $C=\im(\Pi^\sharp)$ is then complementary to the vertical distribution:
\begin{equation}\label{split}
\sT P=C\oplus\la\n\ran.
\end{equation}
\begin{proposition}
Under condition \eqref{split}, there is a canonical principal connection form $\theta$ and a canonical horizontal $1$-homogeneous two-form $\Omega$ on $P$ such that
\begin{equation}\label{eqs}
 \xd\theta=0,\qquad \xd\Omega=\theta\wedge\Omega,\qquad
 i_\n\Omega=0,\qquad \theta(\n)=1.
\end{equation}
Moreover, $\Omega|_{C}$ is nondegenerate. Conversely, such a pair $(\Omega,\zvy)$, with an invariant $\theta$ and a 1-homogeneous $\Omega$, determines a homogeneous Poisson bivector $\zP$ satisfying \eqref{split}.
\end{proposition}

\begin{proof}
The homogeneity of $\Pi$ implies that $C$ is invariant under the principal action, and the Poisson condition implies that $C$ is integrable. Thus $C$ is the horizontal distribution of a flat principal connection. Its
connection form is characterized by
\[
 \ker\theta=C,\qquad \theta(\n)=1.
\]
Since the structure group is Abelian, flatness gives $\xd\theta=0$.

\mn We can invert $\Pi$ along $C$ to obtain its leafwise symplectic form, and extend this form to $\sT P$ using \eqref{split}, by requiring $i_\n\Omega=0$. The convention for the inversion is
\[i_{\Pi^\sharp(\eta)}\Omega=-\eta\,\big|_{C}\]
on $C$, where $\Pi^\sharp(\eta)=i_\eta\Pi$. The homogeneity of $\Pi$ gives the homogeneity of $\zW$. By Cartan's formula,
\[
 i_\n \xd\Omega=\Ll_\n\Omega=\Omega
 =i_\n(\theta\wedge\Omega).
\]
Moreover, both $\xd\Omega$ and $\theta\wedge\Omega$ vanish on triples of horizontal vectors, the former because the leaves of $C$ are symplectic. By \eqref{split}, this proves $\xd\Omega=\theta\wedge\Omega$.

\mn Conversely, $\xd\theta=0$ implies that $\ker\theta$ is integrable, and $\xd\Omega=\theta\wedge\Omega$ implies that $\Omega$ restricts to a closed nondegenerate form on every leaf. Its leafwise inverse is therefore a homogeneous
Poisson bivector.

\end{proof}

\mn In the local trivialization, we have $\zW(x,s)=s\cdot\zw(x)$ and $\zvy(x,s)=\xd s/s+\za(x)$, where the 2-form $\zw$ is nondegenerate, and
\[ \xd\omega=\za\we\omega,\quad \xd\za=0,\]
so $(\zw,\za)$ is a conformally symplectic structure (cf. Example \ref{css}). Of course, this locally conformally symplectic structure depends on the trivialization, which explains the name \emph{locally conformally symplectic (LCS) structure} for our transitive Jacobi bundle.

\mn Note that working locally, we can assume that the closed form $\za$ is exact, $\za=\xd f$. If we now change the trivialization using the factor $e^{f}$, we get
$\zw'=e^{-f}\zw$ and $\za'=\za-\xd f=0$. Since
\[\xd\zw'=-e^{-f}\xd f\we\zw+e^{-f}\za\we\zw=0,\]
the form $\zw'$ is symplectic.
In the contravariant picture, $\zL'=(\zw')^{-1}$, the Jacobi structure is just $(\zL',0)$, where $\zL'$ is a nondegenerate Poisson structure on $M$. This observation has already been made by Kirillov \cite{Kirillov:1976}.

\mn The above computation shows that local trivializations with $\za=0$ always exist, and that any two of them differ on the intersection of their domains by a locally constant factor. Thus, we get the following.
\begin{proposition}\label{coverlcs}
For every locally conformally symplectic structure on a manifold $M$, there exists an atlas $\{(U_a,\zw_a)\}$ of local trivializations of the LCS structure with symplectic forms $\zw_a$ such that $\zw_b=c_b^a\zw_a$ on $U_a\cap U_b$, where $c_b^a$ are non-zero locally constant functions.
\end{proposition}
\no This observation is extremely useful in applications: we work locally with standard symplectic structures.

\mn In the case of LCS structures, a Hamiltonian system  can be described in covariant terms of $(\zW,\zvy)$ on $\Lst$. As the kernel of the 2-form $\zW$ is spanned by the Euler vector field $\n$, to get the Hamiltonian vector field $X_\hH=i_{\xd\hH}\zP$ of a homogeneous Hamiltonian $\hH$ out of $\zW$, we must project $\xd\hH$ to the horizontal distribution, i.e., to take $\xd\hH-\hH\zvy$, and apply the inverse of $\zW^\flat$. In other words,
\[i_{X_\hH}\zW=-\xd\hH+\hH\zvy.\]
As $X_\hH$ is invariant, it projects onto the LCS Hamiltonian vector field $X^J_\hH$. In a local trivialization, $\hH(x,s)=sH(x)$, we get $X_H$ satisfying
\[
 i_{X_H}\omega=-\xd H+H\za.
\]
Of course, in the symplectic trivialization $(\zw,0)$, $X_H$ is simply the standard Hamiltonian vector field of $H$ with respect to $\zw$, so the situation is fully classical.

\mn The mechanical literature includes the foundational treatment by Vaisman \cite{Vaisman:1985}, symmetry reduction \cite{Haller:2001}, Hamilton--Jacobi theory and time-dependent mechanics \cite{Esen:2021b,Zajac:2023}, dissipation and conservation \cite{Allais:2024}, variational principles and kinetic theory \cite{Esen:2024a}, discrete mechanics \cite{Esen:2024b}, and symmetries and canonoid transformations \cite{Carinena:2025,Azuaje:2026}. In particular, \cite{Allais:2024} explicitly compares LCS dynamics with contact and symplectic dynamics. Most of these mechanical treatments use the Lee-form formulation rather than general Jacobi line bundles.

\begin{example}[Gaussian isokinetic thermostat]
On $\zp_Q:\sT^*Q\to Q$, with canonical Liouville one-form $\zvy_Q$ and a closed one-form $\beta$ on $Q$, set $\alpha=\pi^*_Q\beta$ and
\[
 \omega=\xd_\alpha\zvy_Q=\xd\zvy_Q-\alpha\wedge\zvy_Q=\zw_Q-\alpha\wedge\zvy_Q,
\]
where $\zw_Q$ is the canonical symplectic form on $\sT^*Q$. This is a nondegenerate LCS form. For a flat configuration torus $Q$ with unit masses and the standard flat covariant metric $\bk{\cdot}{\cdot}$, take $H=(\nm{p}^2-1)/2$, where $\nm{p}^2=\bk{p}{p}$. On $H=0$, the LCS Hamilton equations become
\[
 \dot q=p,\qquad \dot p=\bk{p}{\zb}p-\zb,\qquad \nm{p}=1.
\]
The thermostat term maintains constant kinetic energy even in the presence of the external force. A nonzero constant $\beta$ on the torus gives a genuinely non-exact Lee form. For thermostatted dynamics, including Gaussian isokinetic and Nos\'e--Hoover systems, see \cite{Wojtkowski:1998}.
\end{example}

\section{Contact structures and contact Hamiltonians}
Contact Hamiltonian systems are frequently presented as a natural framework for dissipative dynamics. Although we believe that this interpretation should not be taken too literally, the resulting geometric formalism is elegant and deserves to be studied in its own right. In this section, we present a coordinate-free introduction to contact Hamiltonian mechanics in full generality, i.e., for general (distributional) contact structures.

A general \index{contact!structure}\emph{contact structure} is understood as a \index{contact!distribution} \emph{contact distribution}, i.e., a \emph{maximally nonintegrable} corank-1 distribution $C\subset\sT M$ on a manifold $M$ of odd dimension $2n+1$. Historically, the hyperplanes forming this distribution were called \emph{contact elements}. There is a canonical projection $\boldsymbol\zh:\sT M\to L$ onto the line bundle $L=\sT M/C$. The maximal non-integrability means that the bilinear map
\be\label{varphi}\zw_C:C\ti_M C\to L\,,\quad \zw_C(X,Y)=\boldsymbol\zh([X,Y])\ee
is non-degenerate. Here, $[X,Y]$ is the Lie bracket of vector fields. Note that $\zw_C$ is well defined as a bilinear map on $C$. The distribution $C$ is locally the kernel of a non-vanishing one-form $\eta$ on $M$, and the maximal non-integrability condition can be expressed as
\begin{equation}\label{e:23}
\eta\wedge(\xd\eta)^n\neq 0.
\end{equation}
Equivalently,
\begin{equation}\label{e:23a}
\ker(\eta)\cap\ker(\xd\eta)=\{0\},
\end{equation}
i.e., $\xd\zh$ is nondegenerate on $C=\ker(\zh)$.
Such a 1-form is called a \emph{contact form} and is not uniquely determined by $C$, since the kernels of $\eta$ and $f\eta$ are the same, provided $f$ is a non-vanishing function; we have a conformal class of equivalent contact forms. Moreover, a global contact form $\zh$ such that $C=\ker(\zh)$ need not exist. If such a contact form exists, we call the contact structure \emph{trivializable} or \emph{coorientable}, and fixing $\zh$ we obtain a \emph{trivial} (\emph{cooriented}) contact structure $(M,\zh)$.

\mn Diffeomorphisms of $M$ preserving the contact distribution are called \emph{contactomorphisms}. For a trivializable contact structure, they respect the corresponding conformal class of contact forms, but each contact form is preserved only up to a conformal factor. Consequently, a \emph{contact vector field} on $(M,C)$ is a vector field $X$ on $M$ whose flow consists of contactomorphisms. In other words, $[X,Y]\in C$ for each vector field $Y\in C$. For brevity, we write $\Ll_X(C)\subset C$. It is obvious that the vector space $\on{CV}(M,C)$ of contact vector fields is closed with respect to the Lie bracket of vector fields.

\mn Most papers dealing with contact mechanics use a fixed global contact form $\zh$. This induces a trivialization of $L=\sT M/C$,
\[ \sT M/C\ni[v]\mapsto \bl\zt_M(v),\zh(v)\br\in M\ti\R,
\]
and fixes a volume form $\zh\we(\xd\zh)^n$ on $M$. A canonical object associated with a contact form $\zh$ is the \emph{Reeb vector field} $\cR$, uniquely determined by the equations
\be\label{reeb}i_\cR\zh=1,\quad i_\cR\xd\zh=0.\ee
However, even in coorientable cases this vector field strongly depends on the particular choice of the local trivialization.
\begin{example}\label{JR} Let $Q$ be a manifold  of dimension $n$ and $M=\sT^*Q\ti\R$. The 1-form $\zh(x,z)=\xd z-\zvy_Q(x)$, where $\zvy_Q$ is the Liouville 1-form on $\sT^*Q$, is a contact 1-form on $M$. Using Darboux coordinates $(q^i,p_j)$ on $\sT^*Q$, we can express $\zh$ as
\be\label{DT}
\zh=\xd z-p_i\,\xd q^i\,.
\ee
The Reeb vector field is $\cR=\pa_z$, and the contact distribution $C=\ker(\zh)$ is spanned by the vector fields
\be\label{tder} C=\La \pa_{p_i}, \pa_{q^j}+p_j\pa_z\Ra,\quad i,j=1,\dots,n.
\ee
Note that $\sT^*Q\ti\R$ is nothing but the first jet bundle $\sJ^1L$ for the trivial line bundle $L=Q\ti\R$ with coordinates $(q^i,z)$. With this identification, the vector fields $\pa_{q^j}+p_j\pa_z$ are often called \emph{total derivatives}, and $C$ is a particular case of the \emph{Cartan distribution} on a jet bundle.

\end{example}
\no A fundamental result in contact geometry, the \emph{contact Darboux Theorem}, says that all contact forms in dimension $2n+1$ read locally as in (\ref{DT}). The corresponding local coordinates are called \emph{Darboux coordinates} for $\zh$.

\begin{example}\label{Mob}
In the above example, let $Q$ be the interval $(0,3/2)$, and consider two contact forms on $M=\sT^*Q\ti\R$:
\[\zh=\xd z-p\,\xd q,\quad \zh'=-\zh=-\xd z+p\,\xd q.\]
They are in the same conformal class, so they define the same contact distribution $C=\ker(\zh)=\ker(\zh')$. If we now construct a new manifold $M'$ by gluing the open submanifolds $\cO,\cU\subset M$ defined by the conditions $q\in(0,1/2)$ and $q\in(1,3/2)$, respectively, by means of the diffeomorphism
\[\psi:\cU\ni(q,p,z)\mapsto (q-1,-p,-z)\in\cO,\]
then we get a new contact manifold, as $\psi$ respects $C$.

On the other hand, this contact structure is not coorientable, as any 1-form $f\zh$ on $M$ in the conformal class of $\zh$ and invariant with respect to $\psi$ must vanish at some point. Note that the contact manifold $M'$ is $\sJ^1B$, where $B$ is the non-trivializable line bundle over the circle $S^1$, represented by the M\"obius strip obtained by gluing the ends of the strip $(0,3/2)\ti\R$ with the opposite orientation, $(q,z)\mapsto(q-1,-z)$.
\end{example}

\begin{remark}
It is obvious that the Reeb vector field is nowhere vanishing. A long-standing open problem concerning the Reeb dynamics is the so-called \emph{Weinstein Conjecture}, stating that for contact forms on compact manifolds, the corresponding Reeb vector fields carry at least one periodic orbit. In \cite{Weinstein:1979}, it was supposed additionally that $\sH^1(M;\R)=0$ because the author suspected the existence of a counterexample for a torus. The counterexample turned out to be wrong, and the assumption was finally dropped. The conjecture has been proved in several cases, in particular for all closed 3-dimensional manifolds \cite{Taubes:2007}. The origins and the history of the Weinstein Conjecture are nicely described in \cite{Pasquotto:2012}.
\end{remark}
\begin{remark}\label{rme} If the rank-1 foliation consisting of trajectories of the Reeb vector field $\cR$ is simple (such contact manifolds are called \emph{regular}), so that the set of leaves $N=M/\cR$ is a manifold, the presymplectic 2-form $\xd\zh$ on $M$ can be reduced to a symplectic form $\zw_N=(\xd\zh)^{red}$ on $N$. The contact manifold $(M,\zh)$ is called a \emph{contactification of the symplectic manifold $(N,\zw_N)$} (cf. \cite{Grabowska:2024a}). In other words, $\zp_N^*(\zw_N)=\xd\zh$, where $\zp_N:M\to N=M/\cR$ is the canonical projection. Replacing $\zh$ by $-\zh$, one can equally well require $\xd\zh=-\zp_N^*(\zw_N)$; this is the case for the form $\zh=\xd z-\zvy_Q$ on $\sT^*Q\ti\R$ and $\zw_Q=\xd\zvy_Q$. Canonical examples are unit spheres in $\C^n$, which are contactifications of complex projective spaces. The latter represent manifolds of pure states for quantum mechanics in finite dimensions (see, e.g., \cite{Grabowski:2005}). Compact regular contact manifolds can be used for developing a Lagrangian picture for a class of compact symplectic manifolds (cf. \cite{Grabowska:2024, Severa:1999}). On the other hand, general compact symplectic manifolds are not natural playgrounds for Lagrangian mechanics, since they do not admit potentials; the symplectic structures are not exact.

\mn In fact, compact regular contact manifolds are \emph{prequantizations} of the reduced symplectic manifolds. This is due to a powerful result of Boothby and Wang \cite{Boothby:1958} saying that, for each regular compact contact manifold $(M,\zh)$, the fibration $\zt:M\to M/\cR$ is, in fact, a $U(1)$-principal bundle with respect to a $U(1)$-action respecting $\zh$. We also speak about a \emph{principal contactification} of the symplectic manifold $(N,\zw_N)$. In this case, the symplectic form $\zw_N$ is \emph{integral}, which physicists usually write as
\[\big[\zw_N/2\pi\hbar\big]\in\sH^2(N,\Z),\]
and call the \emph{Dirac quantization condition}.

The Boothby--Wang picture has been extended to the case of regular contact manifolds whose Reeb vector field is complete \cite{Grabowska:2026} (on compact manifolds this condition is satisfied automatically), which includes regular contact manifolds being principal bundles with the structure group $(\R,+)$. Let us finally remark that a sort of `prequantization' of Poisson structures is defined as principal regular Jacobi structures in \cite{Chinea:1996}.

\end{remark}
\no A natural approach to contact Hamiltonian mechanics on general contact manifolds $(M,C)$ is based on the observation that contact manifolds are nothing but homogeneous symplectic manifolds. In other words, contact geometry is not an odd-dimensional counterpart of symplectic geometry, but a particular part of the latter. This approach goes back to Arnold \cite{Arnold:1989} and Marle \cite{Marle:1991}, and was further developed by many authors (see, e.g., \cite{Bruce:2017,Grabowska:2022,Grabowska:2023,Grabowska:2024,Grabowska:2024a,Grabowski:2013}).
It is based on the following observation.
\begin{proposition} Let $\zh$ be a 1-form on a manifold $M$. The following are equivalent:
\begin{description}
\item{(a)} The 1-form $\zh$ is a contact form;
\item{(b)} The two-form
\be\label{sptz}\zw_\zh(x,s)=\xd(s\cdot\zh)=\xd s\we\zh(x)+s\cdot\xd\zh(x)
\ee
on $\bar M=M\ti\Rt$ is symplectic.
\end{description}
\no Consequently, a corank-1 distribution $C\subset\sT M$ is contact if and only if $\bl C^o\br^\ti\subset\sT^*M$ is a symplectic submanifold, i.e., the restriction $\zw$ of the canonical symplectic form $\zw_M$ on $\sT^*M$ to $\bl C^o\br^\ti$ is symplectic. Here, $C^o\subset\sT^*M$ denotes the annihilator of the distribution $C$.
\end{proposition}
\begin{proof} It is clear that $\zw_\zh$ is nondegenerate if and only if $\ker(\eta)\cap\ker(\xd\eta)=\{0\}$. The second part follows because $C^o$ is, at least locally, spanned by a contact form $\zh$ with $\ker(\zh)=C$, and
\[M\ti\Rt\ni(x,s)\mapsto s\cdot\zh(x)\]
is a local trivialization of $\bl C^o\br^\ti$.

\end{proof}
\begin{remark}
Note that $C^o$ is canonically identified with $L^*$, where $L$ is the line bundle $\sT M/C$. Indeed, any $\za_x\in C^o_x$ is identified with a linear functional on $L_x$ by
\[\za_x\bl[Y_x]\br=\za_x(Y_x).\]
This is well defined, as $\za_x$ vanishes on $C$.
\end{remark}
\begin{example}\label{exe} For the canonical Darboux contact form $\zh=\xd z-p_i\xd q^i$, we get the symplectic form on $\sT^*\R^n\ti\R\ti\Rt$, which reads
\[\zw_\zh=\xd s\we(\xd z-p_i\xd q^i)-s\,\xd p_i\we\xd q^i=\xd s\we\xd z+\xd q^i\we\xd(sp_i)\,.\]
The corresponding Poisson tensor is $\pa_s\we\pa_z+\pa_{q^i}\we\pa_{sp_i}$, and in the original coordinates it takes the form
\[\zP=\frac{1}{s}\bl\pa_{q^i}+p_i\pa_z\br\we\pa_{p_i}+\pa_s\we\pa_z.\]
Hence, the corresponding Jacobi structure consists of tensor fields
\[\zL=\bl\pa_{q^i}+p_i\pa_z\br\we\pa_{p_i},\quad E=\pa_z.\]
\end{example}
\no The symplectic manifold
\be\label{csc}\big(\big(C^o\big)^\ti,\zw\big)
\ee
was called the \emph{symplectization} of $(M,C)$ by Arnold \cite{Arnold:1989}. The trivial bundle $M\ti\Rt$ is a disjoint union of two symplectomorphic open submanifolds $M\ti\R_+$ and $M\ti\R_-$. The multiplicative group $\R_+$ of positive reals is isomorphic to the additive group $\R$ \emph{via} the exponential map and, in the literature, symplectizations of cooriented contact manifolds $(M,\zh)$ are usually written as the symplectic forms
\be\label{tc}\zw(x,t)=e^t\bl \xd t\we\zh(x)+\xd\zh(x)\br
\ee
on $M\ti\R$.

\mn An important geometric ingredient of the symplectization is that the symplectic form $\zw$ is 1-homogeneous on the $\Rt$-bundle $\big(C^o\big)^\ti$. This suggests the following concept \cite{Grabowski:2013}.
\begin{definition}
A \emph{symplectic $\Rt$-bundle} is an $\Rt$-principal bundle $\zt:P\to M$ equipped with a 1-homogeneous symplectic form $\zw$, i.e., $h_\zn^*(\zw)=\zn\cdot\zw$, where $h:\Rt\ti P\to P$ is the principal action.

\mn An \emph{isomorphism of symplectic $\Rt$-principal bundles} $(P_i,M_i,\zw_i)$, $i=1,2$, is an isomorphism
\be\label{cms}
\xymatrix@C+30pt@R+10pt{
 P_1 \ar[r]^{\Phi}\ar[d]_{\zp_1} & P_2\ar[d]^{\zp_2} \\
M_1 \ar[r]^{\zf} & M_2}
\ee
of the $\Rt$-principal bundles $\zp_1:P_1\to M_1$ and $\zp_2:P_2\to M_2$
such that $\Phi^*(\zw_2)=\zw_1$.
\end{definition}
\no Let $\zvy$ denote the semibasic one-form $i_{\n}\zw$. It is easy to see that $\zvy$ is a vector potential for $\zw$, $\xd\zvy=\zw$. The form $\zvy$ is called the \emph{Liouville one-form}, as in the canonical model, $P=(C^o)^\ti$, it is the restriction to $P$ of the Liouville form $\zvy_M$ on $\sT^*M$.
In bundle coordinates $(x^a,s)$ associated with a local trivialization $\zt^{-1}(U)=U\ti\Rt$, we have
\[\n(x,s)=s\pa_s,\quad \zvy(x,s)=s\zh(x),\]
where $\zh$ is a local contact form on $U$. Consequently,
\be\label{css1}\zw(x,s)=\xd s\we\zh(x)+s\cdot\xd\zh(x),\ee
and $C=\ker(\zh)$ is a local contact distribution which does not depend on the choice of the trivialization.

This means that there exists a contact structure $C$ on $M$ canonically associated with any symplectic $\Rt$-bundle over $M$,
\be\label{tC}C=\sT\zt\bl\ker(\zvy)\br.\ee
We call $(P,\zw)$ a \emph{symplectic cover} of $(M,C)$. All symplectic covers are isomorphic to the canonical model (\ref{csc}), but some models can be more useful in some applications. The following observation is crucial for the `homogeneous approach' to contact geometry.
\begin{theorem}\label{red}
There is a canonical one-to-one correspondence between contact structures $C\subset\sT M$ on a manifold $M$ and symplectic $\Rt$-principal bundles over $M$. In this correspondence,  the canonical symplectic $\Rt$-principal bundle associated with $C$ is $(C^o)^\ti\subset\sT^*M$ equipped with the restriction of the canonical symplectic form $\zw_M$, where $C^o\subset\sT^*M$ is the annihilator of $C$.

\mn Let $(P_i,\zw_i)$ be a symplectic cover of a contact structure $(M_i,C_i)$, $i=1,2$. If (\ref{cms}) is an isomorphism of symplectic $\Rt$-bundles, then $\zf$ is a contactomorphism of the corresponding contact structures on $M_1$ and $M_2$. Conversely, any contactomorphism $\zf:M_1\to M_2$ is covered by a unique isomorphism
\[
\xymatrix@C+30pt@R+10pt{
 P_1 \ar[r]^{\wt{\zf}}\ar[d]_{\zt_1} & P_2\ar[d]^{\zt_2} \\
M_1 \ar[r]^{\zf} & M_2}
\]
of symplectic $\Rt$-bundles.
\end{theorem}
\begin{remark}
As in the case of a general Jacobi bundle (cf. Proposition \ref{coverJ}), we have double covers of contact manifolds $(M,C)$ by compatible trivial contact structures $(\tM,\tilde\zh)$. More precisely, if $\tM\subset\Lst$, where $L=\sT M/C$, is a double cover of $M$ induced from a VB-norm on $L^*$,
\[\tM=\{y\in\Lst\,|\,\nm{y}=1\},\]
then the restriction $\tilde\zh$ of the Liouville 1-form $\zvy$ on $\Lst$ yields a contact form on $\tM$. Moreover, the associated contact distribution $\tilde C=\ker(\tilde\zh)$ projects onto $C$ under the local diffeomorphism $\zt:\tM\to M$ (cf. (\ref{tC})). Such contact forms can play the role of `trivializations' of nontrivial contact structures. Indeed, they lead to local trivializations $\{U_\za\ti\Rt\}_{\za\in A}$ of the $\Rt$-bundle $\Lst$, equipped with contact forms $\zh_\za$ such that
\[\ker(\zh_\za)=C\,\big|_{U_\za},\]
and give rise to a global `paired' contact one-form on $M$, in the sense that $\zh_\zb=\pm\zh_\za$ on $U_\za\cap U_\zb$.

\mn Of course this `trivialization' is not canonical, as it depends on the choice of the VB-metric on $L^*$ (or $L$). However, if the contact manifold $(M,C)$ is additionally equipped with a Riemannian metric (as is the case for \emph{Sasakian manifolds}), then the metric on $L$, and thus $L^*$, is canonical, since $L=\sT M/C$ is, in this case, identified with the distribution $C^\perp$ orthogonal to $C$, $\sT M=C\op_MC^\perp$. This idea was used in \cite{Grabowska:2026a} to define Sasaki structures on general contact manifolds. There is a huge literature on Sasakian manifolds, `odd-dimensional analogs' of K\"ahler manifolds, but it concentrates almost exclusively on the cooriented case (see \cite{Boyer:2008}).
\end{remark}
\no Generally, it is much more convenient to work with homogeneous symplectic structures than with contact structures themselves, reducing the contact geometry to a homogeneous part of symplectic geometry, since concepts and methods of symplectic geometry are simpler and better known. There is a whole contact-symplectic dictionary which translates the contact geometry into the symplectic one.
\begin{example}
For a manifold $M$, the cotangent bundle  $\sT^*M$ with the zero-section removed, $(\sT^*M)^\ti$, is an $\Rt$-bundle with respect to the multiplication by reals in $\sT^*M$. The canonical symplectic form $\zw_M$ restricted to $(\sT^*M)^\ti$ is still symplectic and 1-homogeneous, so we deal with a symplectic $\Rt$-bundle. This defines a canonical contact structure on the projectivized cotangent bundle
$\Pe\sT^*M=(\sT^*M)^\ti/\Rt$.
\end{example}
\begin{example}\label{conjetb}
Let $\zt:L\to M$ be a line bundle and $\Lst=\bl L^*\br^\ti$ with the principal $\Rt$-action $h$. It is easy to see that the canonical symplectic form $\zw_\Lst$ on $\sT^*\Lst$ is 1-homogeneous with respect to the lifted principal $\Rt$-action $\dts h$. Therefore, we have a canonical contact structure on the first jet bundle $\sT^*\Lst/\Rt=\sJ^1L$.

\mn It has been proved in \cite{Grabowski:2013} that any linear contact structure on a vector bundle $\zp:E\to M$ is of this form. In simple terms, the linearity of $C\subset\sT E$ means that $C$ is a double vector subbundle of the double vector bundle $\sT E$, i.e., it is a vector subbundle also for the vector bundle structure $\sT\zp:\sT E\to\sT M$. This is a contact analog of the well-known fact that any linear symplectic structure is isomorphic to a cotangent bundle. For a natural and simple approach to double vector bundles, we refer to \cite{Grabowski:2009}.

In the case of the trivial line bundle $L=M\times \R$, we have $\sJ^1L\simeq \sT^\ast M\times\R$ and the contact structure is trivial with $\eta=\xd z-\theta_M$, where $\theta_M=p_i\,\xd q^i$ is the canonical Liouville 1-form on $\sT^\ast M$ (cf. Example \ref{JR}).
\end{example}
\no In terms of symplectic covers $(P,\zw)$ of contact manifolds $(M,C)$, many concepts from contact geometry get a clear symplectic meaning. For instance, there is a canonical one-to-one correspondence between submanifolds $N$ of $M$ and $\Rt$-subbundles $\wn$ of $P$, given by $N=\zt(\wn)$ and $\wn=\zt^{-1}(N)$, where $\zt:P\to M$ is the bundle submersion.
\begin{definition}\label{Ldef}
A submanifold $N$ of the contact manifold $M$ is called \emph{isotropic} (resp., \emph{coisotropic}, \emph{Legendrian}) if the inverse image ${\widetilde{N}}=\zt^{-1}(N)$ is isotropic (resp., coisotropic, Lagrangian) in $(P,\zw)$.
\end{definition}
\no These concepts are well known in the literature, usually formulated in the contact language. For instance, a Legendrian submanifold in the contact manifold $(M,C)$ of dimension $(2n+1)$ is a maximal integral submanifold $N$ of $C$, i.e., $\dim(N)=n$ and $\sT N\subset C$. For an advanced study of coisotropic submanifolds in contact geometry, we refer to \cite{Le:2018,Rosen:2020,Tortorella:2018}.
\begin{example}[Generating sections]\label{1jet} Canonical examples of Lagrangian submanifolds in $\sT^*N$ are given by images of closed 1-forms. In particular, $\xd F(N)$ is a Lagrangian submanifold for any function $F:N\to\R$. Consider $N=\Lst$ for a line bundle $\zp:L\to M$ as in Example \ref{conjetb}. Let $\zs$ be a section of $L$ and $F=\zi_\zs$ be the corresponding homogeneous function on the $\Rt$-bundle $\Lst$. It is easy to see that the Lagrangian submanifold $(\xd\zi_\zs)(\Lst)$ projects under the $\Rt$-bundle projection,
\[\sT^*\Lst\to\sT^*\Lst/\Rt=\sJ^1L,\]
onto the image $\sj^1\zs(M)$ of the first jet prolongation $\sj^1\zs$ of $\zs$. Therefore, the images of first jet prolongations, $\sj^1\zs(M)$, are always Legendrian submanifolds in the contact manifold $\sJ^1L$.
\end{example}
\begin{example}[Contact Morse families]\label{gens} More general objects generating Legendrian submanifolds in $\sJ^1L$ are homogeneous \emph{Morse families} (cf. \cite{Tulczyjew:2010}), which are called \emph{contact Morse families}. We start with a surjective and submersive line bundle morphism,
\[
\xymatrix@C+30pt@R+10pt{
\tL \ar[r]^{\zF}\ar[d]_{\tilde\zp} & L\ar[d]^{\zp} \\
\tM \ar[r]^{\zf} & M\,.}
\]
Let $\tzs$ be a section of $\tL$. We have the induced surjective and submersive morphism
\[\tilde\zF=(\zF^*)^{-1}:\Ltst\to \Lst\]
of the corresponding $\Rt$-bundles, covering $\zf$, where $\zF^*$ is the fiberwise dual of $\zF$. Let
\[\sV_\zF\Ltst\subset \sT\Ltst\]
be the vertical distribution of the submersion $\tilde\zF$, i.e., the kernel of
\[\sT\tilde\zF:\sT\Ltst\to\sT\Lst.\]
Now, we use the traditional scheme for Morse families: we assume that the set
\[\zl_{\tilde\zs}=\big\{ y\in\Ltst\,\big|\, \bl\xd^\sv_\zF\zi_{\tilde\zs}\br(y)=0\big\},\]
where $\xd^\sv_\zF f$ denotes the restriction of $\xd f$ to $\sV_\zF\Ltst$, is a non-empty submanifold in $\Ltst$, and the induced map
\[\zb:\zl_{\tilde\zs}\to\sT^*\Lst,\quad \tilde\zF^*\bl\zb(y)\br=\bl\xd\zi_{\tilde\zs}\br(y),\]
is an immersion. These regularity conditions are automatically satisfied under the transversality assumption:
the map
\[ \xd^\sv_\zF\zi_{\tilde\zs}:\Ltst\to \sV_\zF^*\Ltst\]
is transversal to the 0-section. In other words, the Hamiltonian $\zi_{\tilde\zs}$ is regular  in the sense that the matrix $\bl\pa^2_{uu}\tilde\zs\ \pa^2_{ux}\tilde\zs\br$ has maximal rank at critical points. Under these conditions, the image of $\zb$ is a Lagrangian submanifold in $\sT^*\Lst$. It is then automatically $\Rt$-invariant and projects onto a Legendrian submanifold $\cL$ in $\sJ^1L$.

\mn Under a stronger regularity assumption, there is a direct approach to this construction, which does not refer explicitly to the symplectic structure. The line bundle morphism $\zF$ induces a map $\zF^{-1}:\Sec(L)\to\Sec(\tilde L)$ (cf. (\ref{mlb1})). Moreover, it identifies $\tL$ with $\zf^*L$, so $\tL\,\big|_{\tM_x}$, for fibers $\tM_x=\zf^{-1}(x)$ of the submersion $\zf$, with $\tM_x\ti L_x$. Every section $\tzs$ of $\tL$ restricted to $\tM_x$ can be therefore viewed as a function $\tzs:\tM_x\to L_x$, and differentiating this function along $\tM_x$, we get a map
\[\zm_\tzs:\tM\to \sV^*_\zf\tM\ot\zf^*L,\quad \zm_\tzs(y)(X_y)=\sT_y\tzs(X_y)\in L_{\zf(y)},\]
where $\sV_\zf\tM$ is the kernel of $\sT\zf$ and $X_y\in\bl\sV_\zf\tM\br_y$. Of course, we identify here vectors tangent to the vector space $L_{\zf(y)}$ with vectors of this space.

\mn It is clear that sections $\tzs=\zF^{-1}(\zs)$ are characterized as constant on $\tM_x$ for each $x\in M$, i.e., $\zm_\tzs=0$. Given an arbitrary section $\tzs$ of $\tL$, a \emph{critical point} of $\tzs$ is $y\in \tM$ such that $\zm_\tzs$ is zero at $y$. Our regularity condition at a critical point is now the transversality of the map $\zm_\tzs\,\big|_{\tM_{\zf(y)}}$ to the zero-section. This means that the fiberwise Hessian $\pa^2_{uu}\tzs$ of $\tzs$ is nondegenerate at $y$. Note that this assumption is stronger than the maximal rank condition used above. By the implicit function theorem, it implies that the critical points near $y$ form the image of a local section $x\mapsto u(x)$ of $\zf$, so that the generated Legendrian submanifold is, locally, the image of the first jet prolongation of the local section $\zs(x)=\tzs(x,u(x))$ of $L$.

\mn To be more precise, fix a local trivialization of $L$ around $x=\zf(y)$ and a local trivialization of the fibration $\zf$ around $y$. This means that we have local coordinates $(x^a,u^i)$ in a neighbourhood $\tU$ of $y\in\tM$ and fiber coordinates $(x^a,u^i,t)$ in $\tilde\pi^{-1}(\tU)$ such that
\[\zF(x^a,u^i,t)=(x^a,t).\]
Any local section $\tzs$ is represented by a function $t=\tzs(x,u)$, and any local section $\zs$ of $L$ by a function $t=\zs(x)$. Moreover, $\zF^{-1}(\zs)(x,u)=\zs(x)$. A point $y=(x_0,u_0)$ is critical if and only if
\[\pa_{u^i}\tzs(x_0,u_0)=0,\quad\text{for all}\ i,\]
and regular if and only if the matrix
\[\left[\frac{\pa^2 \tzs}{\pa u^i\pa u^j}(x_0,u_0)\right]\]
is additionally invertible. This condition does not depend on the choice of fiber coordinates and trivializations.

\mn It is easy to see that if $y$ is critical, then there exists a local section $\zs$ in a neighbourhood of $x_0$ such that \[\sj^1\tzs(x_0,u_0)=\sj^1\bl\zF^{-1}(\zs)\br(x_0,u_0).\]
In our coordinates, we can take $\zs(x)=\tzs(x,u_0)$. As $\sj^1\bl\zF^{-1}(\zs)\br(x_0,u_0)$ is completely determined by $\sj^1\zs(x_0)$, we have a map
\[\zg_\tzs:\cC_\tzs\to \sJ^1L,\]
from the set $\cC_\tzs$ of critical points into $\sJ^1L$. Under the regularity condition, the critical set is a submanifold and, if nonempty, $\zg_\tzs$ is an immersion onto a Legendrian submanifold in the contact manifold $\sJ^1L$.
\end{example}


\subsection{Contact Hamiltonians}
Contact Hamiltonian mechanics in the contact form setting is usually defined \emph{ad hoc} as follows. Let $\zh$ be a contact form on a manifold $M$. The contact Hamiltonian vector field $X^c_H$, associated with a Hamiltonian $H:M\to \R$, is defined by the equations
\be\label{E3}i_{X^c_{H}}\eta =-H,\qquad i_{X^c_{H}}\xd\eta =\xd H-{\cR}(H) \eta\,.\ee
The vector field $X^c_H$ is automatically a contact vector field for $\zh$,
\be\label{acvf}  \Ll_{X^c_H}\zh=-\cR(H)\zh.
\ee
However, the `energy' represented by the Hamiltonian is generally not preserved by the dynamics. Indeed, from (\ref{E3}), we get
\be\label{diss} X^c_H(H)=i_{X^c_H}\xd H=\cR(H)\bl i_{X^c_H}\zh\br=-\cR(H)H,
\ee
which is usually understood as a manifestation of the dissipative character of the system.
\begin{example}
In the case of the canonical contact form (\ref{DT}), we get
\begin{equation}\label{He}
X^c_{H}=\frac{\partial { H}}{\partial p_i}{\partial_{q^i}}  - \left(\frac{\partial { H}}{\partial q^i} + \frac{\partial { H}}{\partial z} p_i \right)
{\partial_{p_i}} + \left(p_i\frac{\partial { H}}{\partial p_i} - { H}\right){\partial_z}.
\end{equation}
For further purposes, let us observe that $X^c_{H}(x)=0$
at every point $x\in M=\sT^*Q\ti\R$, where the first jet of $H$ vanishes, $H(x)=0$ and $\xd H(x)=0$.
\end{example}
\begin{example}[Quadratic momentum drag and physical quadratic air resistance]
The Hamiltonian
\[
 H(q,p,z)=\frac{p^2}{2m}+mgq+\lambda pz
\]
produces
\[
 \dot q=\frac{p}{m}+\lambda z,\qquad
 \dot p=-mg-\lambda p^2,\qquad
 \dot z=\frac{p^2}{2m}-mgq.
\]
This is a Riccati equation for the canonical momentum, not Newton's equation for a falling body: $p\ne m\dot q$, and the quadratic term is not sign-correct for drag on both momentum branches.

For genuine quadratic air resistance during descent, let $q$ increase downwards and take instead
\[
 H(q,p,z)=\frac{(p+2\gamma z)^2}{2m}-\frac{mg}{2\gamma},
 \qquad \gamma>0.
\]
Then,
\[
 p=m\dot q-2\gamma z,\qquad
 \ddot q=g-\gamma\dot q^2,\qquad \dot q\geq 0.
\]
The terminal speed is $\sqrt{g/\gamma}$. For other quadratic-friction models, including air resistance and cavity solitons, see \cite{Dundar:2020,Rivas:2023}.
\end{example}
\no Most procedures in the literature leading to dissipative systems \emph{via} contact Hamiltonians can be illustrated by the following example.
\begin{example}\label{ce}
On the trivial contact manifold $M=\sT^*\R^n\ti\R$ with the Darboux contact form $\zh=\xd z-p_i\xd q^i$, consider the contact Hamiltonian
\be\label{h1}H(q^i,p_i,z)=\half\sum_i\bl {p_i^2}+(q^i)^2\br+\zb z.\ee
The corresponding Hamiltonian vector field is
\[X^c_H(q,p,z)=p_i\pa_{q^i}-(q^i+\zb p_i)\pa_{p_i}+\Bl\half\sum_i\bl p_i^2-(q^i)^2\br-\zb z\Br\pa_z.\]
As the Reeb vector field is in this case $\cR=\pa_z$, we have $\cR(H)=\zb$ and, according to (\ref{diss}), $X^c_H(H)=-\zb H$, so, for $\zb\ne 0$, this Hamiltonian is not preserved by the corresponding contact dynamics, thus the system is regarded as dissipative.

\mn But $z$ is in this model viewed as an auxiliary variable, and the contact dynamics $X^c_H$ on $\sT^*\R^n\ti\R$ descend to a physically meaningful dynamics,
\be\label{cvf}X=p_i\pa_{q^i}-(q^i+\zb p_i)\pa_{p_i},\ee
on $\sT^*\R^n$, which yields the Euler--Lagrange equations,
\[\ddot q^i+\zb\dot q^i+q^i=0,\]
of a damped harmonic oscillator, an example of a dissipative system.

\end{example}
\no Note that we get a different contact Hamiltonian vector field if we use a different 1-form, even in the conformal class of $\zh$. The new contact vector field is, generally, not in the same conformal class. This is because the Reeb vector fields of conformally equivalent contact forms are, generally, not conformally equivalent. Indeed, the Reeb vector field $\cR'$ of the equivalent contact form $\zh'=f\zh$ is not $\cR/f$ but $\cR'=\cR/f+X$, where $X\in C$ is uniquely determined by the equation
\be\label{cr}i_X\xd\zh=\frac{1}{f^2}\bl\xd f-\cR(f)\zh\br.\ee
Hence, the above contact Hamiltonian mechanics depends strongly on the choice of the contact form in an equivalence class. The same applies to the \emph{evolution vector field} $\cE_H$ (cf. (\ref{ev0})), defined in the contact case by
\be\label{ev} \cE_H=X^c_H+H\cR,\ee
which preserves $H$, $\cE_H(H)=0$.
\begin{remark}\label{zdep} In the above model example, it is crucial that the dependence of the contact Hamiltonian on the `auxiliary variable' $z$ is affine, with constant slope, because only under this assumption the resulting dynamics reduces to positions and momenta, not involving $z$.

\mn Indeed, according to (\ref{He}), the reduced dynamics does not involve $z$ if and only if
\[\frac{\partial { H}}{\partial p_i},\ \frac{\partial { H}}{\partial q^i},\ \frac{\partial { H}}{\partial z},\]
do not depend on $z$, thus
\[H(q,p,z)=H_0(q,p)+\zb z.\]
Most dissipative examples in the literature are based on this property, which globally forces the triviality of the contact structure.
\end{remark}
\no Let us pass to contact mechanics for general contact structures $(M,C)$. Since contact distributions $C$ on a manifold $M$ are nothing but 1-homogeneous symplectic forms $\zw$ on the $\Rt$-bundle $\zt:\Lst\to M$, where $L=\sT M/C$, the corresponding symplectic Poisson structure $\zP=\zw^{-1}$ on $\Lst$ is homogeneous of degree $(-1)$, so the line bundle $\zp:L\to M$ carries a canonical Jacobi structure corresponding to $\zP$. The Jacobi bracket $\{\zs,\zs'\}$ of sections of $L$ is defined in terms of the symplectic Poisson bracket of the corresponding 1-homogeneous functions $\zi_\zs,\zi_{\zs'}$ on $\Lst$,
\be\label{contbr} \zi_{\{\zs,\zs'\}}=\{\zi_\zs,\zi_{\zs'}\}_\zw.
\ee
This Jacobi bracket is sometimes called the \emph{contact} or \emph{Lagrange bracket}, and it takes the form
\begin{equation}\label{Lag-Bra}
\{ F,{ H}\} = \frac{\partial  F}{\partial q^i}\frac{\partial { H}}{\partial p_i} -
\frac{\partial  F}{\partial p_i}\frac{\partial { H}}{\partial q^i} + \left( F  - p_i\frac{\partial  F}{\partial p_i} \right)\frac{\partial { H}}{\partial z} -
\left({ H}  - p_i\frac{\partial { H}}{\partial p_i}\right)\frac{\partial  F}{\partial z}
\end{equation}
in Darboux coordinates.

\mn The corresponding Jacobi Hamiltonian mechanics is called the \emph{contact Hamiltonian mechanics}. That is, with a section $\zs$ of $L$ we associate the 1-homogeneous function $\hH=\zi_\zs$ on $\Lst$, and then we derive the Hamiltonian vector field $X_\hH$ exactly as is done in the classical (symplectic) Hamiltonian mechanics,
\be\label{Hvf}i_{X_\hH}\zw=-\xd\hH.\ee
Due to the homogeneity of $\hH$ and $\zw$, this vector field is homogeneous of degree 0, thus $\Rt$-invariant, and projects to the \emph{contact Hamiltonian vector field} $X^c_\zs=X^c_\hH$ on $M$.

\mn In local coordinates $(x^a,s)$ associated with a local trivialization, the symplectic form reads as in (\ref{css1}) for a contact form $\zh$, and the 1-homogeneous Hamiltonian takes the form $\hH(x,s)=sH(x)$ for a local `Hamiltonian' $H$ on $M$. As $X_\hH$ is projectable, i.e., of the form
\[X_\hH(x,s)=F(x)s\pa_s+X^c_\hH(x)\,,\]
we get from
\[i_{X_\hH}\bl\xd s\we\zh(x)+s\cdot\xd\zh(x)\br=-H(x)\xd s-s\cdot\xd H(x)\]
the condition
\be\label{fe} i_{X^c_\hH}\zh=H\ee
and
\[i_{X^c_\hH}\xd\zh=-\xd H-F\,\zh\,.\]
Contracting both sides of the latter with the Reeb vector field $\cR$ of $\zh$, we get $F=-\cR(H)$, so we have reconstructed equations (\ref{E3}) for the reduced `contact Hamiltonian' $H$. The difference in sign comes from the difference in the sign convention (\ref{Hvf}) defining the symplectic Hamiltonian vector field (chosen so that the symplectic Poisson bracket corresponds to the Lie bracket of Hamiltonian vector fields). This time, however, the dynamics $X^c_\hH$ is gauge invariant, as changing the local trivialization, $(x,s)\mapsto (x,f(x)s)$, changes not only the contact form $\zh$, but also the `contact Hamiltonian' $H$.

\mn Note that, for $\hH=sH$ and $\zw=\xd(s\zh)$, the vector field $X^c_\hH$ is the opposite of the vector field $X^c_H$ defined by (\ref{E3}), $X^c_\hH=-X^c_H$. Replacing $\zh$ by $-\zh$, i.e., writing $\zw=-\xd(s\zh)$, turns (\ref{fe}) into $i_{X^c_\hH}\zh=-H$ and gives exactly (\ref{E3}). In Sections \ref{sec:diss}--\ref{sec:prod} we use this convention. The correspondence of Proposition \ref{p1} below is then represented by $\zs_X=-\zh(X)$, and the right-hand side of (\ref{Lag-Bra}) changes sign.

\mn In symplectic geometry, Hamiltonian vector fields $X$ are \emph{symplectic}, i.e., they respect the symplectic form, $\Ll_X\zw=0$. Similarly, contact Hamiltonian vector fields respect the contact structure, $\Ll_{X^c_\hH}(C)\subset C$, i.e., they are genuine contact vector fields on $(M,C)$.

Indeed, the Hamiltonian vector field $X_\hH$ respects not only the symplectic form, but also the Liouville form $\zvy=i_\n\zw$. This is because $X=X_\hH$ is $\Rt$-invariant, thus commutes with the Euler vector field $\n$, so $\Ll_X\circ i_\n=i_\n\circ\Ll_X$, and
\[\Ll_X\zvy=\Ll_Xi_\n\zw=i_\n\Ll_X\zw=0.\]
Hence, the flow of $X$ respects the kernel $\tilde C$ of $\zvy$. But $\zt:\Lst\to M$ projects $\tilde C$ onto the contact distribution $C$, which is therefore respected by the projection of $X$ -- the contact vector field $X^c_\hH$.

\mn A natural question is now: which contact vector fields on $(M,C)$ are Hamiltonian? The answer is somewhat unexpected: all of them.
\begin{proposition}\label{p1} There is a canonical one-to-one correspondence between the space $\on{CV}(M,C)$ of contact vector fields on a contact manifold $(M,C)$ and sections of the line bundle $L=\sT M/C$ given by
\[\on{CV}(M,C)\ni X\mapsto \zs_X\in\Sec(L), \quad \zs_X(x)=\boldsymbol\zh\bl X(x)\br,\]
where $\boldsymbol\zh$ is the natural projection $\boldsymbol\zh:\sT M\to\sT M/C$. The inverse of the above map is associating with every section of $L$ its contact Hamiltonian vector field, $\zs\mapsto X^c_\zs$.

\mn Moreover, this correspondence identifies the bracket of contact vector fields with the Jacobi bracket of sections of $L$,
\be\label{CLbh}\{\zs_X,\zs_Y\}=\zs_{[X,Y]}.\ee
\end{proposition}
\begin{proof}
In local trivializations,
\[\boldsymbol\zh\bl X(x)\br=\Bl x,\zh\bl X(x)\br\Br,
\]
for a contact form $\zh$, and the fact that $\zs_{X^c_\zm}=\zm$ is just (\ref{fe}). On the other hand, $\zs_X=\zs_{X'}$ means $X-X'\in C$, but nontrivial sections of $C$ are never contact vector fields, since $C$ is maximally nonintegrable. This proves the one-to-one correspondence. It respects the brackets, since passing to the Hamiltonian vector field respects the brackets: if $\zs,\zm\in\Sec(L)$, then
\be\label{HLb}[X_{\zi_\zs},X_{\zi_\zm}]=X_{\{\zi_\zs,\zi_\zm\}_\zw}.\ee
The Lie bracket of projectable vector fields is projectable on the Lie bracket of projections, so (\ref{HLb}) implies
\be\label{HcLb}[X^c_\zs,X^c_\zm]=X^c_{\{\zs,\zm\}},\ee
which is equivalent to (\ref{CLbh}).

\end{proof}

\section{Contact dissipation and forced Hamiltonian dynamics}\label{sec:diss}
Although the contact Hamiltonian formalism extends to non-coorientable contact manifolds, most explicit dissipative models considered in the literature work with globally defined contact forms. The physical interpretation of dissipation in the general $\Rt$-bundle setting requires further clarification of what is really dissipated.

Let us present a list of standard `dissipative' models associated with the canonical cooriented contact structure on $\sT^*Q\ti\R$, similar to that already considered in Example \ref{ce}.
In order to reduce the contact vector field to the standard phase space $\sT^*Q$, we must get rid of the `auxiliary variable' $z$, which requires a particular form of the corresponding contact Hamiltonian (see Remark \ref{zdep}). In regular cases, the reduced contact dynamics on $\sT^*Q$ determines second-order Euler--Lagrange equations on $Q$.

\begin{example}[Vertical motion with linear drag]\label{ex1}

\no For upward position $q$, constant mass $m$, gravitational acceleration $g>0$ and drag coefficient $m\gamma$, take
\[
 H(q,p,z)=\frac{p^2}{2m}+mgq+\gamma z,\qquad \gamma>0.
\]
Then,
\[
 m\ddot q=-mg-m\gamma\dot q,
 \qquad \dot q(t)=-\frac{g}{\gamma}
 +\left(\dot q(0)+\frac{g}{\gamma}\right)e^{-\gamma t}.
\]
The terminal velocity is $-g/\gamma$. For the general linear-drag formulation, see \cite{Bravetti:2017a,Bravetti:2017}.
\end{example}
\begin{example}[Damped nonlinear pendulum]\label{ex2}

\no For a pendulum of fixed length $\ell$, mass $m$ and linear angular damping, take
\[
 H(\theta,p,z)=\frac{p^2}{2m\ell^2}+mg\ell(1-\cos\theta)+\gamma z.
\]
Then,
\[
 \ddot\theta+\gamma\dot\theta+\frac{g}{\ell}\sin\theta=0.
\]
Its mechanical energy $E=H-\gamma z$ satisfies $\dot E=-\gamma m\ell^2\dot\theta^2$. Compare \cite{Bravetti:2017} and the variable-length model in \cite{deLeon:2023}.
\end{example}

\begin{example}[Kepler problem with constant linear drag]\label{ex3}

\no For constant mass $m$ and $k,\gamma>0$, take
\[
 H(q,p,z)=\frac{\|p\|^2}{2m}-\frac{k}{\|q\|}+\gamma z,
 \qquad q\in\mathbb R^3\setminus\{0\}.
\]
Then,
\[
 m\ddot q=-\frac{kq}{\|q\|^3}-m\gamma\dot q,
 \qquad J(t)=e^{-\gamma t}J(0),\quad J=q\times p.
\]
The mechanical energy satisfies $\dot E=-m\gamma\|\dot q\|^2$. Nonradial motion remains in the initial orbital plane, as long as the solution avoids collision. This is the constant-mass and constant-damping specialization of the Kepler problem with variable mass and friction (see \cite{Gaset:2023}).
\end{example}
\no If we do not reduce to the classical phase space, the list of examples is broader, but we still have the question of what the physical meaning of the auxiliary variable $z$ is, and what is really dissipated.

\begin{example}[Thermodynamic relaxation]\label{ex4}

\no Let $\Phi(q)$ be a thermodynamic potential and let $\gamma>0$. The Hamiltonian
\[
 H(q,p,z)=\gamma(z-\Phi(q))
\]
gives
\[
 \dot q^i=0,\qquad \dot p_i=-\gamma(p_i-\partial_i\Phi),
 \qquad \dot z=-\gamma(z-\Phi).
\]
In particular,
\[
 \begin{aligned}
 p_i(t)&=\partial_i\Phi(q)+e^{-\gamma t}(p_i(0)-\partial_i\Phi(q)),\\
 z(t)&=\Phi(q)+e^{-\gamma t}(z(0)-\Phi(q)).
 \end{aligned}
\]
For fixed control variables $q$, the model describes exponential relaxation to the equilibrium values $p_i=\partial_i\Phi(q)$ and $z=\Phi(q)$. See \cite{Bravetti:2016,Goto:2015}.
\end{example}
\begin{example}[Overdamped motion and gradient dynamics]\label{ex5}

\no For a potential $V$ on a Riemannian configuration manifold $(Q,g)$ and mobility $\mu>0$, consider
\[
 H(q,p,z)=-\mu\langle p,\operatorname{grad}V(q)\rangle+\gamma z.
\]
The projected equations are
\[
 \dot q=-\mu\operatorname{grad}V(q),\qquad
 \dot z=-\gamma z,\qquad
 \frac{\xd V}{\xd t}=-\mu\|\operatorname{grad}V\|_g^2.
\]
For Euclidean $Q$, this describes the overdamped limit of a particle with linear drag of coefficient $1/\mu$ in the potential $V$. The covector $p$ is auxiliary, not the mechanical momentum. This Hamiltonian is the contact lift of the overdamped equation with an additional $\gamma z$ term; for related contact lifts of irreversible dynamics, see \cite{Bravetti:2017a}.
\end{example}

\mn Examples of this kind have led to the common belief that contact Hamiltonian mechanics is the right tool to describe dissipative systems. Note, however, that all these examples used contact Hamiltonians affine in $z$. For this condition to make geometric sense, our contact manifold must be of the form $M=M_0\ti\R$ with the contact form $\zh=\zh_0+\xd z$, where $\xd\zh_0$ is a symplectic form on $M_0$.

\mn There are two additional problems with such an approach. First, the understanding of the function $H$ involving $z$ as the energy of the system must be justified. Second, there is no natural generalization to the case of general contact manifolds $(M,C)$. A general 1-homogeneous Hamiltonian $\hH$ on $\Lst$ is preserved by the Hamiltonian vector field $X_\hH$, so the `dissipation' of $X^c_\hH$ is rather the result of the projection. On the other hand, contact Hamiltonians understood as sections of the line bundle $L$ are also preserved by the flow $\zf_t^\zs$ of $X^c_\zs$ in the following sense.
\begin{proposition}
Let $(M,C)$ be a contact manifold, let $\zs$ be a section of the line bundle $L=\sT M/C$, and let $X^c_\zs$ be the corresponding contact vector field on $M$ with the (local) flow $t\mapsto\zf^\zs_t$. Then $\zf^\zs_t$ preserves the contact distribution, $\sT\zf^\zs_t(C)=C$, and induces a flow $\bar\zf^\zs_t$ of automorphisms of the line bundle $L$,
\[\bar\zf^\zs_t([X])=[\sT\zf^\zs_t(X)],\]
which preserves the section $\zs$.
\end{proposition}
\begin{proof} At the level of the symplectic $\Rt$-bundle $(\Lst,\zw)$, the above proposition translates into the obvious statement that the homogeneous Hamiltonian $\hH=\zi_\zs$ is preserved by its Hamiltonian vector field $X_\hH$.

\end{proof}

\subsection{Contact dynamics as forced Hamiltonian dynamics}
Forced Hamiltonian mechanics provides a general framework for incorporating external forces into Hamiltonian equations. Contact Hamiltonian mechanics on a standard contactification can be written as a family of forced Hamiltonian systems coupled to an additional scalar equation. Its projectable subclass gives ordinary forced Hamiltonian systems on the original phase space.

\mn To present the geometric formulation of such procedures, consider a configuration manifold $Q$, the cotangent bundle projection $\pi_Q:T^*Q\to Q$, the Liouville form $\theta_Q$, and the canonical symplectic form $\omega_Q=\xd\theta_Q$. Given a Hamiltonian $H:T^*Q\to\R$, an \emph{external force} is a smooth fiber-preserving map $F:T^*Q\to T^*Q$ over $\mathrm{id}_Q$, not necessarily linear. Equivalently, it is a semibasic one-form $\zb_F$ on $T^*Q$ defined by
\[
 \zb_F(\alpha)(v)=\langle F(\alpha),\sT_\alpha\pi_Q(v)\rangle.
\]
With the convention $i_{X_H}\omega_Q=-\xd H$, the forced Hamiltonian vector field satisfies
\begin{equation}\label{eq:forced}
 i_{X_{H,F}}\omega_Q=-\xd H+\zb_F.
\end{equation}
Equivalently, $X_{H,F}=X_H+F^{\sv}$, where
\[
 F^{\sv}(\alpha)=\left.\frac{\xd}{\xd s}\right|_{s=0}
 (\alpha+sF(\alpha)).
\]
Indeed, $i_{F^{\sv}}\omega_Q=\zb_F$. In canonical coordinates,
\[
 \dot q^i=\frac{\partial H}{\partial p_i},\qquad
 \dot p_i=-\frac{\partial H}{\partial q^i}+F_i(q,p).
\]
Thus the force changes only the momentum equation.
Note that, along any solution,
\[\frac{\xd H}{\xd t}=\zb_F(X_{H,F})=\langle F(q,p),\dot q\rangle.
\]
The right-hand side represents the power of the force $F$ along the solution. The force is \emph{dissipative} if this power is non-positive, and \emph{gyroscopic} if it vanishes identically along solutions. In the latter case, the energy is preserved, even though the dynamics need not be symplectic. Since by Cartan's formula,
\[\Ll_{X_{H,F}}\,\omega_Q=\xd\zb_F,
\]
the dynamics is symplectic precisely when $\zb_F$ is closed, and Hamiltonian precisely when $\zb_F$ is exact.

\mn A closed semibasic one-form on a cotangent bundle is the pullback of a closed one-form on $Q$. In particular, a conservative force $\zb_F=-\pi_Q^*(\xd V)$ yields the Hamiltonian $H+V\circ\pi_Q$.
For linear friction, $F(\alpha)=-\gamma\alpha$, with constant $\gamma$, one has $\zb_F=-\gamma\theta_Q$ and
\[
 X_{H,F}=X_H-\gamma\Delta,\qquad
 \Ll_{X_{H,F}}\,\omega_Q=-\gamma\omega_Q,
\]
where $\Delta$ is the Euler vector field of $T^*Q$. The local flow $\Phi_t$ satisfies $\Phi_t^*(\omega_Q)=e^{-\gamma t}\omega_Q$, so the dynamics is conformally symplectic. If $H=T+V$, with $T$ a quadratic kinetic energy, then $\dot H=-2\gamma T$.

\subsection{Forces out of contact Hamiltonians}
On the contact manifold $T^*Q\times\R$ with $\eta=\xd z-\theta_Q$, let $\mathcal H(q,p,z)$ be an arbitrary contact Hamiltonian. Recall that the Reeb vector field is $\cR=\pa_z$, and the contact Hamiltonian vector field is determined by (cf. (\ref{E3}))
\[\eta(X^c_{\mathcal H})=-\mathcal H,\qquad
 i_{X^c_{\mathcal H}}\xd\eta=\xd\mathcal H-(\partial_z\mathcal H)\eta.
\]
In canonical coordinates, the equations are
\begin{equation}\label{contact}
 \dot q^i=\pa_{p_i}(\cH),\qquad \dot p_i=-\pa_{q^i}(\cH)-p_i\pa_z(\cH),\qquad \dot z=p_i\pa_{p_i}(\cH)-\cH.
\end{equation}
Put $\zl(\za,z)=\partial_z\mathcal H(\alpha,z)$, write $H_z(\alpha)=\mathcal H(\alpha,z)$ for the family of Hamiltonians on $T^*Q$, and $\lambda_z(\alpha)=\zl(\za,z)$. The contact vector field decomposes as
\[ X^c_{\mathcal H}=X_{H_z}-\lambda_z\Delta+
 \bl\Delta(H_z)-H_z\br\,\partial_z.
\]
Here,
\[Y_z=X_{H_z}-\lambda_z\Delta\]
is tangent to the cotangent-bundle factor. It is precisely the forced Hamiltonian dynamics with parameter-dependent force
\[F_z(\alpha)=-\lambda_z(\alpha)\alpha,
 \qquad (\zb_F)_z=-\lambda_z\theta_Q.
\]
The additional equation, $\dot z=\Delta(H_z)-H_z$, makes the parameter $z$ dynamical. In particular, $X^c_{\mathcal H}(\mathcal H)=-\lambda\mathcal H$, whereas
\[\La\xd H_z,Y_z\Ra=-\lambda_z\Delta(H_z)\]
is the instantaneous mechanical power. The difference is
\[-\zl\bl\mathcal H-\Delta(H_z)\br=\lambda\dot z.\]
If the contact vector field is projectable onto $T^*Q$, $\zl$ must be constant (see Remark \ref{zdep}). Consequently,
\[
 \mathcal H(\alpha,z)=H(\alpha)+\gamma z,
 \qquad \gamma\in\R,
\]
and the projected dynamics is $X_H-\gamma\Delta$, i.e., the forced Hamiltonian dynamics with linear friction (or anti-friction for $\gamma<0$). Conversely, every forced system of this form has the indicated contact realization. For $\gamma=0$, this includes ordinary Hamiltonian dynamics. This covers Example \ref{ce} and Examples \ref{ex1}--\ref{ex5}.

\mn Thus, on the standard contactification, \emph{projectable contact Hamiltonian dynamics is a particular case of forced Hamiltonian dynamics}, while general contact Hamiltonian dynamics is a forced Hamiltonian system coupled to an additional scalar equation. Arbitrary external forces are not, in general, obtainable by this contact projection. This statement concerns the standard contactification and its canonical projection, rather than arbitrary contact manifolds or arbitrary realizations. The contact-to-conformal projection is explicitly discussed in \cite[Section~4]{Esen:2025} and \cite[Section~3.5]{Ghosh:2023}. These references formulate the relation in terms of conformal Hamiltonian dynamics, rather than arbitrary semibasic forces. The forced and contact frameworks are developed separately in \cite{Lopez:2024}; see also \cite{deLeon:2022,deLeon:2023b}. The observation here is to put the general contact equations and their projectable subclass directly into the geometric language of external forces. We make no claim of novelty here; the aim is to combine the two formalisms.

\subsection{Conformally symplectic Hamiltonian dynamics}
A vector field $Y$ on a symplectic manifold $(M,\omega)$ is called conformally symplectic if
\[
 \Ll_Y\,\omega=-\gamma\omega,\qquad \gamma\in\R.
\]
For a nonzero constant $\gamma$, the existence of such a vector field implies that $\omega$ is exact, by Cartan's formula. Here, ``conformally symplectic'' refers to the dynamics of a fixed symplectic form, not to locally conformal symplectic structures, nor to a mere time reparametrization of a Hamiltonian vector field.

\mn Suppose that $\omega=\xd\theta$, and define $Z$ by $i_Z\omega=\theta$, so that $\Ll_Z\,\omega=\omega$. On $T^*Q$ with its canonical primitive (vector potential) $\zvy_Q$, we have $\zw_Q=\xd\zvy_Q$ and $Z=\Delta$. The one-form
\[
 \zn_Y=i_Y\omega+\gamma\theta
\]
is closed precisely when $\Ll_Y\,\omega=-\gamma\omega$. Thus every conformally symplectic vector field is locally of the form
\[
 Y=X_H-\gamma Z,
\]
where $X_H$ is a Hamiltonian vector field, and this representation holds globally if and only if $[\zn_Y]=0$ in $\sH^1_{\mathrm{dR}}(M)$. Such fields are often called \emph{exact conformally symplectic} or (exact) conformal Hamiltonian vector fields, relative to the chosen primitive. The Hamiltonian $H$ is determined up to a locally constant function.

\mn For $Y=X_{H,F}$ on $T^*Q$, conformal symplecticity is equivalent to
\[
 \xd\zb_F=-\gamma\omega_Q.
\]
Since $\zb_F+\gamma\theta_Q$ is then a closed semibasic one-form and the cotangent fibers are connected, there is a closed one-form $a$ on $Q$ such that
\begin{equation}\label{eq:conformalforce}
 \zb_F=-\gamma\theta_Q+\pi_Q^*(a),\qquad \xd a=0.
\end{equation}
Conversely, every force of this form produces conformally symplectic dynamics. If $a=-\xd V$, the force $\pi_Q^*(a)$ can be absorbed into the Hamiltonian, giving $Y=X_{H+V\circ\pi_Q}-\gamma\Delta$. Thus linear momentum friction is the only genuinely nonconservative semibasic force compatible with constant conformal symplecticity, modulo closed basic forces (which need not be globally conservative).

\mn On the contactification $(M\times\R,\xd z-\theta)$ of a nontrivial exact symplectic manifold $(M,\xd\zvy)$, the contact Hamiltonian $\mathcal H=H+\gamma z$ projects to $X_H-\gamma Z$. Conversely, any projectable contact Hamiltonian has this form on each connected component: differentiating the horizontal equation in $z$ gives $\xd_M\lambda+(\partial_z\lambda)\theta=0$, where $\lambda=\partial_z\mathcal H$. Taking $\xd_M$ and using the $z$-derivative of this identity gives $(\partial_z\lambda)\xd\theta=0$, whence $\partial_z\lambda=0$ and $\xd_M\lambda=0$. This argument does not depend on cotangent coordinates.

Consequently, a conformally symplectic forced vector field on $T^*Q$ has a global contact Hamiltonian lift to the standard contactification if and only if the closed form $a$ in \eqref{eq:conformalforce} is exact: indeed $[\zn_Y]=[\pi_Q^*(a)]$, and the zero-section implies that $\pi^*_Q$ is injective in cohomology. Locally there is always such a lift. The lift is relative to the fixed primitive and the canonical projection; no assertion is made about other contact realizations.

\mn For a connected positive-dimensional $Q$, one may therefore summarize the relation, at the level of projected vector fields, as

\begin{center}
\begin{tikzpicture}[font=\small]
  \draw[rounded corners=5pt,draw=black!55,fill=black!3]
    (-6.5,0) rectangle (6.5,5.65);
  \node[font=\small\bfseries] at (0,5.30)
    {Forced Hamiltonian dynamics};
  \draw[rounded corners=5pt,draw=teal!70!black,fill=teal!5]
    (-5.95,0.32) rectangle (5.95,4.92);
  \node[font=\small\bfseries] at (0,4.57)
    {Conformally symplectic forced dynamics};
  \node at (0,4.17) {$\zb_F=-\gamma\theta_Q+\pi_Q^*(a)$, \quad $\xd a=0$};
  \draw[rounded corners=5pt,draw=teal!80!black,fill=teal!11]
    (-5.30,0.66) rectangle (5.30,3.83);
  \node[font=\small\bfseries] at (0,3.48)
    {Exact conformally symplectic dynamics};
  \node at (0,3.08) {$\Updownarrow$};
  \node[font=\small\bfseries] at (0,2.68)
    {Projected contact Hamiltonian dynamics};
  \node at (0,2.28) {$X_H-\gamma\Delta$ \quad (linear momentum friction)};
  \draw[rounded corners=5pt,draw=teal!80!black,fill=teal!19]
    (-3.75,0.98) rectangle (3.75,1.94);
  \node[font=\small\bfseries] at (0,1.65) {Ordinary Hamiltonian dynamics};
  \node at (0,1.27) {$\gamma=0$};
\end{tikzpicture}
\par\smallskip
{\small Inclusions of dynamics on $T^*Q$. Contact dynamics here means
its canonical projection from $T^*Q\times\R$.}
\end{center}

\mn The inclusion of exact conformally symplectic dynamics in conformally symplectic forced dynamics is an equality if $H^1_{\mathrm{dR}}(Q)=0$. The same mechanical vector field can admit different Hamiltonian--force decompositions; the criterion concerns the vector field, not a prescribed decomposition. For example, if $Q=S^1$, a nonexact closed one-form on $Q$ gives an obstruction, even though the dynamics is conformally symplectic.

\mn All the above can be repeated for time-dependent Hamiltonians without substantial changes. The differential $\xd\cH$ is just taken at fixed time.
\begin{example}[Driven Duffing oscillator]

For $m>0$ and $\gamma\geq0$, put
\[ \cH(t,q,p,z)=\frac{p^2}{2m}+\frac{k}{2}q^2+\frac{b}{4}q^4-f(t)q+\gamma z.
\]
Then,
\[ m\ddot q+m\gamma\dot q+kq+bq^3=f(t).
\]
For $f(t)=A\cos(\zm t)$, this is the periodically driven Duffing equation; $b=0$ gives the standard forced damped harmonic oscillator. For the undriven mechanical energy
\[E=p^2/(2m)+kq^2/2+bq^4/4,\]
we have
\[ \dot E=f(t)\dot q-m\gamma\dot q^2.
\]
The driving force is generated by a time-dependent potential, whereas the friction comes from the contact term. See \cite{deLeon:2023} for the harmonic case and related time-dependent examples.
\end{example}

\begin{example}[Driven series RLC circuit]
Let $q$ be the charge, $I=\dot q$ the current, $L>0$ the inductance, $C>0$ the capacitance, $r\geq0$ the resistance, and $U(t)$ the source voltage. With $p=LI$, take
\[ \cH(t,q,p,z)=\frac{p^2}{2L}+\frac{q^2}{2C}-U(t)q+\frac rL z.
\]
The projected equation is Kirchhoff's voltage law,
\[ L\ddot q+r\dot q+\frac qC=U(t).
\]
The electromagnetic energy $E=LI^2/2+q^2/(2C)$ satisfies $\dot E=U(t)I-rI^2$. The contact term represents Joule dissipation, while the time-dependent potential represents the voltage source.
\end{example}

\begin{example}[Nonlinear drag on an invariant hypersurface]
The restriction above concerns projection from the \emph{whole} contact manifold. Nonlinear friction can nevertheless be realized on suitable invariant submanifolds. For a free particle moving in one dimension, let $a(p)>0$ be smooth on an open momentum interval, and set
\[ u'(p)=\frac{p}{m a(p)},\qquad \cH(q,p,z)=a(p)(z+u(p)).
\]
Here $u'$ is the standard derivative with respect to a single variable. Since $X_\cH(\cH)=-a(p)\cH$, the graph $\Sigma=\{z=-u(p)\}$ is invariant. The full contact equations give
\[ \dot q=\frac{p}{m}+a'(p)(z+u(p)),\qquad \dot p=-a(p)p.
\]
The restriction of the projection $\zr:\sT^*\R\ti\R\to\sT^*\R$ to $\zS$ is a diffeomorphism onto the corresponding open subset of $\sT^*\R$, and on $\Sigma$ the projected equations become
\[ \dot q=\frac p m,\qquad \dot p=-a(p)p.
\]
For example, on $p>0$, taking $a(p)=\kappa p/m$ with $\kappa>0$ gives
\[ H=\frac{p^2}{m}+\frac{\kappa}{m}pz,\qquad
 z=-\frac p\kappa,\qquad \ddot q=-\kappa\dot q^2.
\]
This is quadratic drag for positive velocity. On all of $\R$, $a(p)=\gamma+\beta p^2$ with $\gamma,\beta>0$ gives a linear plus cubic drag, $\dot p=-\gamma p-\beta p^3$, with
\[
 u(p)=\frac{1}{2m\beta}\log\left(1+\frac{\beta p^2}{\gamma}\right).
\]
These graph constructions are direct illustrations of \eqref{contact}; they do not assert projectability off the invariant graph. For a different contact Hamiltonian approach to quadratic friction, see \cite{Dundar:2020}.
\end{example}
\subsection{The homogeneous picture for an arbitrary line bundle}
In the above, we dealt with the first jet bundle $\sT^*Q\ti\R$ of a trivial line bundle $L=Q\ti\R$. Let now $\zp:L\to Q$ be an arbitrary line bundle, and let $P=\Lst$ be its associated principal $\R^\times$-bundle, with principal action $h_\zn$. Write $\nabla_P$ for the infinitesimal generator of $h_{e^t}$ and equip $\sT^*P$ with its canonical Liouville form $\zvy$ and symplectic form $\omega=\xd\theta$, to use the convention $i_{X_f}\zw=-\xd f$.
The phase lift of the principal action is $\dts h$ (\ref{pldf}), and $\sT^*P/\Rt=\sJ^1L$ (Proposition \ref{prop:4}). In fact, $\sT^*P=\sJ^1L\ti_Q\Lst$, so 1-homogeneous functions on $\sT^*P$ (contact Hamiltonians) correspond to sections of the line bundle $\sJ^1L\times_Q L\to \sJ^1L$.

\mn Define
\[
 \cJ:\sT^*P\to\R,\quad \cJ(\alpha_u)=\langle\alpha_u,\nabla_P(u)\rangle.
\]
This is the momentum function for the ordinary cotangent lift of the principal action, and it is homogeneous of degree one for the phase lift. Under the jet identification, it represents the canonical section $\boldsymbol{\zs}$ of the line bundle $\sJ^1L\times_Q L\to \sJ^1L$, induced by the canonical jet projection $\sJ^1L\to L$ (cf. (\ref{jet-seq-general})), i.e.,
\[
 \boldsymbol{\zs}\bl \sj_q^1(a)\br=\bl\sj_q^1(a),a(q)\br.
\]
Let $\Delta_P$ be the Euler vector field of the cotangent bundle $\sT^*P\to P$. The infinitesimal generator $\mathcal E$ of the phase action $\dts h$ satisfies the canonical identity,
\begin{equation}\label{phase-generator}
 \mathcal E=X_\cJ+\Delta_P.
\end{equation}
Indeed, the phase action is the composition of the ordinary cotangent lift and fiberwise multiplication by $\zn$. The two actions commute, including for negative $\zn$.

\mn Let $f_t$ be any degree-one homogeneous Hamiltonian on $\sT^*P$, and let $\gamma(t)$ be a scalar function of time. Consider the homogeneous Hamiltonian
\[
 \mathcal H_t=f_t+\gamma(t)\cJ.
\]
By \eqref{phase-generator},
\begin{equation}\label{hom-forced}
 X_{\mathcal H_t}=Y_t+\gamma(t)\mathcal E, \qquad Y_t=X_{f_t}-\gamma(t)\Delta_P.
\end{equation}
Both vector fields are invariant under the phase action and project onto the same contact vector field on $\sJ^1L$.
Since $i_{\Delta_P}\zw=\theta$, the second vector field is a forced Hamiltonian vector field on the ordinary symplectic manifold $\sT^*P$, with
\begin{equation}\label{hom-force-form}
 i_{Y_t}\zw=-\bl\xd f_t+\gamma(t)\theta\br,\qquad  \Ll_{Y_t}\zw=-\gamma(t)\omega.
\end{equation}
The force at $\alpha_u\in \sT^*_uP$ is simply the covector $-\gamma(t)\alpha_u$. In particular,
\[
 Y_t(f_t)+\partial_t f_t
 =\partial_t f_t-\gamma(t)\Delta_P(f_t).
\]
Here, $\Delta_P$ is not the phase generator, so one should not replace $\Delta_P(f_t)$ by $f_t$ in general.

\mn This realization is global and needs no connection. Conversely, for any homogeneous contact Hamiltonian $\mathcal H_t$ and any $\gamma(t)$, one may set $f_t=\mathcal H_t-\gamma(t)\cJ$. Thus the forced realization on $\sT^*P$ always exists, but it does not intrinsically single out a mechanical Hamiltonian or a damping coefficient.

\mn The fiber Euler vector field $\Delta_P$ descends to the Euler vector field $\Delta_{\sJ^1L}$ of the vector bundle $\sJ^1L\to Q$. Consequently, if $f_t$ corresponds to a contact Hamiltonian section $\zs_t$, the contact Hamiltonian section $\zs_t+\gamma(t)\boldsymbol{\zs}$ generates
\[
 X^c_{\zs_t+\gamma(t)\boldsymbol{\zs}}=X^c_{\zs_t}-\gamma(t)\Delta_{\sJ^1L}.
\]
This is a connection-independent identity on the jet bundle itself.

\mn In a local frame of $L$, use the nonzero fiber coordinate $s$ on $P$,
and cotangent coordinates $(q,s,\sp,z)$, so that
\[
 \theta=\sp_i\xd q^i+z\xd s,\qquad \cJ=sz.
\]
The phase action sends $(q,s,\sp,z)$ to $(q,\zn s,\zn \sp,z)$ (cf. (\ref{e:17})).
The quotient Darboux coordinates are $(q,p,z)$ with $p=\sp/s$.
In particular (cf. Example \ref{exe}),
\[
 \omega=-\xd\bigl(s(\xd z-p_i\xd q^i)\bigr),
 \qquad s(\xd z-p_i\xd q^i)=\xd \cJ-\theta.
\]
The latter identity expresses, up to sign, the homogeneous contact Liouville form in terms of canonical cotangent data, globally.

\mn For a Hamiltonian $H(t,q,p)$ independent of $z$ in this frame, take
\[
 f_t(q,s,\sp,z)=s H(t,q,\sp/s),\qquad \hH_t=s H(t,q,\sp/s)+\gamma(t)sz.
\]
The forced field $Y_t$ has equations
\[
 \dot s=0,\qquad \dot q^i=\pa_{p_i}(H),\qquad  \dot \sp_i=-s \pa_{q^i}(H)-\gamma \sp_i,
 \qquad \dot z=p_i\pa_{p_i}(H)-H-\gamma z.
\]
After division by $s$, these become exactly \eqref{contact} for $\cH=H+\gamma z$. In contrast, the Hamiltonian field $X_{\hH_t}$ has $\dot s=\gamma s$ and $\dot \sp_i=-s \pa_{q^i}(H)$, with the same $\dot q^i$ and $\dot z$; the discrepancy is precisely the phase generator term in \eqref{hom-forced}.

For a trivial line bundle, choosing the global trivialization gives all the preceding affine-in-$z$ examples by this construction. For the nonlinear drag example one instead takes the full homogeneous lift $\hH=sH(q,\sp/s,z)$, and uses the invariant hypersurface already specified there.

\begin{example}
For the M\"obius line bundle $L$ over $S^1$ (cf. Example \ref{Mob}), use the covering coordinates $(x,s)$ on $P$ with $(x+2\pi,-s)\sim(x,s)$, $s\ne0$. The induced cotangent identification is $(x+2\pi,-s,\sp,-z)\sim(x,s,\sp,z)$. The function
\[
 f=\frac{\sp^3}{3s^2}+s\sin(x/2),\qquad \mathcal H=f+\gamma sz
\]
is globally defined and homogeneous of degree one. The forced Hamiltonian field on $\sT^*P$ is
\[
 \dot s=0,\quad \dot x=\frac{\sp^2}{s^2},\quad
 \dot \sp=-\tfrac s2\cos(x/2)-\gamma \sp,\quad
 \dot z=\frac{2\sp^3}{3s^3}-\sin(x/2)-\gamma z.
\]
The quotient equations in $(x,p,z)=(x,\sp/s,z)$ are
\[
 \dot x=p^2,\quad \dot p=-\tfrac12\cos(x/2)-\gamma p,\quad
 \dot z=\tfrac23p^3-\sin(x/2)-\gamma z.
\]
They are compatible with $(x+2\pi,-p,-z)\sim(x,p,z)$. The example also projects to $\sT^*S^1\otimes L$ using the evident flat splitting of the jet bundle, but the homogeneous construction itself is independent of that splitting.
\end{example}
\begin{remark}
The canonical forced system above lives on $\sT^*P$, not on $\sT^*Q$.
To obtain a projected dynamics on $\sT^*Q\otimes L$ one generally needs
additional data: a principal connection $A$ on $P$ gives the
horizontal part $\alpha-\cJ(\alpha)A$ of a covector and hence a
phase-equivariant projection
\[
 \sT^*P\longrightarrow P\times_Q \sT^*Q.
\]
The target action is $(u,\za)\mapsto(h_\zn(u),\zn \za)$, with
quotient $\sT^*Q\otimes L$. Projectability of the dynamics under this
additional projection is a separate condition. No such condition is
needed for \eqref{hom-forced}--\eqref{hom-force-form}.
\end{remark}

\medskip\noindent
As for the literature, McLachlan and Perlmutter \cite{McLachlan:2001} is a fundamental reference for conformal Hamiltonian systems, their geometry, and symmetry reduction to conformal Poisson dynamics. Esen et al. \cite[Sections~2 and~4]{Esen:2025} discuss their Lie algebra and the contact-to-conformal projection; Ghosh \cite[Section~3.5]{Ghosh:2023} also gives the contact realization. For the global distinction between conformal symplectic and exact conformal Hamiltonian dynamics, see Arnaud and Fejoz \cite{Arnaud:2024}. For invariant sets and dissipative Aubry--Mather theory on cotangent bundles, see Mar\`o and Sorrentino \cite{Maro:2017}. The characterization \eqref{eq:conformalforce} and its cohomological consequence above explain directly how these geometric results fit into forced Hamiltonian mechanics.

\subsection{Invariant volumes}
\no In the situation of contact systems, the projection $\zt:\Lst\to M$, the source of dissipativity, reduces the dimension by 1. On the other hand, any vector field $X$ on a manifold $M$ is the projection of its cotangent lift, i.e., of the Hamiltonian vector field $\dts X$ of the linear function $\zi_X$ on the cotangent bundle $\sT^*M$ (not to be confused with the phase lift (\ref{pldf}) of an $\Rt$-action). Of course, $X$ can be chosen `arbitrarily dissipative'.

\mn A related problem is the fact that there is no commonly accepted geometric definition of dissipativity. In physics, we generally refer to the energy or external forces, but what about the dissipativity of an abstract dynamics represented by a vector field $X$ on a manifold $M$? A natural test could be: look for invariant functions or volume forms $\zm$ on $M$, $\Ll_X\zm=0$. The latter means that the $\zm$-divergence $\dv_\zm(X)$ of $X$ is 0, and it could be viewed as a kind of measure of dissipation even locally. For non-orientable manifolds, we can look for invariant nowhere-vanishing 1-densities $\zn$, which we will call \emph{volume densities}.

\mn Volume densities exist on any, even non-orientable, manifold. This is because any volume density $\zm$ is locally represented by a pair $\pm\zm$ of volume forms, and the divergence $\dv_{\pm\zm}(X)$ does not depend on the sign (cf. \cite{Grabowski:2012a,Grabowski:2006a}).

\begin{definition} A vector field $X$ on a manifold $M$ we will call \emph{volume-dissipative} if there exists no $X$-invariant volume density on $M$. We call $X$ \emph{volume-dissipative at $x\in M$} if no $X$-invariant volume forms exist in a neighbourhood of $x$.
\end{definition}
\no As any nonvanishing vector field $ X$ can be locally straightened, there are no points of dissipativity of such $X$, and it is the behaviour of $X$ around its zero locus that really matters for local geometric dissipativity.

\mn Since every manifold $M$ possesses an orientable two-sheeted cover $\zp:\tM\to M$ such that $X$-invariant volume densities on $M$ come from $\tilde X$-invariant volume forms on $\tM$, where $\zp_*(\tilde X)=X$, our problem reduces to the following.
\begin{problem}
Find an invariant volume form for a given vector field on an orientable manifold.
\end{problem}
\no An obvious observation is the following.
\begin{proposition}
Let $X$ be a vector field on a manifold endowed with a volume form $\zm$. There is a volume form on $M$ which is invariant with respect to $X$ if and only if there exists a function $\zc:M\to\R$ such that
\be\label{dv}
X(\zc)+\dv_\zm(X)=0,
\ee
where $\dv_\zm(X)$ is the divergence of $X$ with respect to the volume $\zm$, $\Ll_X\zm=\dv_\zm(X)\zm$.
\end{proposition}
\begin{proof}
Given a function $\zc$, the volume form $e^{\zc}\zm$ is $X$-invariant if and only if
\[\Ll_X(e^{\zc}\zm)=X(\zc)e^{\zc}\zm+\dv_\zm(X)e^{\zc}\zm=0.\]
\end{proof}
\no Instead of searching for a global function $\zc$ satisfying the differential equation (\ref{dv}), we can ask a similar question locally. Here, the situation is much simpler. If $x\in M$ and $X(x)\ne 0$, then the straightening theorem says that $X=\pa_{x^1}$ for a coordinate system $(x^i)_1^n$ around $x$, so $\zm=\xd x^1\we\cdots\we\xd x^n$ is a local invariant volume form. Hence, we can restrict ourselves to the 0-locus of $X$.

\mn Suppose that $X(x)=0$. In this situation, the \emph{differential} $D_xX$, understood as a linear map $D_xX:\sT_xM\to\sT_xM$, is well defined. If we understand $X$ as a section $X:M\to\sT M$, this differential is nothing but the vertical part of the map
\[\sT_x X: \sT_xX\to \sT_{0_x}\sT M,\]
where $0_x$ is the zero-vector in $\sT_xM$.
In local coordinates $(x^i)$ around $x$, $D_xX$ is represented in the basis $(\pa_{x^i})$ by the matrix
\[\left[\frac{\pa X^i}{\pa x^j}(x)\right],\]
where $X^i$ are the coefficients of $X$ in this basis. The above matrix defines a linear map $D_xX:\sT_xM\to\sT_xM$, which does not depend on the choice of coordinates provided that $X(x)=0$. Consequently, the trace
\[\tr\big(D_xX\big)=\sum_i\frac{\pa X^i}{\pa x^i}(x),\]
is well defined, as it does not depend on the choice of coordinates. This looks like the standard coordinate form of the divergence. Indeed,
\[\tr\big(D_xX\big)=\dv_\zm(X)(x),\]
where $\zm=\xd x^1\we\cdots\we\xd x^n$. But the trace does not depend on the choice of local coordinates, so the divergence $\dv_\zm(X)(x)$ is $\zm$-independent at $x$.
\begin{proposition}
Let $X$ be a vector field on a manifold $M$ vanishing at $x\in M$. Then $X$ is volume-dissipative at $x$ provided that
\[\tr\big(D_xX\big)\ne 0.\]
\end{proposition}
\no The dynamical vector field (\ref{cvf}) is clearly volume-dissipative at 0 if $\zb\ne 0$ independently of what we view as its Hamiltonian.

\mn In \cite{Bravetti:2020,Bravetti:2015,Gutierrez:2025}, the authors study the problem of the existence of a volume form on a cooriented contact manifold $(M,\zh)$, which is invariant with respect to a given contact Hamiltonian vector field $X^c_H$. If $\dim(M)=2n+1$, then we can take the reference volume form to be $\zm=\zh\we\big(\xd\zh\big)^n$, and we get from (\ref{E3}) $\Ll_{X^c_H}\zh=-\cR(H)\zh$. Consequently,
$\Ll_{X^c_H}\zm=-(n+1)\cR(H)\zm$, so
\be\label{div}
\dv(X^c_H)=-(n+1)\cR(H),
\ee
and, after normalization, condition (\ref{dv}) takes the form
\be\label{div1}
X^c_H(\zc)=\cR(H),
\ee
exactly like in \cite[Proposition 4.1]{Bravetti:2020}. This gives an obvious necessary condition for the existence of a local invariant volume: for every $x\in M$,
\be\label{cond} X^c_H(x)=0\ \Rightarrow\ \cR(H)(x)=0\,.
\ee
By (\ref{diss}), $X^c_H(H)=-\cR(H)H$, so it is easy to see that, in the case when $H$ is nonvanishing, the function
\be\label{div2}\zc=-\ln|H|\ee
satisfies (\ref{div1}), which recovers \cite[Corollary 4.2]{Bravetti:2020}. However, there is no clear recipe for solving (\ref{div1}) even locally, in the case when $H$ vanishes at some points. Some studies in this direction can be found in \cite{Bravetti:2020}. Note that this method of obtaining invariant volumes is impossible in non-coorientable cases, as any section of a non-trivializable line bundle must vanish at some point. However, in coorientable cases, we can derive from $H=-\zh(X^c_H)\ne 0$ and (\ref{div2}) a condition not associated directly to a fixed trivialization.
\begin{proposition}
If $X$ is a contact vector field on a contact manifold $(M,C)$, and $X(x)\notin C_x$ for all $x\in M$, then $X$ admits an invariant volume density.
\end{proposition}
\no Of course, the condition that $X(x)\notin C_x$ for all $x\in M$ implies that the contact manifold is trivializable.

\mn Fixing local Darboux coordinates $(q^i,p_j,z)$ for $\zh$ centered at $x$, we get $\cR(H)(x)=\pa_z(H)(0)$. Hence, (\ref{cond}) holds if and only if,  for all $x$,
\[X^c_H(x)=0\ \Rightarrow H(x)=0 \quad \text{and}\quad \xd H(x)=0,\]
(the converse implication always holds).
This condition makes sense in a general case, since the right-hand side can be rewritten for a section $\zs$ of $L=\sT M/C$ as $\sj^1(\zs)(x)=0$. In this way, we get the following.
\begin{proposition}
Let $(M,C)$ be a contact manifold, $L=\sT M/C$ be the corresponding line bundle over $M$, and $\zs\in\Sec(L)$ be a contact Hamiltonian. Then, a necessary condition for the existence of an invariant volume density for the contact vector field $X^c_\zs$ is
\be\label{nc} \forall\, x\in M\ \big[X^c_\zs(x)=0\ \Leftrightarrow\ \sj^1(\zs)(x)=0\big].
\ee
\end{proposition}
\no Let us present two examples in which this necessary condition is satisfied.
\begin{example}
Consider the standard contact manifold $(\R^3,\eta)$, with coordinates
$(q,p,z)$ and contact form $\eta=\xd z-p\,\xd q$. According to our convention (cf. (\ref{He})), the Hamiltonian
$H=\half\bl q^2+p^2\br+z^2$ induces the contact vector field
\[X^c_H=p\pa_q-(q+2pz)\pa_p+\bl(p^2-q^2)/2-z^2\br\pa_z.\]
The vector field $X^c_H$ vanishes only where $\sj^1(H)=0$, so (\ref{nc}) holds. On the $z$-axis the unnormalized equation $X^c_H(\zc)=4z$ becomes $-z^2\pa_z\zc=4z$. It has no smooth solution near 0.
The vector field $X^c_H$ does not allow for an invariant volume in any neighbourhood of $0$.
\end{example}
\begin{example}
For the contact manifold as above, take the contact Hamiltonian
\begin{align*}
 H&=z(p+q)+q^2-p^2+\frac{p^2q}{2}+\frac{p^3}{2}\\
  &=(p+q)\left(z+q-p+\frac{p^2}{2}\right).
\end{align*}
Its first jet vanishes at the origin and, more generally, along the curve
\[
 K=\left\{(q,p,z):q=-p,\quad z=2p-\frac{p^2}{2}\right\},
\]
since both factors of $H$ vanish there. In particular, every point of $K$ is an equilibrium of $X^c_H$.

\mn The corresponding contact Hamiltonian vector field is
\begin{align*}
 X^c_H={}&\left(z-2p+pq+\frac32p^2\right)\frac{\partial}{\partial q}\\
 &-\left(z+2q+pq+\frac32p^2\right)\frac{\partial}{\partial p}\\
 &+\left(p^3+\frac12p^2q-p^2-q^2-qz\right)
 \frac{\partial}{\partial z}.
\end{align*}
Observe that
\[
 \frac{\partial H}{\partial z}=p+q,
 \qquad X^c_H(p+q)=-2(p+q).
\]
Consequently, the equation $X^c_H(\zc)=\partial H/\partial z$ admits the globally smooth solution $\zc=-\frac12(p+q)$. The conformally equivalent contact form
\[
 \widetilde\eta=e^\zc\eta=e^{-\frac12(p+q)}(\xd z-p\,\xd q)
\]
is invariant under $X^c_H$, since
\[
 \Ll_{X^c_H}\widetilde\eta
 =\left(X^c_H(\zc)-\frac{\partial H}{\partial z}\right)\widetilde\eta=0.
\]
In particular, $X^c_H$ preserves the globally defined, nowhere-vanishing volume form
\[
 \zm=\widetilde\eta\wedge\xd\widetilde\eta
 =e^{-(p+q)}\,\xd q\wedge\xd p\wedge\xd z.
\]
Equivalently, relative to the standard volume form $\zm_0=\eta\wedge\xd\eta$, we have
\[
 \operatorname{div}_{\zm_0}X^c_H=-2(p+q),\qquad
 X^c_H\bigl(p+q\bigr)=-2(p+q),
\]
which directly yields $\Ll_{X^c_H}\zm=0$. Moreover, $X^c_H$ is a strict contact Hamiltonian vector field with respect to $\widetilde\eta$, with Hamiltonian
\[
 \widetilde H=-\widetilde\eta(X^c_H)=e^{-\frac12(p+q)}H.
\]
Thus $\widetilde H$ is a globally smooth first integral of $X^c_H$.

\mn This example shows that the vanishing of the first jet of a contact Hamiltonian is not, by itself, an obstruction to the existence of a smooth invariant volume form. In contrast to the standard invariant volume $H^{-2}\eta\wedge\xd\eta$ defined on $\{H\ne0\}$, the volume form $\zm$ remains smooth and nowhere vanishing on the entire zero locus of $H$, including the equilibria in $K$.
\end{example}

\section{Contact Hamilton--Jacobi theory}
Hamilton--Jacobi theory provides a classical method for integrating Hamiltonian systems by reducing Hamilton's equations to a first-order partial differential equation. From the geometric point of view, in the autonomous case, the classical Hamilton--Jacobi equation can be interpreted in terms of Lagrangian submanifolds invariant under the Hamiltonian flow.

\mn A natural extension of this theory to contact Hamiltonian systems is particularly relevant to the corresponding study of dissipative dynamics. In one of the geometric formulations of the contact Hamilton--Jacobi theory, Lagrangian submanifolds are replaced by Legendrian submanifolds; more general formulations are also available \cite{deLeon:2021c,deLeon:2017,Grabowska:2022,Grillo:2021}.

As in the symplectic case, complete solutions play an important role in integrating the original Hamiltonian dynamics. The relation between the contact Hamilton--Jacobi theory and integrability, for both autonomous and non-autonomous systems, has been studied in particular in \cite{Bravetti:2017,Grillo:2020,deLeon:2023b}. Geometric generalizations, implicit dynamics, and discrete mechanics have been studied in \cite{Simoes:2025,Esen:2021,Esen:2023,Esen:2024}. A recent preprint \cite{deLeon:2026a} deals with symmetries and coisotropic reduction in this context.

\mn In this paper, we concentrate on presenting the basic geometric ideas leading to the contact Hamilton--Jacobi theory understood as the traditional Hamilton--Jacobi theory, with a homogeneous flavor added.

\subsection{Classical Hamilton--Jacobi equations}
In our understanding, the geometric essence of the standard Hamilton--Jacobi theory is based on the following trivial observation.
\begin{theorem}\label{HJ}
Let $(P,\zw)$ be a symplectic manifold, $H:P\to\R$ be a Hamiltonian function, and $\cL\subset P$ be a Lagrangian submanifold. Then  $H\,\big|_\cL$ is locally constant if and only if the Hamiltonian vector field $X_H$ is tangent to $\cL$.
\end{theorem}
\begin{proof}
For any $x\in\cL$ and any $Y\in\sT_x\cL$ we have
\[\La\xd H(x),Y\Ra=-\zw\bl X_H(x),Y\br\,,\]
so that $\xd H(x)$ vanishes on $\sT_x\cL$ if and only if $X_H(x)$ is tangent to the Lagrangian submanifold $\cL$.

\end{proof}
\noindent In standard applications, $P=\sT^*Q$ and the Lagrangian submanifold is taken to be $\cL(S)=\xd S(Q)$ for a function $S:Q\to\R$. Then, the above observation means that $\xd(H\circ\xd S)=0$ is equivalent to the fact that the trajectories of $X_H$ starting from points of $\xd S(Q)$ lie entirely in $\xd S(Q)$, thus project onto trajectories of the projected vector field $(\zp_Q)_*\left(X_H\,\big|_{\xd S(Q)}\right)$, where $\zp_Q:\sT^*Q\to Q$ is the canonical projection (note that $\zp_Q\,\big|_{\cL(S)}:\xd S(Q)\to Q$
is a diffeomorphism). We call the equation $\xd(H\circ\xd S)=0$, i.e.,
\[H\left(q^i,\frac{\pa S}{\pa q^j}\right)=const\,,\]
the \emph{Hamilton--Jacobi equation}.

\medskip\noindent
The time-dependent (nonautonomous) version of the Hamilton--Jacobi theory is essentially based on the same principle. We associate with a time-dependent Hamiltonian $H:P\ti\R\to\R$ on the symplectic manifold $(P,\zw)$ the autonomous Hamiltonian
\[\bar H(x,t,e)=H(x,t)+e\]
on the symplectic manifold $\bar P=P\ti\sT^*\R$ (with the symplectic 2-form $\bar\zw=\zw+\xd e\we\xd t$), where $(t,e)$ are the standard Darboux coordinates on $\sT^*\R$, and we apply Theorem \ref{HJ} to $\bar H$ and a Lagrangian submanifold $\bar\cL\subset\bar P$.
If $\bar H$ is locally constant on $\bar\cL$, say $\bar H(x,t,e)=H(x,t)+e=c$, then replacing $e$ with $e-c$ (note that $(t,e-c)$ are also global Darboux coordinates on $\sT^*\R$), we can always assume that $\bar H$ is zero on $\bar\cL$; this change of coordinates does not change the Hamiltonian vector field.

\mn The condition $\bar H\,\big|_{\bar\cL}=0$ is called the (nonautonomous) \emph{Hamilton--Jacobi equation}. As we already know, it is equivalent to the fact that  the Hamiltonian vector field,
\[
X_{\bar H}(x,t,e)=X_{H_t}(x)-\frac{\pa H}{\pa t}(x,t)\pa_e+\pa_t\,,
\]
is tangent to $\bar\cL$. Moreover, as on $\bar\cL$ the momentum $e$ is a function of $(x,t)$, the Lagrangian submanifold projects diffeomorphically with respect to the canonical projection $\bar\zp:P\ti\sT^*\R\to P\ti\R$ onto a submanifold $\cL$ of $P\ti\R$ and the Hamiltonian vector field $X_{\bar H}$ projects onto the vector field $X_H(x,t)=X_{H_t}(x)+\pa_t$ which is the autonomization of the time-dependent vector field $X_{H_t}$ on $P$. Hence, the trajectory of $X_H$ with the initial point $(x_0,t_0)$ projects \emph{via} the canonical projection $P\ti\R\to P$ onto the trajectory $\zg:(a,b)\to P$ of the time-dependent vector field $X_{H_t}$ with the initial condition $\zg(t_0)=x_0$.

\medskip\noindent In the classical situation, when $P=\sT^*Q$ with the canonical symplectic form $\zw_Q=\xd p_i\we\xd q^i$, and $\bar\cL(S)=\xd S(Q\ti\R)$ for a function $S:Q\ti\R\to\R$, we have the corresponding \emph{nonautonomous Hamilton--Jacobi equation} in the form $\bar H\circ\xd S=0$, i.e.,
\[ H\left(q^i,\frac{\pa S}{\pa q^j},t\right)+\frac{\pa S}{\pa t}=0\,.\]

\subsection{Contact Hamilton--Jacobi equations}
By our general principle, contact Hamilton--Jacobi equations are homogeneous versions of the traditional Hamilton--Jacobi equations. We will concentrate on the autonomous case.

Let now $(M,C)$ be a contact manifold with a symplectic cover $(P,\zt,M,\zw,h)$, where $\zt:P\to M$
is an $\R^\ti$-principal bundle with the $\R^\ti$-action $h:\R^\ti\ti P\to P$ and $\zw$ is a 1-homogeneous symplectic form on $P$, $h_t^*\zw=t\cdot\zw$. Let us choose a Legendrian submanifold $\cL_0\subset M$, so that $\cL=\zt^{-1}(\cL_0)$ is an $\R^\ti$-invariant Lagrangian submanifold of $P$.

According to Theorem \ref{HJ}, a 1-homogeneous Hamiltonian $\hH:P\to\R$ is locally constant on $\cL$ if and only if its ($\Rt$-invariant) Hamiltonian vector field $X_\hH$ is tangent to $\cL$. Since $\cL$ is a union of fibers of $\zt:P\to M$ over $\cL_0$, any locally constant 1-homogeneous Hamiltonian on $\cL$ must be 0 on $\cL$. In this case, the vector field $X_\hH$ is projectable and tangent to $\cL$, so that $\zt_*(X_\hH)=X^c_\hH$ is tangent to $\cL_0$. Conversely, if $X^c_\hH$ is tangent to $\cL_0$, then the projectable vector field $X_\hH$ must be tangent to $\cL=\zt^{-1}(\cL_0)$, thus $\hH\,\big|_\cL=0$ and we get a contact version of Theorem \ref{HJ}, the \emph{contact Jacobi theorem}.
\begin{theorem}\label{cHJ}
Let $\cL_0$ be a Legendrian submanifold of a contact manifold $(M,C)$ with a symplectic cover $(P,\zt,M,\zw,h)$. A 1-homogeneous Hamiltonian $\hH$ on $P$ equals 0 on the submanifold $\cL=\zt^{-1}(\cL_0)$ if and only if the contact Hamiltonian vector field $X^c_\hH$ is tangent to $\cL_0$.
\end{theorem}
\noindent Since 1-homogeneous Hamiltonians are in a one-to-one correspondence with sections $\zs$ of the line bundle $\zp:\hat P^*\to M$, we can write $\hH=\zi_\zs$ for some section $\zs$. The vanishing of such $\hH$ on $\zt^{-1}(\cL_0)$ is equivalent to the fact that $\zs$ vanishes on $\cL_0\subset M$.
In the cooriented case, there is a one-to-one correspondence between 1-homogeneous Hamiltonians $\hH:P\to\R$ and functions $H:M\to\R$ which are called \emph{reduced contact Hamiltonians}. In local coordinates,
\[\hH(x,s)=s\cdot H(x)\,,\]
where $H:M\to\R$. The Hamiltonian vector field $X_\hH$ on $P$ projects \emph{via} $\zt:P\to M$ onto the contact Hamiltonian vector field $X^c_{H}$ on $M$ (see (\ref{E3})), where the contact form $\zh$ is chosen so that $\zw=-\xd(s\zh)$.

\begin{example}\label{HJex} As an example showing the mechanism of the Hamilton--Jacobi reduction, consider the canonical cooriented contact manifold $M=\sT^*Q\ti\R$ equipped with a contact Hamiltonian $H:\sT^*Q\ti\R\to\R$. Let $X^c_{H}$ be the contact Hamiltonian vector field on $M$ associated with $H$, and described in (\ref{He}) in Darboux coordinates.

Consider a function $S:Q\to\R$ and the Legendrian submanifold $\cL_0=\sj^1(S)(Q)$ in $\sT^*Q\ti\R$ as in Example \ref{1jet}.
In local coordinates,
\[\cL_0=\left\{\bl\xd S(q),S(q)\br\in \sT^*_qQ\ti\R\,\big|\,q\in Q\right\}=\bigg\{\left(q^i,\frac{\pa S}{\pa q^j}(q),S(q)\right)\,\big|\,q\in Q\bigg\}\,.\]
The canonical projection $\zp^1_Q:\sT^*Q\ti\R\to Q$ maps the Legendrian submanifold $\cL_0$ diffeomorphically onto $Q$, so the contact Hamiltonian vector field, $X^c_{H}\,\big|_{\cL_0}$ along $\cL_0$, onto the reduced dynamics represented by a vector field $\ul{X}^c_{H}$ on $Q$.
\end{example}
\no Theorem \ref{cHJ} now immediately implies the following version of the \emph{contact Jacobi theorem}.
\begin{theorem}
The vector fields $\ul{X}^c_{H}$ and $X^c_{H}$ are $\sj^1(S)$-related if and only if
\[H\circ\sj^1(S)(q)=H\left(q^i,\frac{\pa S}{\pa q^j}(q),S(q)\right)=0,\]
for all $q\in Q$.
\end{theorem}
\noindent The PDE
\be\label{cHJe} H\circ\sj^1(S)=0\ee
is called the \emph{contact Hamilton--Jacobi equation}.
\begin{remark}
The above contact Hamilton--Jacobi equations for the extended cotangent bundle reduce to the ones obtained in \cite{deLeon:2021c,Esen:2023}. Below we generalize them to the case of first jet bundles $\sJ^1L$ for an arbitrary line bundle $L$.
\end{remark}

\mn In Example \ref{HJex}, the contact manifold was the bundle of first jets of sections of the trivial line bundle $\R\ti Q\to Q$ with its canonical contact 1-form. We can easily generalize all this to the case of an arbitrary line bundle. Since 1-homogeneous Hamiltonians $\hH:P\to\R$ on the symplectic $\Rt$-bundle $P=\sT^*(\Lst)\to\sJ^1L$ are in a one-to-one correspondence with sections of the line bundle $\hat P^*\to \sJ^1L$, and since
\[\hat P^*=\sJ^1L\ti_QL,\]
such sections are fiber bundle morphisms
\[\zs:\sJ^1L\to L.\]
Note that such $\zs$ are generally nonlinear. Locally, everything looks as in the case of $\sT^*Q\ti\R$, so the contact Jacobi theorem takes the following form.
\begin{theorem}\label{cHJ1}
Let $\zp:L\to Q$ be a line bundle, and let $\zp^1_Q:\sJ^1L\to Q$ be its first jet bundle equipped with the canonical contact structure, so that
\[\zt:P=\sT^*(\Lst)\to\sJ^1L\]
is its canonical symplectic cover.

\mn If the fiber bundle map $\zs:\sJ^1L\to L$ represents a section of the line bundle $\hat P^*\to \sJ^1L$, $X^c_\zs$ is the corresponding contact Hamiltonian vector field on $\sJ^1L$, and $S:Q\to L$ is a section of the line bundle $L$, then the following are equivalent:
\begin{enumerate}
\item We have \be\label{cHJe1} \zs\circ\sj^1(S)=0\,;\ee
\item The contact Hamiltonian vector field  $X^c_\zs$ is tangent to the Legendrian submanifold $\cL_0=\sj^1(S)(Q)$ in $\sJ^1L$.
\end{enumerate}
Consequently, the restriction of $X^c_\zs$ to $\cL_0$ is $\zp^1_Q$-related to its projection onto $Q$, i.e., to the vector field
    \[\ul{X}^c_\zs=\bl\zp^1_Q\br_*\left(X^c_\zs\,\big|_{\cL_0}\right).\]
\end{theorem}
\no The equation (\ref{cHJe1}) is called the \emph{contact Hamilton--Jacobi equation}.

\mn In the above simple model,  we used the simplest Legendrian submanifolds in $\sJ^1L$ represented by the images of first jets of sections (Example \ref{1jet}). More advanced classes of generating objects, e.g., contact Morse families (see Example \ref{gens}), lead to general contact Hamilton--Jacobi theory.

\section{Contact products and interactions}\label{sec:prod}
In Hamiltonian mechanics, interactions are typically introduced through the Hamiltonian, by a modification of the symplectic structure, or by an interconnection of Dirac structures. The contact analogue is particularly natural in the language of homogeneous symplectic geometry, and extends easily to the homogeneous Poisson picture.

\mn Let $(M_j,\omega_j,H_j)$, $j=1,2$, be Hamiltonian systems. On
\[
 M=M_1\times M_2,\qquad \omega=\pr_1^*\omega_1+\pr_2^*\omega_2,
\]
where from now on pullbacks are suppressed in formulas. The uncoupled Hamiltonian $H_0=H_1+H_2$ generates the product vector field $(X_{H_1},X_{H_2})$; hence the product itself introduces no interaction. We can get a \emph{Hamiltonian coupling}
by choosing $V\in C^\infty(M)$, and putting $H=H_0+V$. Then,
\[
 i_{X_j}\omega_j=-\xd H_j-\xd_j V,\qquad j=1,2,
\]
where $X_H=X_1+X_2$ is the decomposition of the Hamiltonian vector field $X_H$ into parts tangent to $M_1$ and $M_2$, respectively.

A nonseparable interaction Hamiltonian $V$ couples the dynamics of the two subsystems without violating the conservation of the total Hamiltonian $H$. The individual Hamiltonians $H_1$ and $H_2$, however, need not be conserved. Typical examples are two oscillators with $V=k(q_1-q_2)^2/2$, two classical spins on $S^2\times S^2$ with $V=J\langle \bs_1,\bs_2\rangle$, and the spin--oscillator on $S^2\times\R^2$. For the latter two geometrically nontrivial examples, see \cite{LeFloch:2019,Pelayo:2012}.

\begin{example}[Coupled harmonic oscillators]
On $\sT^*\mathbb R\times \sT^*\mathbb R$, two oscillators coupled by a spring (with displacements measured from equilibrium) have Hamiltonian
\[
 H=\sum_{j=1}^2\left(\frac{p_j^2}{2m_j}+\frac{k_jq_j^2}{2}\right)
       +\frac{k}{2}(q_1-q_2)^2.
\]
Thus $\dot q_j=p_j/m_j$ and
\[
 \dot p_1=-k_1q_1-k(q_1-q_2),\qquad
 \dot p_2=-k_2q_2+k(q_1-q_2).
\]
The interaction forces are equal and opposite. If $E_j$ denotes the uncoupled oscillator energy, then $\dot E_j=-\dot q_j\,\partial_{q_j}V$; $E_1+E_2+V$ is conserved. For identical oscillators, the normal modes
have squared frequencies $k_1/m_1$ and $(k_1+2k)/m_1$.
\end{example}
\begin{example}[Newtonian two-body problem]
On the collision-free part of $\sT^*\mathbb R^3\times \sT^*\mathbb R^3$,
\[
 H=\frac{\lVert p_1\rVert^2}{2m_1}+\frac{\lVert p_2\rVert^2}{2m_2}-\frac{Gm_1m_2}{\lVert q_1-q_2\rVert}.
\]
Using the Euclidean metric to identify covectors and vectors, one obtains
\[
 \dot q_j=\frac{p_j}{m_j},\qquad \dot p_1=-Gm_1m_2\frac{q_1-q_2}{\lVert q_1-q_2\rVert^3}, \qquad \dot p_2=-\dot p_1.
\]
The cotangent lift of the change to centre-of-mass and relative coordinates transforms the Hamiltonian into
\[
 H=\frac{\lVert P\rVert^2}{2M}+\frac{\lVert p\rVert^2}{2\mu}-\frac{Gm_1m_2}{\lVert r\rVert},
 \qquad M=m_1+m_2,\quad \mu=\frac{m_1m_2}{M},
\]
where $r=q_1-q_2$, $P=p_1+p_2$, and
$p=(m_2p_1-m_1p_2)/M$. This illustrates how an interaction on the original product may become separable in new canonical variables. For these classic examples, see \cite{Arnold:1989}, and for a generalization of gravitational interactions to closed Riemannian surfaces \cite{Boatto:2016}.
\end{example}
\begin{example}[Double pendulum: kinetic coupling] The phase space of a planar double pendulum is
\[
\sT^*(S^1\times S^1)\simeq
\sT^*S^1\times\sT^*S^1.
\]
For two point masses $m$ and massless rods of equal length $\ell$, let $q_1,q_2$ be the absolute angles measured from the downward vertical, and put $c=\cos(q_1-q_2)$. The Lagrangian of the system reads
\[
 L=\frac{m\ell^2}{2}
 (2\dot q_1^2+2c\dot q_1\dot q_2+\dot q_2^2)
 +mg\ell(2\cos q_1+\cos q_2).
\]
The corresponding mass matrix is
\[
 M(q_1,q_2)=m\ell^2
 \begin{pmatrix}
 2&c\\
 c&1
 \end{pmatrix}.
\]
The Legendre transformation is determined by
\[
 \begin{pmatrix}p_1\\p_2\end{pmatrix}
 =M(q_1,q_2)
 \begin{pmatrix}\dot q_1\\\dot q_2\end{pmatrix},
\]
and yields the Hamiltonian
\[
 H=\frac{p_1^2-2cp_1p_2+2p_2^2}
 {2m\ell^2(2-c^2)}
 -mg\ell(2\cos q_1+\cos q_2).
\]
Although the potential energy is additive with respect to the two factors, the kinetic part of the Hamiltonian is not. Thus, the interaction between the subsystems is of a purely kinetic nature, arising from the non-product character of the underlying kinetic energy metric \cite{Shinbrot:1992}.
\end{example}
\no The following examples illustrate Hamiltonian interactions on phase spaces other than cotangent bundles.

\begin{itemize}

\item \emph{Coupled spin--oscillator
(classical Jaynes--Cummings model).}
The phase space is $S^2\times\mathbb R^2$ equipped with the product symplectic structure. The spin variables $(x,y,z)\in S^2$ and the oscillator variables $(u,v)\in\mathbb R^2$ are coupled by the Hamiltonian
\[
 H=\frac12(ux+vy).
\]
The function $J=(u^2+v^2)/2+z$ is an additional conserved quantity, making the system completely integrable \cite{Pelayo:2012}.

\item \emph{Coupled angular momenta.}
The phase space is $S^2\times S^2$ equipped with a product symplectic structure. Writing $\bs_j=(x_j,y_j,z_j)\in S^2$, the Hamiltonian
\[
 H=(1-t)z_1+t\langle\bs_1,\bs_2\rangle,
 \qquad t\in[0,1],
\]
describes the interaction of two classical angular momenta. The parameter $t$ controls the coupling between the two subsystems \cite{LeFloch:2019}.

\item \emph{Interacting point vortices on a surface.}
For $N$ point vortices of nonzero strengths $\Gamma_i$ moving on a closed oriented Riemannian surface $S$,
the phase space is
\[
 M=S^N\setminus\cD,
\]
where $\cD$ is the collision locus. The symplectic structure is given by
\[
 \omega=\sum_{i=1}^N\Gamma_i\operatorname{pr}_i^*\sigma,
\]
where $\sigma$ is the area form on $S$. The Hamiltonian consists of pairwise interaction terms determined by the Green function of the Laplace--Beltrami operator, together with individual self-energy terms determined by the corresponding Robin function \cite{Dritschel:2015}.

\end{itemize}

\mn Alternatively, we can introduce a \emph{geometric coupling}, keeping $H_0$ but using $\Omega=\omega+\beta$, where $\beta$ is closed, has mixed components, and $\Omega$ is nondegenerate. For a purely mixed $\beta$ (i.e., vanishing on pairs of tangent vectors belonging to the same factor), define $B(u_1,u_2)=\beta\bl(u_1,0),(0,u_2)\br$. The equations become
\[
 i_{\dot x_1}\omega_1-B(\,\cdot\,,\dot x_2)=-\xd H_1,\qquad
 i_{\dot x_2}\omega_2+B(\dot x_1,\,\cdot\,)=-\xd H_2.
\]
The energy exchange satisfies $\dot H_1=-\dot H_2$ by skew-symmetry. For instance, on
$T^*(\mathbb R^2)$ take
\[
 \Omega=\mathrm dp_1\wedge\mathrm dq_1+
 \mathrm dp_2\wedge\mathrm dq_2-B\,\mathrm dq_1\wedge\mathrm dq_2,
 \qquad H=\frac{p_1^2}{2m_1}+\frac{p_2^2}{2m_2},
\]
where $B$ is constant. This yields the gyroscopic coupling
$\dot q_i=p_i/m_i$, $\dot p_1=-B\dot q_2$,
$\dot p_2=B\dot q_1$. The forces do no net work.
A physically substantial related example is the solid--fluid system of
\cite{Vankerschaver:2009}, obtained by symplectic reduction.

\mn To introduce forced systems and Dirac interconnection, take $\alpha=\alpha_1+\alpha_2$ to be a one-form on $M$, split according to the two factors. Mutual forces can be described by
\[
 i_X\omega=-(\xd H_0+\alpha),\qquad
 \Ll_X\omega=-\xd\alpha,\qquad X(H_0)=-\alpha(X).
\]
Thus symplecticity is equivalent to $\xd\alpha=0$, global Hamiltonianity to exactness of $\alpha$, and preservation of $H_0$ to $\alpha(X)=0$. See \cite{Terakawa:2022} for coupled Hamiltonian systems.

A broader framework is Dirac interconnection: starting with the product of subsystem Dirac structures, an interaction Dirac structure encodes power-preserving constraints and energy exchange. The energy may remain uncoupled. See \cite{Cervera:2007,Jacobs:2014}. The resulting system need not itself be symplectic.

\subsection{Products of Jacobi and contact structures}
The possibility of coupling in Jacobi Hamiltonian mechanics is based on the concept of \emph{Jacobi products} of Jacobi bundles, with \emph{contact products} of contact manifolds as a particular example. Of course, the Cartesian product of two contact manifolds $(M_i,C_i)$, $i=1,2$, is even-dimensional, so it cannot carry any contact structure. However, the homogeneous approach immediately suggests a solution. As contact manifolds are nothing but symplectic $\Rt$-bundles, and the Cartesian product of $\Rt$-bundles is canonically an $\Rt$-bundle again, as well as the Cartesian product of symplectic manifolds is canonically symplectic again, we carry out the construction at the level of symplectic covers. The resulting \emph{contact product} manifold $(P_1\ut P_2,C_1\ut C_2)$ (see \cite{Grabowska:2026}) has one additional dimension,
\[\dim(P_1\ut P_2)=\dim(M_1)+\dim(M_2)+1,\]
thus is odd-dimensional again. Let us remark that the above procedure can be applied \emph{mutatis mutandis} to general Jacobi structures \cite{Vitagliano:2019}. In this case, we use the fact that the Cartesian product of two Poisson structures is Poisson again.

\mn To be more precise, let us start with products of two principal $G_i$-bundles $\zt_i:P_i\to M_i$, with principal actions $h^i:G_i\ti P_i\to P_i$, $i=1,2$. The Cartesian product bundle structure
\[\zt=(\zt_1,\zt_2):P_1\ti P_2\to M_1\ti M_2,\]
is canonically a principal $G_1\ti G_2$-bundle, with the obvious principal action
\[\bh_{(g,g')}(y_1,y_2)=\big(h^1_{g}(y_1),h^2_{g'}(y_2)\big).\]
\begin{remark} Actually, this is the simplest example of a \emph{double principal bundle} \cite{Grabowska:2018,Lang:2021}. Note that the `compatibility' of principal actions of groups $G_1$ and $G_2$ in the definition of a double principal bundle cannot be just the commutation of these actions, as every group action should be compatible with itself, and some groups are noncommutative. Canonical non-product examples are the frame bundles of double vector bundles \cite{Grabowska:2018}. For a very effective approach to double vector bundles, we recommend \cite{Grabowski:2009,Grabowski:2012}.
\end{remark}
\no A particularly interesting situation is when $G_1=G_2=G$. In this case, we can consider the diagonal action
\[\hat h_g(y_1,y_2)=\big(h^1_g(y_1),h^2_{g}(y_2)\big),\]
which makes the product manifold $P_1\ti P_2$ into a principal $G$-bundle, denoted $P_1\overset{G}{\ti} P_2$,
\be\label{ppb}\bar\zt:P_1\overset{G}{\ti} P_2\to P_1\underset{G}{\ti} P_2=(P_1\overset{G}{\ti} P_2)/G,\ee
where the quotient is with respect to the diagonal action. Moreover, we have obvious canonical $G$-bundle morphisms,
\[P_1\leftarrow P_1\overset{G}{\ti} P_2\rightarrow P_2,\]
and it is easy to see that `$\overset{G}{\ti}$' is a product in the category of principal $G$-bundles. Reducing by $G$, we end up with the pair of maps
\be\label{ppb1}M_1\leftarrow P_1\underset{G}{\ti} P_2\rightarrow M_2.\ee
In the sequel, assuming that the principal bundle structures are known from the context, we will write simply `$\ti$'  and `$\ut$' instead of `$\overset{G}{\ti}$' and `$\underset{G}{\ti}$', respectively.

\mn An equivalent description of the fiber bundle $P_1\ut P_2\to M_1\ti M_2$ is
\be\label{priso}(P_1\ut P_2)_{(x_1,x_2)}=\{\zc_{(x_1,x_2)}:P_{1,x_1}\to P_{2,x_2}\,\big|\, \zc_{(x_1,x_2)}\ \text{is $G$-equivariant}\,\}.
\ee
If $P_1=P_2=P$, then (\ref{ppb}) defines the \emph{gauge groupoid} (\emph{Atiyah groupoid}) $P\ut P\rightrightarrows M$ of the principal bundle $P$ -- a reduction of the pair groupoid $P\ti P$.

\mn If, in turn, $G$ is commutative, then the manifold $P_1\ut P_2$ is  itself a principal bundle with the obvious canonical action of the quotient group $\hat G=(G\ti G)/G$, with $G\subset G\ti G$ being the diagonal normal subgroup.
The group $\hat G$ is isomorphic to $G$; however, not in a fully canonical way: of the two isomorphisms induced by the group structures on the left and right factors, neither is privileged. In other words, $P_1\ut P_2$ is a principal $\hat G$-bundle over the base manifold $(P_1\ti P_2)/(G\ti G)=M_1\ti M_2$, with the projection
\[[\zt]:P_1\ut P_2\to M_1\ti M_2.\]

\mn Let now $(M_i,C_i)$ be a contact manifold, let $\zt_i:P_i\to M_i$ be its symplectic cover (symplectization), with the $\Rt$-action $h^i$, and the homogeneous symplectic form $\zw_i$, $i=1,2$. It is clear that the symplectic form
\[(\zw_1\op\zw_2)(y_1,y_2)=\zw_1(y_1)+\zw_2(y_2)\]
on $P_1\ti P_2$ is homogeneous with respect to the diagonal action of $\Rt$, so according to our philosophy, it is a symplectization of a contact manifold $(M,C)$, where $M=P_1\ut P_2$ and
\be\label{ncs}C=C_1\ut C_2=\sT\bar\zt\big(\ker(\zvy)\big).
\ee
Here, $\zvy$ is the Liouville 1-form on the product symplectic $\Rt$-bundle $(P_1\ti P_2,\zw_1\op\zw_2)$, being the sum of the Liouville 1-forms on $P_1$ and $P_2$,
\[\zvy(y_1,y_2)=(\zvy_1\op\zvy_2)(y_1,y_2)=\zvy_1(y_1)+\zvy_2(y_2),\]
and the kernel of $\zvy$ is invariant with respect to the diagonal action, and thus projects onto the contact distribution $C_1\ut C_2$ on $P_1\ut P_2$.
In this way, we obtained a canonical procedure for constructing a contact manifold $(P_1\ut P_2,C_1\ut C_2)$ out of two contact manifolds. We will call the resulting contact manifold the \emph{contact product of contact manifolds} $(M_i,C_i)$, $i=1,2$.
\begin{remark}
Note that the two obvious projections
\[(M_1,C_1)\leftarrow (P_1\ut P_2,C_1\ut C_2)\rightarrow (M_2,C_2)\]
provide a canonical example of a \emph{contact dual pair}, a concept studied in \cite{Blaga:2020}, which is closely related to the concepts of Jacobi and Poisson dual pairs and the Morita equivalence \cite{Weinstein:1983,Xu:1991}.
\end{remark}
\begin{example}\label{prodcont} To see the above construction in local coordinates, suppose we deal with cooriented contact structures $(M_i,\zh_i)$, $i=1,2$. In this case, $P_i=M_i\ti\R_+$, and the Liouville one-form on
\[P_1\ti P_2=M_1\ti M_2\ti\R_+\ti\R_+,\]
in coordinates $(x_1,x_2,s_1,s_2)$, reads
\[\zvy(x_1,x_2,s_1,s_2)=s_1\cdot\zh_1(x_1)+s_2\cdot\zh_2(x_2).\]
To trivialize the bundle
$P_1\ti P_2\to P_1\ut P_2$, we have to choose a 1-homogeneous regular positive-valued function on $P_1\ti P_2$. Of course, there are many possible choices. If we reduce to a trivialization of the bundle
$\R_+\ti\R_+\to\R_+\ut\R_+$ which is invariant with respect to the transposition $(s_1,s_2)\mapsto(s_2,s_1)$, a convenient choice is $s=a\sqrt{s_1s_2}$.

\mn We take $s=\sqrt{s_1s_2}$ as the canonical choice and thus view the $\R_+$-bundle $P_1\ti P_2\to P_1\ut P_2$ as trivial. Consequently, the product contact structure on $P_1\ut P_2$ is trivial, with a contact form $\zh$. On the other hand, the bundle $P_1\ut P_2\to M_1\ti M_2$ is trivializable but not canonically trivial. It is related to the choice of an identification of the groups $\R_+\ut\R_+$ and $\R_+$.

\mn For instance, considering coordinates
\[(s,t)\in\R_+\ti\R_+,\quad s_1=st\quad\text{and}\quad s_2=s/t,\]
we have
\[\zvy(x_1,x_2,s,t)=s\bl t\zh_1(x_1)+\frac{1}{t}\zh_2(x_2)\br,\]
so the reduced contact form on $P_1\ut P_2\simeq M_1\ti M_2\ti\R_+$ reads
\be\label{pcf}
\zh(x_1,x_2,t)=t\zh_1(x_1)+\frac{1}{t}\zh_2(x_2).
\ee
We have
\[\xd\zh(x_1,x_2,t)=t\xd\zh_1(x_1)+\xd\zh_2(x_2)/t+\frac{1}{t}\xd t\we\bl t\zh_1(x_1)-\zh_2(x_2)/t\br,\]
so the Reeb vector field reads
\[\cR=\half\Bl\frac{1}{t}\cR_1+t\cR_2\Br,\]
and the contact distribution is the Whitney sum
\be\label{c1}C_1\ut C_2=C_1\op C_2\op\La\cR_1/t-t\cR_2,\pa_t\Ra.\ee

\mn Exchanging $s_1$ with $s_2$, we get the contact form
\[\zh'(x_1,x_2,t)=\zh_1(x_1)/t+{t}\zh_2(x_2).\]
It is not in the conformal class of $\zh$, but it defines the same contact structure on $P_1\ut P_2$, up to the change of coordinates,
\[\zF(x_1,x_2,t)=(x_1,x_2,1/t).\]

\end{example}
\no A similar procedure can be applied to general Jacobi structures (cf. \cite{Le:2018,Schnitzer:2023,Schnitzer:2023a, Vitagliano:2019,Zapata:2020}). We just work with homogeneous Poisson structures instead of homogeneous symplectic ones.
By definition, the product $\Rt$-bundle $L_1^\boxtimes\ti L_2^\boxtimes$ defines the Jacobi structure on the \emph{product line bundle} $L_1\ut L_2$. In plain words: the equivalence of the category of $\Rt$-bundles and the category of line bundles
transfers the products in the first category into products in the second. In view of (\ref{priso}), the base $L_1^\boxtimes\ut L_2^\boxtimes$ of the line bundle $L_1\ut L_2$ has the following direct description as a fiber bundle over $M_1\ti M_2$ (cf. \cite{Schnitzer:2023,Zapata:2020}):
\be\label{priso1}\bl L_1^\boxtimes\ut L_2^\boxtimes\br_{(x_1,x_2)}=\{\zc_{(x_1,x_2)}:L_{1,x_1}\to L_{2,x_2}\,\big|\, \zc_{(x_1,x_2)}\ \text{is a linear isomorphism}\,\}.
\ee
The fiber of $L_1\ut L_2$ over $\zc_{(x_1,x_2)}$ is $L_{1,x_1}$, identified with $L_{2,x_2}$ by means of $\zc_{(x_1,x_2)}$. In other words, $L_1\ut L_2$ is the pullback of $L_1$ (or, equivalently, of $L_2$) to $L_1^\boxtimes\ut L_2^\boxtimes$.
\begin{remark}
The fact that in (\ref{priso1}) the vector bundles have rank 1 is irrelevant. We can carry out a similar construction in the category of vector bundles of rank $k$ (cf. Remark \ref{rcvb}). Again, it is the counterpart of (\ref{priso}) for $\GL(k;\R)$-principal bundles, as both categories are equivalent: by passing to the associated vector bundle in one way, and by passing to the frame bundle in the other.
\end{remark}
\begin{example}
In the case of Jacobi brackets associated with Jacobi structures $(\zL_i,E_i)$ on $M_i$, $i=1,2$, similarly as in Example \ref{prodcont}, we get the canonical product Jacobi structure on $M_1\ti M_2\ti\R_+$ represented by
\begin{align}\nn & \zL(x_1,x_2,t)=\zL_1(x_1)/t+t\zL_2(x_2)+\frac{1}{2}\pa_t\we\bl E_1(x_1)-t^2E_2(x_2)\br,\\
& E(x_1,x_2,t)=\frac{1}{2}\bl E_1(x_1)/t+tE_2(x_2)\br.\label{pJs}
\end{align}
\end{example}
\begin{remark}
In \cite{Ibanez:1997}, the authors obtained similar products of contact forms \cite[Proposition 3.5]{Ibanez:1997} and Jacobi structures \cite[Proposition 5.1]{Ibanez:1997}. They are essentially equivalent to (\ref{pcf}) and (\ref{pJs}), and the differences come from different parametrizations. For instance, the product contact form is defined on $M_1\ti M_2\ti\R$ by
\[\zh_0(x_1,x_2,s)=\zh_1(x_1)-e^{-s}\zh_2(x_2).\]
It defines the same contact structure on $P_1\ut P_2$ as (\ref{pcf}). Indeed, as the contact form for $C_2$ we can take $-\zh_2$ and identify $\R$ with $\R_+$ \emph{via} $s\mapsto e^{s/2}$. Our contact form (\ref{pcf}) then reads
\[\zh=e^{s/2}\zh_1(x_1)-e^{-s/2}\zh_2(x_2)=e^{s/2}\zh_0(x_1,x_2,s)\]
on $M_1\ti M_2\ti\R$, which is in the conformal class of $\zh_0$, thus defines the same contact distribution.
\end{remark}
\no Having defined the products, we can propose a natural definition of a contact relation (see \cite{Grabowska:2026}).
\begin{definition}
A \emph{contact relation} between contact manifolds $(M_i,C_i)$, $i=1,2$, is a Legendrian submanifold $\cL$ in the contact manifold  $(P_1\ut P_2,C_1\ut C_2)$.
\end{definition}
\begin{example} Consider a contactomorphism between contact manifolds $(M_1,C_1)$ and $(M_2,C_2)$, i.e.,
a diffeomorphism $\zf:M_1\to M_2$ respecting the contact distributions,
\be\label{ccm}\sT_y\zf\big(C_1(y)\big)=C_2\big(\zf(y)\big).
\ee
Locally (or in a cooriented case), if $\zh_1$ and $\zh_2$ are contact forms representing the contact distributions, this means that
\be\label{cm}\zf^*(\zh_2)=f\zh_1,
\ee
for a nonvanishing function $f$ on $M_1$. If $(P_i,\zw_i)$ is a symplectic cover of $(M_i,C_i)$, $i=1,2$, then $\zf$ is covered by an isomorphism $\zF:P_1\to P_2$ of symplectic $\Rt$-bundles (cf. \cite{Grabowska:2023}). We can equally well take $\zF$ to be an anti-symplectomorphism, since $(P_2,\zw_2)\simeq(P_2,-\zw_2)$. The graph of $\zF$, $\Graph(\zF)$, is then a Lagrangian submanifold in the product $(P_1\ti P_2,\zw_1\oplus\zw_2)$ of symplectic manifolds. This graph is $\Rt$-invariant, so its projection onto the contact manifold $(P_1\ut P_2,C_1\ut C_2)$ is a Legendrian submanifold $\Graph_c(\zf)$, the contact relation associated with $\zf$.
For local trivializations in Example \ref{prodcont}, we get
\[\Graph_c(\zf)=\big\{(x_1,x_2,s)\in M_1\ti M_2\ti\Rt\,\big|\, x_2=\zf(x_1),\ s=-f\big\}.\]
This observation for cooriented contact structures was proved in \cite[Theorem 3.7]{Ibanez:1997}.
It is easy to see that the contact form $t\zh_1+\zh_2$, with $t=s_1/s_2$ and $t=-f$, vanishes on $\Graph_c(\zf)$, so the latter is a Legendrian submanifold.
\end{example}

\subsection{The contact product and homogeneous Hamiltonians}
Let $P_j\to M_j$ be a symplectic cover of a contact manifold $(M_j,C_j)$, with the homogeneous symplectic form $\omega_j$, $j=1,2$. Contact Hamiltonians are represented by 1-homogeneous functions $\hH_j$ on $P_j$ \cite{Grabowska:2022}. The product
\[
 P=P_1\times P_2,\qquad \omega=\omega_1+\omega_2,
\]
is again a symplectic $\R^\times$-bundle over the contact manifold $(P_1\ut P_2,C_1\ut C_2)$.

\mn The function $\hH_0=\hH_1+\hH_2$ is homogeneous for the diagonal action. Its Hamiltonian vector field on $P$ is the product of the individual Hamiltonian vector fields and projects to a contact vector field on $P_1\ut P_2$. A genuine Hamiltonian interaction is introduced by $\hH=\hH_1+\hH_2+K$. The resulting invariant Hamiltonian vector field projects to the contact product. Importantly, $K$ need only be homogeneous for the diagonal action, not for the two actions separately.

Geometric coupling is also possible: replace $\omega$ by $\omega+\beta$, with a closed homogeneous $\zb$, and require nondegeneracy. This induces a (possibly different) contact structure on the same quotient. By Cartan's formula, every such $\beta$ is exact, $\beta=\xd(i_\n\beta)$, so all these deformations are of the form $\beta=\xd\lambda$ with a homogeneous one-form $\lambda$.

For explicit formulas choose local contact forms $\eta_j$ with Reeb fields $\cR_j$, and write
\[
 \omega_j=-\xd(s_j\eta_j),\qquad \hH_j=s_j H_j,\qquad s_j\in\R^\times.
\]
The contact convention corresponding to our symplectic convention is
\[
 \eta_j(X^c_{H_j})=-H_j,\qquad
 i_{X^c_{H_j}}\xd\eta_j=\xd H_j-\cR_j(H_j)\eta_j.
\]
In particular, $\Ll_{X^c_{H_j}}\eta_j=-\cR_j(H_j)\eta_j$. On the product take $u=s_2/s_1$. Then
\[
 \omega=-\xd\bigl(s_1(\eta_1+u\eta_2)\bigr),\qquad
 \eta=\eta_1+u\eta_2,
\]
where $\eta$ is a contact form on the quotient in this trivialization. A general interaction has the form $K=s_1 k(x_1,x_2,u)$; the quotient Hamiltonian is
\[
 H=H_1+uH_2+k.
\]
For $K=0$ the lift to $P_j$ is
\[X^c_{H_j}+s_j\cR_j(H_j)\partial_{s_j}.\]
Consequently, the contact product dynamics are
\begin{equation}\label{eq:uncoupled}
 \dot x_j=X^c_{H_j}(x_j),\qquad
 \dot u=u\bigl(\cR_2(H_2)-\cR_1(H_1)\bigr).
\end{equation}
Even when the subsystem dynamics are independent, the relative scale $u$ is generally not constant. This is a kinematical feature of the contact product rather than an energy exchange between the factors. The fixed-scale locus $u=c$ is invariant precisely when the two Reeb derivatives agree along it. Its invariance for all initial states requires both Reeb derivatives to be the same constant (on each product of connected components).

\mn For completeness, the equations with $K\ne0$ follow directly from $i_{X_\hH}\omega=-\xd \hH$:
\begin{align*}
 \eta_1(\dot x_1)&=-H_1-k+u\partial_u k,& \eta_2(\dot x_2)&=-H_2-\partial_u k,\\
 i_{\dot x_1}\xd\eta_1&=\xd_1(H_1+k)-\cR_1(H_1+k)\eta_1,\\
 i_{\dot x_2}\xd\eta_2&=\xd_2(H_2+u^{-1}k)-\cR_2(H_2+u^{-1}k)\eta_2,\\
 \dot u&=u\bigl(\cR_2(H_2+u^{-1}k)-\cR_1(H_1+k)\bigr).
\end{align*}
Here $\xd_j$ differentiates only in the $j$th contact factor. These formulas show explicitly how a homogeneous interaction changes both the factor dynamics and the relative scale.

\begin{example}[Damped coupled oscillators]
Take $\eta_j=\xd z_j-p_j\xd q_j$ and
\[
 H_j=\frac{p_j^2}{2m_j}+\frac{a_jq_j^2}{2}+\gamma_j z_j, \qquad k=V(q_1,q_2)=\frac{\kappa}{2}(q_1-q_2)^2.
\]
Then,
\begin{align*}
 \dot q_j&=p_j/m_j,\qquad \dot u=(\gamma_2-\gamma_1)u,\\
 \dot p_1&=-a_1q_1-\gamma_1p_1-\kappa(q_1-q_2),\\
 \dot p_2&=-a_2q_2-\gamma_2p_2+u^{-1}\kappa(q_1-q_2),\\
 \dot z_1&=p_1\dot q_1-H_1-V,\qquad \dot z_2=p_2\dot q_2-H_2.
\end{align*}
If $\gamma_1=\gamma_2$ and $u(0)=1$, the projected $(q_j,p_j)$ equations reduce to the usual pair of coupled damped oscillators. The full contact product retains the two $z_j$ variables and the relative scale. For general contact mechanical models, see \cite{Bravetti:2017}.
\end{example}
\subsection{Products of principal contact manifolds}
There exists another product relevant to mechanics \cite{Grabowska:2026,Grabowska:2024a}. Let $\pi_j:M_j\to N_j$ be principal contactifications of symplectic manifolds $(N_j,\zw_j)$ with
\[\xd\eta_j=-\pi_j^*\omega_j,\quad j=1,2,\]
(see Remark \ref{rme} for the choice of sign). Under the appropriate compatibility of the Reeb periods (commensurate if both are finite), the quotient of $M_1\times M_2$ by the anti-diagonal Reeb flow generated by $\cR_1-\cR_2$ is a principal contactification $\zp:M\to N_1\times N_2$. The form $\eta_1+\eta_2$ descends to $\eta$, with
\[
 \xd\eta=-\pi^*(\omega_1+\omega_2).
\]
For $H=H_1+H_2+V$ on $N_1\times N_2$, its basic lift $\cH=H\circ\pi$ generates the strict contact Hamiltonian vector field
\[
 X_{\cH}=X_H^{\rm hor}-\cH\,\cR,
\]
where horizontality is defined by $\eta$. Thus this product gives a contact lift of the interacting symplectic dynamics, without the extra relative-scale variable. In fact,
\[\dim M=\dim M_1+\dim M_2-1,\]
two less than the dimension of the general contact product. The basic Hamiltonian produces no contact dissipation, $\cR(\cH)=0$.

\mn We can conclude that both in symplectic and in contact mechanics, the product supplies a natural space for interactions but does not itself couple the factor trajectories. In the general contact product, a new dynamical variable appears even in the uncoupled case, whereas the product of principal contactifications lifts the usual symplectic product mechanics.

\section{Conclusions and outlook}
Contact and Jacobi geometry extend the ideas of symplectic and Poisson geometry to settings naturally associated with odd-dimensional manifolds and line bundles. A contact structure is given by a maximally nonintegrable hyperplane distribution, typically described locally by a contact one-form whose differential determines a canonical geometric structure. Contact manifolds arise naturally in many contexts, including geometric mechanics, thermodynamics, and the study of first-order differential equations.

Jacobi geometry provides a broader framework in which the role of the Poisson bracket is played by a Lie bracket on sections of a line bundle satisfying a suitable locality property. In particular, contact manifolds carry canonical Jacobi structures. This perspective reveals a close relationship between contact geometry, Lie algebroids, and homogeneous Poisson structures, and offers a convenient language for treating various geometric constructions in a unified way.

\mn This paper has aimed to present contact and Jacobi Hamiltonian mechanics within a unified geometric framework that does not require the contact structure to be coorientable. The passage from contact manifolds to their associated homogeneous symplectic principal bundles is particularly useful in this respect. It allows us to employ the methods of symplectic geometry while preserving the intrinsic character of contact mechanics, without making auxiliary choices of contact forms or trivializations of the underlying line bundles. In this approach, Hamiltonians are naturally understood as sections of line bundles or, equivalently, as homogeneous functions on the corresponding principal bundles.

Although contact Hamiltonian mechanics is frequently associated with the description of dissipative phenomena, its scope is considerably broader. The relationship between contact dynamics and forced Hamiltonian systems provides a geometric interpretation of certain non-conservative forces and clarifies the role of dissipation in Hamiltonian mechanics. At the same time, the geometric formulation of Hamilton–Jacobi theory shows that some of the fundamental ideas and methods of classical Hamiltonian mechanics extend naturally to the contact setting, independently of the existence of a global contact form.

A particularly interesting aspect of this framework is the description of interactions between mechanical systems. In contrast to symplectic geometry, where the Cartesian product carries a natural symplectic structure, the construction of products in contact and Jacobi geometry requires a more elaborate treatment of the underlying line bundles. The homogeneous approach provides a natural means of overcoming this difficulty and of distinguishing the geometric composition of systems from their dynamical coupling.

\mn We believe that the interplay between symplectic, contact, and Jacobi geometry offers a promising perspective on the foundations of geometric mechanics. In particular, the systematic use of homogeneity makes it possible to regard conservative, dissipative, and interacting systems as parts of a common Hamiltonian framework rather than as subjects of essentially different theories. Further developments in this direction may include the study of reduction, integrability, and Hamilton–Jacobi methods for coupled and non-conservative systems.

\mn In subsequent papers, we intend to develop the variational and Lagrangian aspects of this geometric framework and to extend the ideas presented here to infinite-dimensional settings.


\bibliographystyle{abbrvarxiv}
\bibliography{dissipative}

\vskip.5cm
\noindent Katarzyna Grabowska\\\emph{Faculty of Physics,
University of Warsaw,}\\
{\small ul. Pasteura 5, 02-093 Warszawa, Poland} \\{\tt konieczn@fuw.edu.pl}\\
https://orcid.org/0000-0003-2805-1849\\

\noindent Janusz Grabowski\\\emph{Institute of Mathematics, Polish Academy of Sciences}\\{\small ul. \'Sniadeckich 8, 00-656 Warszawa,
Poland}\\{\tt jagrab@impan.pl}\\  https://orcid.org/0000-0001-8715-2370
\\
\end{document}